\pdfoutput=1
\documentclass[12pt]{article}

\usepackage[top=80pt,bottom=85pt,left=85pt,right=85pt]{geometry}
\usepackage{amssymb,amsthm,mathtools}
\usepackage{graphicx,xcolor,booktabs,makecell,cite}
\usepackage{caption}
\usepackage{tikz}
\usetikzlibrary{arrows.meta,shapes.geometric,shapes.misc}
\usepackage[pageanchor=false]{hyperref}
\definecolor{link}{rgb}{.8,.15,.1}
\hypersetup{colorlinks=true,linkcolor=link,citecolor=link,urlcolor=link,linktocpage}

\allowdisplaybreaks
\numberwithin{equation}{section}
\renewcommand{\hat}{\widehat}
\graphicspath{{figures/}}

\newtheorem{lemma}{Lemma}[section]

\newcommand{\nn}{\mathbb{N}}
\newcommand{\rr}{\mathbb{R}}
\newcommand{\cc}{\mathbb{C}}
\newcommand{\zz}{\mathbb{Z}}
\newcommand{\None}{{\mathcal{N}=1}}
\newcommand{\Nfour}{{\mathcal{N}=4}}
\newcommand{\alg}{\mathfrak{g}}
\DeclareMathOperator{\rk}{rk}
\DeclareMathOperator{\Tr}{Tr}
\DeclareMathOperator{\SU}{SU}
\DeclareMathOperator{\U}{U}
\DeclareMathOperator{\sn}{sn}
\DeclareMathOperator{\cn}{cn}
\DeclareMathOperator{\dn}{dn}

\tikzset{
  sol/.style     = {circle, draw=black!55, fill=black!12, minimum size=5.5pt, inner sep=0pt},
  Sedge/.style   = {blue!70!black, thick, <->, >={Stealth[length=4pt]}, shorten <=2pt, shorten >=2pt},
  Tedge/.style   = {red!75!black,  thick, <->, >={Stealth[length=4pt]}, shorten <=2pt, shorten >=2pt},
  Sloop/.style   = {blue!70!black, thick, ->,  >={Stealth[length=4pt]}, shorten <=1pt, shorten >=1pt},
  Tloop/.style   = {red!75!black,  thick, ->,  >={Stealth[length=4pt]}, shorten <=1pt, shorten >=1pt},
  Tdir/.style    = {red!75!black,  thick, ->,  >={Stealth[length=4pt]}, shorten <=2pt, shorten >=2pt},
  sollbl/.style  = {font=\small, inner sep=2pt},
  edgelbl/.style = {font=\scriptsize, inner sep=1.5pt},
}

\begin{document}

\begin{titlepage}
	\begin{center}
		\vskip .3in \noindent
		{\large \textbf{A polynomial method for solving the Bethe Ansatz equations}}
		\bigskip

		\bigskip
		Ali Eghrari, Marco Fazzi, and Kuba Krawczyk

		\bigskip
		{\small
			School of Mathematical and Physical Sciences, University of Sheffield, Sheffield S3 7RH, UK \\
		}

		\smallskip
		{\small \tt \href{mailto:aeghrari1@sheffield.ac.uk}{aeghrari1@sheffield.ac.uk}  \hspace{.5cm} \href{mailto:m.fazzi@sheffield.ac.uk}{m.fazzi@sheffield.ac.uk}  \hspace{.5cm} \href{mailto:kkrawczyk1@sheffield.ac.uk}{kkrawczyk1@sheffield.ac.uk}}

		\bigskip
		\bigskip
		{\bf Abstract }
		\vskip .1in
	\end{center}

\noindent The Bethe Ansatz computes exactly the superconformal index of any four-dimensional
$\mathcal{N}=1$ gauge theory, which counts its protected states and is a central tool in
holography. It hinges on solving the Bethe Ansatz equations (BAEs), transcendental
equations solved in very few cases, whose solutions come both isolated and in continuous
families. The families are poorly understood, yet they may matter for the entropy of dual
black holes. We lay the groundwork for finding them systematically. We recast the BAEs as
polynomial equations, whose primary decomposition classifies in principle all components
of the solution set, isolated or continuous, and which numerical algebraic geometry solves
in practice. We treat $\mathcal{N}=4$ super-Yang--Mills (SYM) with every simple gauge
algebra up to rank four except $F_4$, plus $A_5$ and $D_5$, and several quivers. In type
$A$, the isolated solutions are exactly the Hong--Liu ones, matching $\mathcal{N}=1^\ast$
vacua as conjectured; families appear in types $A$ and $D$, two-dimensional ones first for
$D_4$ and $A_5$. For non-simply-laced SYM we find the complete solution sets, without
families, and conjecture that none exist at any rank; weighted by a degeneracy, their
isolated solutions give an S-duality invariant Witten index on $T^3$, equal to the
$\mathcal{N}=1^\ast$ one, extending this match beyond type $A$. For the suspended pinch
point, a genus-one family explains a known index mismatch. For a genus-two class S theory,
solved in closed form in two S-duality frames, the isolated solutions match and the
families contribute equally; for an S-dual orthosymplectic pair, the isolated solutions
differ and the families make up the difference: the first examples of families in
S-duality. A separate search yields the first fully rational solutions for $F_4$ and
$E_6$, $E_7$, $E_8$ SYM.

	\vfill
\end{titlepage}

\tableofcontents

\newpage

\section{Introduction}
\label{sec:intro}

The superconformal index of a four-dimensional (4D) $\mathcal{N}=1$ gauge theory with gauge
algebra $\alg$ can be written as a finite sum over the solutions of a system of
transcendental equations, the Bethe Ansatz equations (BAEs) $Q_i=1$,
$i=1,\ldots,\rk(\alg)$, for the Bethe operators $Q_i$
\cite{Closset:2017bse,Benini:2018mlo}. The formula holds as written when all solutions are
isolated, and it has proved decisive for the microstate counting of supersymmetric AdS$_5$
black holes: for $\mathcal{N}=4$ super-Yang--Mills (SYM) with gauge algebra
$\mathfrak{su}(N)$, evaluating the sum at large $N$ reproduces the Bekenstein--Hawking
entropy of the rotating, electrically charged BPS black holes of AdS$_5\times S^5$
\cite{Benini:2018ywd}. Everything therefore hinges on being able to solve the BAEs
explicitly. In practice, this has been achieved in remarkably few cases.

Broadly, two approaches have been used so far. The first is to guess an Ansatz and verify
that it solves the equations. This was done in \cite{Hosseini:2016cyf} for the
$\mathfrak{su}(N)$ SYM equations arising in the study of the topologically twisted index on
$T^2\times S^2$, a closely related but distinct supersymmetric partition function, and
generalized by Hong and Liu in \cite{Hong:2018viz}, who, guided by modular invariance,
distributed the holonomies evenly over the whole torus (rather than along a single cycle,
as for the solution of \cite{Hosseini:2016cyf}), i.e.\ on a subgroup of order $N$ of the
elliptic curve $E\coloneqq\cc/(\zz+\omega\zz)$, to produce a family of solutions
$\hat u=(\hat u_0,\ldots,\hat u_{N-1})$ labeled by three integers
\begin{equation}\label{eq:HLlabels}
    \{m,n,r\}\ ,\quad N=mn\ ,\quad r=0,\ldots,n-1\ ,
\end{equation}
with holonomies
\begin{equation}\label{eq:HL}
    \hat u_{\hat\jmath\hat k} \coloneqq \hat u_j
    =\bar u+\frac{\hat\jmath}{m}+\frac{\hat k}{n}\left(\omega+\frac{r}{m}\right)\ ,
\end{equation}
the label $j=0,\ldots,N-1$ being decomposed as $\hat\jmath=0,\ldots,m-1$ and
$\hat k=0,\ldots,n-1$, and $\bar u$ a constant enforcing the $\mathfrak{su}(N)$
tracelessness condition $\sum_j\hat u_j=0$.

These Hong--Liu (HL) solutions solve both the $\mathcal{N}=4$ $\mathfrak{su}(N)$ BAEs and,
placed on every node, those of $\mathcal{N}=1$ toric and holographic quivers built on
$\mathfrak{su}(N)$ nodes of equal rank
\cite{GonzalezLezcano:2019nca,Lanir:2019abx,Benini:2020gjh}. A generalization, with
independent shifts $s=(s^{(1)},\ldots,s^{(K)})$ on the $K$ $\mathfrak{su}(N)$ nodes, solves the BAEs of
$\mathcal{N}=2$ necklace quivers \cite{Amariti:2026pen}.
Nothing guarantees, however, that these are all the solutions, and indeed this depends on
the case. They are for $\mathfrak{su}(2)$ SYM, but not for $\mathfrak{su}(N>2)$ SYM, nor
for arguably the simplest toric quiver, the conifold with $\mathfrak{su}(2)$ nodes. What is
missing from the finite sum is then either continuous families of solutions, as for
$\mathfrak{su}(N>2)$ SYM (e.g.\ a one-complex-dimensional family for $\mathfrak{su}(3)$
\cite{ArabiArdehali:2019orz,Benini:2021ano,GonzalezLezcano:2021nzk}), further isolated
solutions, as for the conifold, or both. For the conifold, three more discrete solutions,
in which the two nodes carry the same HL configuration up to a half-period shift on the
torus of one of them, are needed to reproduce the index \cite{Amariti:2025vjd}. It has been
conjectured \cite{ArabiArdehali:2019orz,Benini:2021ano}, on the basis of a relation between
the $A$-type SYM BAE solutions and the vacua of the mass-deformed $\mathcal{N}=1^\ast$
theory, that the HL solutions of $A$-type SYM exhaust the isolated ones, so that the entire
discrepancy would be due to continuous families; in its present form, the conjecture
cannot extend beyond type $A$ \cite{Fazzi:2026wkb,ohadpaper}. For quivers, an analogous
correspondence was recently found for the $\mathcal{N}=2$ necklaces \cite{Amariti:2026pen},
whose generalized HL solutions are in one-to-one correspondence with the massive vacua of
the corresponding mass deformation. For the suspended pinch point with $\mathfrak{su}(2)$
nodes, another simple toric theory, candidates built from the HL solutions reproduce the
index only on a codimension-two slice of the space of chemical potentials, which
\cite{Amariti:2025vjd} read as a sign of further solutions; we return to it below.

The second approach is to search numerically, by a Newton--Raphson method with random
seeds, and then to guess a closed form for the solutions so found and verify it. This was
recently pursued by two of us \cite{Fazzi:2026fao} for rational solutions of the $G_2$ and
$BC\!D$ SYM BAEs (up to rank four). That analysis also showed that a number of assumptions
tacitly made in the $A$-type literature (essentially all of the Bethe Ansatz literature
before \cite{Fazzi:2026fao}) fail outside it: there exist isolated Weyl-fixed solutions
contributing nontrivially to the index, and isolated solutions in which some or all of the
holonomy components are irrational and depend nontrivially on the chemical potentials of
the theory, in contrast with the fully rational HL family, which does not depend on them
at all. Moreover, there is no evident route to large $N$ beyond type $A$, contrary to naive
expectations: the dependence on the rank $N$ is nothing like the transparent one displayed
by \eqref{eq:HL} (roughly $1/N$ as for the ``basic'' solution of \cite{Hosseini:2016cyf},
i.e.\ the $\{1,N,0\}$ member of the HL family). As we shall see, the higher-rank $B_N$ and
$C_N$ solutions found in this paper, overwhelmingly irrational and rapidly growing in
number with the rank, confirm this.

Both strategies share a structural weakness. Each requires knowing, or guessing, the shape
of the answer in advance, and neither can certify that the solutions found are all there
are. What is missing is a method that takes the equations as given, terminates, and returns
the complete solution set together with its dimensional structure. In this paper we provide
such a method. The idea is to convert the BAEs into a system of \emph{polynomial}
equations, at which point the machinery of computational algebra applies.\footnote{For 3D $\mathcal{N}=2$ theories the BAEs are trigonometric rather than elliptic,
and hence algebraic in the fugacities $\exp\,(2\pi iu^i)$, a fact exploited in
\cite{Closset:2023vos,GJS:2208.10047} to count solutions.}

Three ingredients make this possible. First, the Bethe operators $Q_i$ are elliptic, i.e.\
doubly periodic, in each holonomy component $u^i$ separately, for any anomaly-free 4D
$\mathcal{N}=1$ gauge theory with gauge algebra $\alg$. They are therefore meromorphic
functions on the product of $\rk(\alg)$ copies of the elliptic curve $E$, whose function
field is generated by the Weierstrass functions $\wp(u^i)$ and
$\wp'(u^i)\coloneqq d\wp(u^i)/du^i$: each $Q_i$ is a \emph{rational} function of these
variables. Second, this rational function can be constructed explicitly. The zeros and
poles of $Q_i$ in one holonomy component $u^i$ at a time can be read off from the arguments
of the theta functions that appear in its definition; an elliptic function with these
zeros and poles is built as a ratio of Frobenius--Stickelberger determinants, and the
constant fixing the ratio follows from Liouville's theorem by evaluation at a point.
Iterating over the components, and using the addition theorems of $\wp$ to separate them,
every argument is reduced to a function of a single holonomy component. Third, clearing
denominators and adjoining the Weierstrass cubic relating $\wp'(u^i)^2$ to $\wp(u^i)$
yields a polynomial system in the variables $X_i\coloneqq\wp(u^i)$ and
$Y_i\coloneqq\wp'(u^i)$. Spurious roots introduced along the way are pruned by
back-substitution into the original BAEs, and genuine roots sitting at poles of the chosen
variables are recovered by a finite check of the poles.

For specific classes of theories the construction can be streamlined considerably, and a
different choice of generators of the same function field becomes more convenient. For
$\mathcal{N}=4$ SYM, and more generally for quiver theories with vector-like matter in
which the contribution of each pair of opposite weights is elliptic on its own, each such
block can be polynomialized separately. A rewriting due to \cite{Benini:2021ano} in the
$A_1$ and $A_2$ cases, and already exploited in \cite{Fazzi:2026fao} for $B_2\cong C_2$ SYM
and in \cite{Amariti:2025vjd} for the conifold, separates the dependence on the holonomies
from that on the matter chemical potentials $\Delta_I$, which then enter only through a
small number of $u$-independent constants. Each block becomes a ratio of linear
combinations of theta functions at doubled argument, rather than $\wp$ and $\wp'$, and
dividing through by one of them turns it into a linear combination of the Jacobi elliptic
functions $\sn$, $\cn$, $\dn$ (themselves ratios of theta functions). Using their
Pythagorean identities, one obtains a polynomial system in $S_i\coloneqq\sn(2u^i)$,
$C_i\coloneqq\cn(2u^i)$, $D_i\coloneqq\dn(2u^i)$,\footnote{In the normalization of
appendix~\ref{app:sub:theta-to-jacobi}, in which these are elliptic on $E$.} with coefficients
depending only on the elliptic modulus and two combinations of the $\Delta_I$. Riemann's
three-term identities further lower the polynomial degree whenever pairs of arguments of
the form $u^i\pm u^j$ occur, as in the orthonormal bases of the $BC\!D$ series of simple
gauge algebras.

The gain is not merely computational. A polynomial system defines an ideal, and by the
Lasker--Noether theorem that ideal admits a primary decomposition identifying \emph{every}
irreducible component of the solution variety together with its dimension. After the
pruning described above, isolated BAE solutions are the zero-dimensional components and
continuous families the positive-dimensional ones, precisely the distinction on which the
validity of the Bethe Ansatz formula of \cite{Closset:2017bse,Benini:2018mlo} turns. In
principle, therefore, the polynomial form settles the structure of the solution set
completely and algorithmically. In practice, symbolic decomposition is prohibitively
expensive beyond the lowest ranks, and we solve the systems numerically by polynomial
homotopy continuation, supplemented by numerical irreducible decomposition, which
identifies the positive-dimensional components and, by monodromy, separates them into
irreducible ones.\footnote{For the Bethe equations of integrable lattice models, which are rational or
trigonometric and hence already algebraic as in the 3D $\mathcal{N}=2$ case of \cite{Closset:2023vos}, computational algebraic geometry was used
in \cite{JZ:1710.04693} and further developed in
\cite{JJZ:1812.00447,BJJZ:2202.02986}. Homotopy continuation was
used to find all solutions, and to address their completeness, in
\cite{HNS:1308.4645,HNS:1312.2982,GHNS:1505.02104}. The elliptic BAEs of four-dimensional
gauge theories must instead first be brought to polynomial form, which appears for the first time here.}

The two are complementary: the symbolic statement is what guarantees
that a complete answer \emph{exists} and what it would consist of; the numerical one is
what \emph{produces} it.

A further remark on the choices involved. As emphasized in \cite{Fazzi:2026fao}, writing
the BAEs requires selecting a global form of the (product) gauge group of the theory,
i.e.\ a cocharacter lattice, and a primitive basis of the latter. The superconformal index
depends on neither, but the equations do, in two distinct ways. The lattice determines the
solution set: the reduced presentation (introduced in \cite{Fazzi:2026fao}, generalizing
and formalizing an idea of \cite{Benini:2021ano}),\footnote{See also
\cite[Footnote 5]{Benini:2018mlo} for an earlier incarnation of the same idea.} whose
lattice is the largest one compatible with the matter content, has the smallest solution
set, and any other choice only adds center images of its solutions together with sectors
whose total contribution vanishes. Lattice and basis together determine the complexity of
the equations, here their polynomial degree, as estimated by the heuristic of
\cite{Fazzi:2026fao}, whose minimizer, the ``minimal model'' defined there, need not be
reduced. Since the degree controls the cost of the computation, at higher rank we work in
(or close to) the minimal model and account for the redundant solutions afterwards. The
physical content is the set of solutions modulo the gauge symmetries of the equations: the
Weyl group $\mathcal{W}_\alg$ (a product of factors, one per node, in the quiver case) and
the center shifts along both cycles of the torus, $1$ and $\omega$. The Weyl group acts on
the polynomial variables as well; we do not quotient by it at the outset, but exploit it in
the numerics, through homotopies that respect the Weyl symmetry (so that a single path of
homotopy continuation per symmetry orbit needs to be tracked), and through a parity
reduction based on the parity of the elliptic functions appearing in the BAEs.

We deploy the method on a selection of theories: $\mathcal{N}=4$ SYM with every
simply-laced simple gauge algebra up to rank five, together with the semisimple
$D_2\cong A_1\oplus A_1$, and with every non-simply-laced one up to rank four except
$F_4$; two toric quivers with unitary nodes, the conifold with
$\mathfrak{su}(2)^{\oplus2}$ and $\mathfrak{su}(3)^{\oplus2}$ gauge algebra and the
suspended pinch point with $\mathfrak{su}(2)^{\oplus3}$; and $\mathcal{N}=2$ quivers with
orthosymplectic nodes from O-planes, namely the genus-two $A_1$ class S theory, with
$\mathfrak{so}(4)\oplus\mathfrak{usp}(2)\cong\mathfrak{su}(2)^{\oplus3}$ gauge algebra,
which we also study in its other S-duality frame, and an S-dual pair with
$\mathfrak{so}(5)\oplus\mathfrak{su}(3)$ and $\mathfrak{usp}(2)\oplus\mathfrak{su}(4)$, which we call respectively $\mathcal{A}$ and $\mathcal{B}$. The
ranks reached, and the omission of $F_4$ SYM, reflect computational rather than conceptual
limits: nothing in the method depends on the rank or on the gauge algebra, the cases
treated here ran on a laptop or a modest cluster, and larger resources would reach $F_4$,
higher ranks (including $E_{6,7,8}$), and longer quivers.

We test the numerics on the theories whose BAEs can be solved directly. For
$\mathfrak{su}(2)$ SYM the solutions are the three HL ones, and for
$D_2\cong A_1\oplus A_1$ their products; for $\mathfrak{su}(3)$ they are the HL solutions
together with the continuous family of \cite{Benini:2021ano}; for $B_2\cong C_2$ they were
obtained in \cite{Fazzi:2026fao}. For the genus-two class S theory, we find the complete
solution sets in closed form in both of its S-duality frames, $\mathcal{G}$ and
$\mathcal{G}'$ (appendix~\ref{app:G}). In all these cases, homotopy continuation
and numerical irreducible decomposition reproduce the analytic results: the same isolated
solutions, and the same continuous families with the same dimensions. Since the polynomial
form introduces spurious components that the pruning must remove without losing genuine
ones, these are nontrivial tests of the whole procedure.

In the $A$-type cases, the isolated solutions are precisely the HL ones, consistent with the
conjecture of \cite{ArabiArdehali:2019orz,Benini:2021ano}, while continuous families are
present from $A_2$ on, with dimensions compatible with the bound conjectured in
\cite[Sec.~4.3.2]{ArabiArdehali:2019orz}: one up to $A_4$, and up to two for $A_5$. For the
orthosymplectic algebras, relevant to holography through orientifolds of
AdS$_5\times S^5$, we obtain the complete solution sets up to rank four and for $D_5$. For
$B_N$ and $C_N$ there are no continuous families, as confirmed by agreement with an
independent evaluation of the index, while in type $D$ they appear again: a
two-dimensional one for $D_4$, and nine one-dimensional ones for $D_5$. For $G_2$ we settle
the completeness question left open in \cite{Fazzi:2026fao}: the $29$ solutions found there
are all of them, and there are no continuous families. Together with numerical searches at
higher rank, this leads us to conjecture that the BAEs of SYM with non-simply-laced gauge
algebra have no continuous families at all.\footnote{Newton searches from random seeds
find no sign of continuous families for $B_N$ and $C_N$ up to rank eight, nor for $F_4$.
The non-simply-laced algebras are obtained from simply-laced ones by folding their Dynkin
diagrams with an outer automorphism \cite{Kac:1999gw}, and it would be interesting to
understand whether this is the origin of the absence; see
\cite{Fazzi:2026wkb,ohadpaper} for related discussions.} To our knowledge, the complete
solution sets above are the first for any gauge algebra of rank higher than two outside
type $A$, and, apart from the $\Delta$-dependent $D_4$ solutions of \cite{Fazzi:2026wkb},
they contain the first irrational solutions there.

Here and throughout, we count isolated solutions as physical solutions
(section~\ref{subsub:physsol}), i.e.\ as Weyl orbits of contributing solutions in the
reduced presentation. These numbers do not depend on the global form or on the basis,
whereas the coordinates of the solutions do; the complete lists, in the bases of
section~\ref{subsub:basischoice}, are provided as ancillary files with the \texttt{arXiv} submission. As noted in the $A$-type literature, each physical solution comes with a multiplicity: the
size of its orbit under the group $\mathcal{S}_\text{gauge}$ of Weyl and center
transformations \eqref{eq:Sgauge}. This multiplicity enters the exact evaluation of the
index through the Bethe Ansatz formula in the form \eqref{eq:BAformula-phys}. In
\cite{Fazzi:2026fao} we further introduced a degeneracy number \eqref{eq:degeneracy},\footnote{In version~2 of that paper.} and with
it a weighted count of physical solutions, never smaller than the unweighted one. In types
$A$ and $C$ every contributing solution has degeneracy one, and the two counts coincide; in
the other types the weighted count can exceed the unweighted one. It can be interpreted as
the Witten index of the theory on $T^3$ \cite{Closset:2017bse}, regularized by the chemical potentials of the
matter fields. It is this count, rather than the unweighted one, that should be invariant under S-duality
in the absence of continuous families, as we verify for $B_N$ and $C_N$ SYM in
section~\ref{sub:N4results}. For the S-dual quivers $\mathcal{A}$ and $\mathcal{B}$ the
two counts coincide in each frame, but differ between the frames, so that there the
continuous families must contribute as well, both to the superconformal index and to the Witten index on $T^3$.\footnote{\label{foot:euler}The Witten index of a supersymmetric nonlinear sigma model is the Euler
characteristic of its target space \cite{Witten:1982df}. It is therefore conceivable that a
weighted count that also includes the Euler characteristics of the continuous families
matches across S-duality. We leave this for future work.}

For $\mathcal{N}=4$ SYM with gauge algebra $\alg$,\footnote{For $\alg=G_2$, the physical interpretation of the weighted count was worked out
by one of us (K.K.) with C.~Closset and A.~Keyes during a visit to the University of
Birmingham, exploiting the results of \cite{Fazzi:2026fao}. We also thank O.~Aharony and
O.~Mamroud for an illuminating exchange on this point.} we conjecture that this
Witten index coincides with that of the mass-deformed $\mathcal{N}=1^\ast$ theory on $T^3$,
both restricted to the states invariant under center shifts along the three one-cycles of
$T^3$. We test it in appendix~\ref{app:nilpotent} for $B_N$ and $C_N$ with $N=3,4$, where no
continuous families complicate the comparison, adding to the rank-two evidence of
\cite{Fazzi:2026fao} for $B_2\cong C_2$, $D_2\cong A_1^{\oplus 2}$, and $G_2$. This extends nontrivially the proposal of \cite{ArabiArdehali:2019orz,Benini:2021ano} beyond 
type $A$; see also \cite{Fazzi:2026wkb,ohadpaper}. The results for $\mathcal{N}=4$ SYM are summarized in table~\ref{tab:intro}.
\begin{table}[ht!]
\centering\small
\setlength{\tabcolsep}{8pt}
\renewcommand{\arraystretch}{1.15}
\begin{tabular}{@{}lcccl@{}}
\toprule
$\alg$ & isolated & families (complex dim.) & $\mathcal{I}^\text{BAEs}_{T^3}$ & status \\
\midrule
$A_1$ & $3$ & $0$ & 3 & known \\
$A_2$ & $4$ & $1\ (1)$ & 4 & known \\
$A_3\cong D_3$ & $7$ & $3\ (1)$ & 7 & partial \\
$A_4$ & $6$ & $9\ (1)$ & 6 & partial \\
$A_5$ & $12$ & $1\ (2)+57\ (1)$ & 12 & partial \\
\addlinespace
$B_2\cong C_2$ & $15$ & $0$ & 15 & known \\
$B_3$ & $46$ & $0$ & 47 & new \\
$C_3$ & $47$ & $0$ & 47 & new \\
$B_4$ & $151$ & $0$ & 160 & new \\
$C_4$ & $160$ & $0$ & 160 & new \\
\addlinespace
$D_4$ & $38$ & $1\ (2)$ & 39 & new \\
$D_5$ & $60$ & $9\ (1)$ & 63 & new \\
\addlinespace
$G_2$ & $29$ & $0$ & 30 & partial \\
\bottomrule
\end{tabular}
\caption{Physical solutions of the BAEs of $\mathcal{N}=4$ SYM: the number of isolated
solutions, counted as Weyl orbits in the reduced presentation, and of continuous
families, with their complex dimension $\ell_\cc$ in parentheses. The column
$\mathcal{I}^\text{BAEs}_{T^3}$ gives the weighted count of solutions, which agrees across S-dualities. ``Known'' means that the complete set of solutions was known before, ``partial'' that
the isolated solutions were, and ``new'' that the complete set is determined here for
the first time. Details are in table~\ref{tab:poly}.}
\label{tab:intro}
\end{table}

Among the quivers, the $\mathfrak{su}(2)$ conifold has only isolated solutions, which
reproduce the index, as found in \cite{Amariti:2025vjd}.\footnote{The continuous family
found there is not a solution in the reduced presentation of section~\ref{sub:reduced},
and does not contribute.} The $\mathfrak{su}(3)$ conifold has, besides isolated solutions,
four one-dimensional families. For the $\mathfrak{su}(2)$ suspended pinch point, the
isolated solutions are those of \cite{Amariti:2025vjd} together with three more, images of
some of them under the outer automorphism of the quiver that exchanges the two side nodes.
Together they still do not reproduce the index, which receives a contribution from a
continuous family, a curve of genus one.\footnote{On the codimension-two slice of fugacity
space of \cite[Eq.~(4.13)]{Amariti:2025vjd}, where the nine solutions found there reproduce
the index, the contributions of solutions related by the outer automorphism coincide. At
generic fugacities they do not, so that such solutions must be counted separately, as
physical solutions are defined in section~\ref{subsub:physsol}.}

For the genus-two class S theory, the two S-duality frames $\mathcal{G}$ and
$\mathcal{G}'$, which correspond to the two pants decompositions of the genus-two surface,
have different BAEs but six isolated solutions each, matched one by one with equal
contributions. These do not reproduce the index, so that the continuous families, of
dimension two in $\mathcal{G}$ and one in $\mathcal{G}'$, must contribute equally.

The S-dual pair $\mathcal{A},\mathcal{B}$ behaves differently. Its two frames have $84$ and $78$ isolated solutions,
only some of which match across the duality. Their contributions reproduce the index in
neither frame, and differ between the two, so that the continuous families must make up
the difference. Together with $\mathcal{G}$ and $\mathcal{G}'$, these are, to our
knowledge, the first examples in which continuous families of BAE solutions take part in
S-duality. In $\mathcal{B}$, the numerics recover a one-dimensional family
off the Weyl walls, which contributes. In $\mathcal{A}$, the only family is a curve on a
Weyl wall of $\mathfrak{so}(5)$, along which $\mathcal{Z}$ and $H$ both vanish, so that the
Bethe Ansatz formula \eqref{eq:BAformula}, as it stands, does not determine its contribution. The results for
the quivers are summarized in table~\ref{tab:intro-quivers}.

\begin{table}[ht!]
\centering\small
\setlength{\tabcolsep}{8pt}
\renewcommand{\arraystretch}{1.15}
\begin{tabular}{@{}llccl@{}}
\toprule
theory & $\alg$ & \makecell[c]{isolated \\ ($\mathcal{I}^\text{BAEs}_{T^3}$)}  & \makecell[c]{families \\(complex dim.)} & status \\
\midrule
conifold & $\mathfrak{su}(2)^{\oplus2}$ & $6$ & $0$ & partial \\
conifold & $\mathfrak{su}(3)^{\oplus2}$ & $12$ & $4\ (1)$ & partial \\
suspended pinch point & $\mathfrak{su}(2)^{\oplus3}$ & $12$ & $1\ (1)$ & partial \\
\addlinespace
class S, frame $\mathcal{G}$ & $\mathfrak{so}(4)\oplus\mathfrak{usp}(2)$ & $6$ & $1\ (2)$ & new \\
class S, frame $\mathcal{G}'$ & $\mathfrak{su}(2)^{\oplus3}$ & $6$ & $1\ (1)$ & new \\
\addlinespace
S-dual pair, frame $\mathcal{A}$ & $\mathfrak{so}(5)\oplus\mathfrak{su}(3)$ & $84$ & $1\ (1)$ & new \\
S-dual pair, frame $\mathcal{B}$ & $\mathfrak{usp}(2)\oplus\mathfrak{su}(4)$ & $78$ & $\geq1\ (1)$ & new \\
\bottomrule
\end{tabular}
\caption{Physical solutions of the BAEs of the quivers, counted as in
table~\ref{tab:intro}. In all cases the weighted count $\mathcal{I}^{\mathrm{BAE}}_{T^3}$ equals the unweighted
one: as explained above, every contributing solution has degeneracy one for gauge algebras
of type $A$ or $C$, the degeneracy factorizes over the nodes, and every node here is of one
of these two types, up to isomorphism. The family of the suspended pinch point is a curve of genus one,
and those of $\mathcal{G}$ and $\mathcal{G}'$ are known in closed form. For $\mathcal{B}$,
the numerics recover a one-dimensional family but do not exclude further ones. For the
toric quivers, ``partial'' refers to the solutions of HL type, known to solve the BAEs
\cite{GonzalezLezcano:2019nca,Lanir:2019abx,Benini:2020gjh}, and to those found in
\cite{Amariti:2025vjd}. Details are in section~\ref{sub:quiver-results}.}
\label{tab:intro-quivers}
\end{table}

This paper is organized as follows. Section~\ref{sec:BAEs} reviews the Bethe Ansatz
approach, with emphasis on the choices of global form and primitive basis and on their
effect on the solution set and on the complexity of the equations. Section~\ref{sec:poly}
carries out the polynomialization for any $\mathcal{N}=1$ theory, discusses solvability in
principle and in practice, and collects the numerical tools we use. Section~\ref{sec:results} collects our results: sections~\ref{sub:N4eqs} and~\ref{sub:N4results} specialize the method to $\mathcal{N}=4$ SYM, recovering the
known low-rank results and reaching ranks beyond those accessible by other means, and
sections~\ref{sub:quivereqs} and~\ref{sub:quiver-results} treat the quivers. We conclude in section~\ref{sec:conc}, where we also present the rational solutions of $F_4$ and $E_{6,7,8}$ SYM. The appendices discuss the removal of exponential prefactors from the Bethe operators,
write out the polynomial equations of $A_1$ and $A_2$ SYM explicitly, including the continuous family
of the latter, and solve the genus-two theory in closed form in both of its S-duality
frames $\mathcal{G}$ and $\mathcal{G}'$. They also compute the Witten index on $T^3$ of the $\mathcal{N}=1^\ast$ deformation of the
$B_N$ and $C_N$ theories considered here, from the nilpotent orbits that label its classical
vacua and the infrared dynamics of each, for comparison with
$\mathcal{I}^{\mathrm{BAE}}_{T^3}$; these theories have no continuous families, whose
contribution would otherwise complicate the comparison. Finally, they collect the properties of elliptic functions that we use.

\section{The Bethe Ansatz approach to the index}
\label{sec:BAEs}

In this section we review the Bethe Ansatz approach to the superconformal index
of a 4D $\mathcal{N}=1$ gauge theory
\cite{Closset:2017bse,Benini:2018mlo,Benini:2018ywd}, emphasizing the distinction between the Lie-theoretic data (the gauge algebra $\alg$, its
global form, and a primitive basis of the cocharacter lattice $L$) and the matter data of the specific theory, i.e.\ the representations $\mathbf{R}_I$ of $\alg$. The two
are not independent, since the matter content restricts the admissible global
forms (every $\mathbf{R}_I$ must be a genuine representation of the gauge group),
but they enter the Bethe operators $Q_i$ defined below in distinct ways, and this is what makes the
polynomial method of section~\ref{sec:poly} applicable to any $\mathcal{N}=1$
theory. We are brief, referring for detail to those works, and, for the
global-form subtleties, to \cite{Fazzi:2026fao}. We work at equal angular-momentum fugacities, $p=q\eqqcolon e^{2\pi i\omega}$,\footnote{See \cite{Aharony:2024ntg,Benini:2020gjh} for the Bethe Ansatz at $p\neq q$.} and in additive variables (and often we suppress the dependence on $\omega$ to declutter the notation).

\subsection{The superconformal index and its Bethe Ansatz form}
\label{sub:index}

The superconformal index of a 4D $\mathcal{N}=1$ superconformal field theory
(SCFT) counts, with sign $(-1)^F$, the local operators in short
($\tfrac14$-BPS) representations of the superconformal algebra, i.e.\ the states
annihilated by a chosen supercharge $\mathcal{Q}$ and by its conjugate
$\mathcal{Q}^\dagger$; equivalently, it is the supersymmetric partition function
on $S^1\times S^3$. For a gauge theory flowing to such an SCFT in the infrared,
the index can be computed in the ultraviolet, being invariant along the flow.

Consider a 4D $\mathcal{N}=1$ gauge theory with semisimple gauge algebra
$\alg=\bigoplus_a\alg_a$ of rank $r\coloneqq\rk(\alg)$, with one simple summand
$\alg_a$ per gauge node in the quiver case, and chiral multiplets $\Phi_I$,
$I=1,\ldots,n_\chi$, in representations $\mathbf{R}_I=\bigotimes_a\mathbf{R}_I^{(a)}$
of $\alg$ (for a quiver, $\mathbf{R}_I^{(a)}$ is trivial unless $\Phi_I$ is
charged under node $a$). We denote by $\mathfrak{h}$ the complexified Cartan
subalgebra of $\alg$, by $\mathfrak{h}_\mathbb{R}$ its real form, and by
$\Phi\subset\mathfrak{h}^\ast$ (not to be confused with the chirals $\Phi_I$) the
set of nonzero roots $\alpha$; by $\mathcal{R}_I$ the multiset of weights of
$\mathbf{R}_I$ (counted with multiplicity, zero weights included); and by
$\mathcal{R}\coloneqq\bigsqcup_I\mathcal{R}_I$ the multiset of all matter
weights. Each $\Phi_I$ carries a chemical potential
\begin{equation}\label{eq:DeltaI}
    \Delta_I\coloneqq\xi_I+r_I\,\omega\ ,
\end{equation}
where $r_I$ is its R-charge and $\xi_I\coloneqq\langle\nu_I,\vec\xi\,\rangle$ its
flavor chemical potential, $\nu_I$ being the flavor weight of $\Phi_I$ and $\vec\xi$ the
vector of flavor chemical potentials; for $\rho\in\mathcal{R}_I$ we also write
$\Delta_\rho\coloneqq\Delta_I$. The $\Delta_I$ are not independent: each
superpotential monomial $M$ must be flavor-neutral and have R-charge two, i.e.
\begin{equation}\label{eq:Wconstraint}
    \sum_{I\in M}\Delta_I-2\omega\in\zz\quad\text{for every monomial $M$ of $W$}\ ,
\end{equation}
the sum running over the chirals in $M$ counted with multiplicity.

By supersymmetric localization \cite{Romelsberger:2005eg,Dolan:2008qi}, the index
is an integral over the maximal torus $\mathfrak{h}_\mathbb{R}/L$ of the gauge group, with $L$ its cocharacter lattice. Writing the holonomies
additively as $u\in\mathfrak{h}_\mathbb{R}$,
\begin{equation}\label{eq:int_formula}
    \mathcal{I}=\kappa_{\alg}\int_{\mathfrak{h}_\mathbb{R}/L}\mathcal{Z}(u)\prod_{i=1}^{r}du^i\ ,
    \quad
    \mathcal{Z}(u)\coloneqq\frac{\prod_{I=1}^{n_\chi}\prod_{\rho\in\mathcal{R}_I}
    \tilde\Gamma\!\left(\langle\rho,u\rangle+\Delta_I\right)}
    {\prod_{\alpha\in\Phi}\tilde\Gamma\!\left(\langle\alpha,u\rangle\right)}\ ,
\end{equation}
where $\langle\cdot,\cdot\rangle$ is the canonical pairing between $\mathfrak{h}^\ast$
and $\mathfrak{h}$, and $\tilde\Gamma$ is the elliptic gamma function
\eqref{eq:theta0}, with modular parameter $\omega$ suppressed. The denominator encodes the
vector multiplet(s), the numerator the chiral matter, and $\kappa_\alg$ is a
$u$-independent normalization constant, whose explicit form we shall not need
(see \cite{Fazzi:2026fao}).

Specifying $L$ requires a choice of global form of the (product) gauge group, and
writing the integral in coordinates a further choice of primitive basis
$\{v_i\}_{i=1}^{r}$ of $L$. We expand
\begin{equation}\label{eq:expansions}
    u=\sum_{i=1}^{r}u^i\,v_i\ ,\quad
    \rho_i\coloneqq\langle\rho,v_i\rangle\ ,\quad
    \alpha_i\coloneqq\langle\alpha,v_i\rangle\ ,
\end{equation}
so that $\langle\rho,u\rangle=\sum_i\rho_i\,u^i$, the integration domain is
$u^i\in[0,1)$, and we abbreviate $\alpha\cdot u\equiv\langle\alpha,u\rangle$. As
stressed in \cite{Fazzi:2026fao}, the index depends on neither choice, but
writing the integrand, and the BAEs below, \emph{does} require fixing both.

The Bethe Ansatz formula \cite{Closset:2017bse,Benini:2018mlo} re-expresses
\eqref{eq:int_formula} as a finite sum over the solutions $\hat u$ of a system of
transcendental equations, the BAEs $Q_i=1$, $i=1,\ldots,r$, with the Bethe
operators $Q_i$ defined in \eqref{eq:Qoperators} below:
\begin{equation}\label{eq:BAformula}
    \mathcal{I}=\kappa_\alg\sum_{\hat u\,:\,Q_i(\hat u)=1}
    \mathcal{Z}(\hat u)\,H(\hat u)^{-1}\ ,\quad
    H\coloneqq\det_{ij}\left[\frac{1}{2\pi i}\frac{\partial Q_i}{\partial u^j}\right]\ ,
\end{equation}
where the sum runs over the solutions\footnote{See \eqref{eq:BAformula-phys} below for the precise
statement.} on the complex torus
$\mathfrak{h}/(L+\omega L)$, isomorphic to $E^r$ in any
basis of $L$.\footnote{The two cases of interest are the reduced presentation of section~\ref{subsub:choices},
$L=\Lambda_\text{mat}$, defined in \eqref{eq:Lambdamat}, and the simply connected form, $L=\Lambda_\text{cr}$, the coroot lattice.} As written, \eqref{eq:BAformula} presupposes that the BAEs admit only
\emph{isolated} solutions, so that the right-hand side is a finite sum; this
assumption is implicit in \cite{Closset:2017bse,Benini:2018mlo} and was made
explicit, e.g., in \cite[footnote~7]{Aharony:2021zkr}. It is not always valid at
finite rank: already at rank two in $A$-type SYM, the BAEs can possess
\emph{continuous} families of solutions, on which $H$ degenerates and
\eqref{eq:BAformula} requires modification. Such families were first anticipated
in \cite{ArabiArdehali:2019orz}, and shown to arise, and to contribute
nontrivially to the index, for $\mathfrak{su}(3)$ in
\cite{Benini:2021ano,GonzalezLezcano:2021nzk}. How to evaluate their contribution
in general remains open, and is one of the motivations for the present work.
(See the calculation in \cite{Cabo-Bizet:2024kfe} for $\mathfrak{u}(3)$ and
$\mathfrak{su}(3)$ SYM, the results announced in
\cite[{Footnote~4 and ref. [64] therein}]{Aharony:2024ntg}, and \cite[Sec.~8]{Fazzi:2026fao} for a
general proposal.) We sometimes call a solution $\hat u$ \emph{degenerate} if $H(\hat u)=0$:
points of continuous families are degenerate, and \eqref{eq:BAformula} applies
only to isolated, nondegenerate solutions.

\subsection{Bethe operators, choices, and reduced BAEs}
\label{sub:reduced}

In this subsection we write the BAEs for a general $\mathcal{N}=1$ gauge theory,
review from \cite{Fazzi:2026fao} how they depend on the choice of global form and
primitive basis, and spell out the features specific to quivers. We refer to
\cite[Sec.~2]{Fazzi:2026fao} for proofs.

\subsubsection{The equations}
\label{subsub:eqs}

In the primitive basis $\{v_i\}$ of $L$ of section~\ref{sub:index}, the Bethe
operators are \cite{Benini:2018mlo,Fazzi:2026fao}
\begin{equation}\label{eq:Qoperators}
    Q_i(u)\coloneqq(-1)^{\langle2\rho_{\mathcal{W}},v_i\rangle}
    \prod_{I=1}^{n_\chi}\prod_{\rho\in\mathcal{R}_I}
    P\!\left(\langle\rho,u\rangle+\Delta_I\right)^{\rho_i}\ ,
    \quad
    P(x)\coloneqq\frac{e^{-\pi ix^2/\omega+\pi ix}}{\theta_0(x)}\ ,
\end{equation}
with $\rho_i$ as in \eqref{eq:expansions}, $\theta_0$ as in \eqref{eq:theta0}, and
$\rho_{\mathcal{W}}\coloneqq\tfrac12\sum_{\alpha>0}\alpha$ the Weyl vector, and
the BAEs read
\begin{equation}\label{eq:BAEs}
    Q_i(u)=1\ ,\quad i=1,\ldots,r\ .
\end{equation}
The vector multiplet enters only through the sign prefactor, the chiral
multiplets through the product over their weights. The sign is trivial in the
simple-coroot basis, in which $\langle2\rho_{\mathcal{W}},v_i\rangle=2$, but not in
general, and must then be retained \cite{Fazzi:2026fao}. By the cancellation of
the gauge and mixed gauge--R/flavor anomalies, the Bethe operators are invariant
under $u\mapsto u+\lambda+\omega\lambda'$ for all $\lambda,\lambda'\in L$
\cite{Benini:2018mlo}: they are functions on the complex torus
$\mathfrak{h}/(L+\omega L)$, which in the coordinates \eqref{eq:expansions} is the
product of $r$ copies of $E$, and each $Q_i$ is elliptic in each
$u^j$ separately. This is the property on which the polynomial method of
section~\ref{sec:poly} rests.

The two kinds of data enter \eqref{eq:Qoperators} in distinct ways. The
Lie-theoretic data, i.e.\ the choice of $L$ and of $\{v_i\}$, determine the
components $\rho_i$ of each weight, hence the exponents, and, through the roots,
the sign prefactor; the matter data, i.e.\ the weights $\rho\in\mathcal{R}$ and
their chemical potentials $\Delta_\rho$, determine the arguments of the $P$
functions.

\subsubsection{Global form, primitive basis, and reduced BAEs}
\label{subsub:choices}

For completeness, we briefly review from \cite[Sec.~2.3]{Fazzi:2026fao} the choices
entering \eqref{eq:expansions}, and why they do not affect the index.

The global forms of the gauge group are $G=\widetilde G/\Gamma$, with $\widetilde G$ the
simply connected cover and $\Gamma$ a subgroup of its center $Z(\widetilde G)$. The matter
content restricts $\Gamma$ to subgroups of $Z_\text{mat}$, the largest subgroup of
$Z(\widetilde G)$ acting trivially on every $\mathbf{R}_I$. Equivalently, $L$ ranges over
the lattices between the coroot lattice and
\begin{equation}\label{eq:Lambdamat}
    \Lambda_\text{mat}\coloneqq\big\{\lambda\in\mathfrak{h}_\mathbb{R}\,:\,
    \langle\rho,\lambda\rangle\in\zz\ \ \forall\rho\in\Phi\cup\mathcal{R}\big\}\ ,
\end{equation}
the cocharacter lattice of $\widetilde G/Z_\text{mat}$.

Different lattices are related as follows. Let $\{v_i\}$ be a primitive basis of
$\Lambda_\text{mat}$, and $\{w_i\}$ one of an allowed lattice $L_w\subseteq\Lambda_\text{mat}$,
with $w_i=\sum_jM^j{}_i\,v_j$. The matrix $M$ has integer entries, and $|\det M|$ is the
index $[\Lambda_\text{mat}:L_w]$. The Bethe operators and Jacobians of the two presentations
are related by
\begin{equation}\label{eq:Qwv}
    Q^{(w)}_i=\prod_j\big(Q^{(v)}_j\big)^{M^j{}_i}\ ,\quad
    H^{(w)}=(\det M)^2\,H^{(v)}\ ,
\end{equation}
the second relation holding on solutions. Two consequences follow. Every solution of the $v$-presentation appears $(\det M)^2$ times in the $w$-presentation,
its copies differing by shifts in $\Lambda_\text{mat}+\omega\Lambda_\text{mat}$, i.e.\ by the
center symmetry of section~\ref{subsub:physsol}; their contributions to
\eqref{eq:BAformula} add up to that of the original solution. And the $w$-presentation may
have additional solutions, on which some $Q^{(v)}_j$ is a nontrivial root of unity of order
dividing $\det M$; their total contribution vanishes.

The presentation with $L=\Lambda_\text{mat}$ is called \emph{reduced}
\cite[Sec.~2.3.3]{Fazzi:2026fao}, and has the smallest solution set. Within it, a change of
primitive basis has $\det M=\pm1$: the solutions are the same points of
$\mathfrak{h}/(\Lambda_\text{mat}+\omega\Lambda_\text{mat})$, in different coordinates.

The index does not depend on any of these choices, but the BAEs as written do: the lattice
and its primitive basis fix the exponents in \eqref{eq:Qoperators}, and hence the degree of
the polynomial system of section~\ref{sec:poly}. Since the reduced presentation need not be
the cheapest one, we proceed as follows:
\begin{enumerate}
       \item solve the BAEs in the presentation of lowest polynomial complexity;
    \item evaluate the reduced Bethe operators $Q^{(v)}_j$ on each of them, and discard
    those on which some $Q^{(v)}_j\neq1$, since these belong to sectors of vanishing total
    contribution;
    \item among the solutions kept, identify those that differ by a shift in
    $\Lambda_\text{mat}+\omega\Lambda_\text{mat}$, and keep one of each.
\end{enumerate}
Solutions at which some root argument $\langle\alpha,u\rangle$ lies in $\zz+\omega\zz$ do not
contribute either, since $\mathcal{Z}$ vanishes there. For $\mathcal{N}=4$ SYM,
$\Lambda_\text{mat}$ is the coweight lattice, and we return to the corresponding choices in
section~\ref{sub:N4eqs}.

\subsubsection{Symmetries, physical solutions, and their multiplicities}
\label{subsub:physsol}

\paragraph{Symmetries.} The BAEs enjoy the following symmetries \cite[Sec.~2.2.1]{Fazzi:2026fao}:
\begin{itemize}
    \item the center symmetry $Z_\text{mat}(G)_1\times Z_\text{mat}(G)_\omega$,
    with $Z_\text{mat}(G)\cong\Lambda_\text{mat}/L$, realized by shifts of $u$ by
    elements of $\Lambda_\text{mat}$ along the two cycles of the torus, $1$ and $\omega$ (it is
    trivial in the reduced presentation);
    \item the Weyl group $\mathcal{W}_\alg$;
    \item the outer automorphisms $\mathrm{Out}_\text{mat}(\alg)$ that map the
    matter content, together with the chemical potentials, to itself;
    \item an $\mathrm{SL}(2,\zz)$ acting on $(\omega,\Delta_I,u)$, which acts on
    the physical solutions defined below through $\mathrm{PSL}(2,\zz)$ whenever
    $-\mathrm{id}\in\mathcal{W}_\alg$.
\end{itemize}

\paragraph{Physical solutions.} The center symmetry is an artifact of the chosen global
form, and Weyl-related holonomies are gauge equivalent. We therefore restrict to the
isolated solutions that contribute to \eqref{eq:BAformula}, i.e.\ those that solve the
reduced BAEs, since the others contribute zero in total, and that are not annihilated by
any root, $\langle\alpha,\hat u\rangle\notin\zz+\omega\zz$ for all $\alpha\in\Phi$, since
$\mathcal{Z}$ vanishes otherwise. We identify those related by
\begin{equation}\label{eq:Sgauge}
    \mathcal{S}_\text{gauge}\coloneqq
    \big(Z_\text{mat}(G)_1\times Z_\text{mat}(G)_\omega\big)\rtimes\mathcal{W}_\alg\ ,
\end{equation}
and call the resulting orbits \emph{physical solutions}. The outer automorphisms, on the
other hand, are genuine global symmetries, and we do not quotient by them.

\paragraph{Multiplicities.} In terms of physical solutions, \eqref{eq:BAformula} reads
\cite[Sec.~2.3.1]{Fazzi:2026fao}
\begin{equation}\label{eq:BAformula-phys}
    \mathcal{I}=\kappa_\alg
    \sum_{\substack{\hat u\,\in\,\text{physical}\\ \text{solutions}}}
    \big|\mathcal{S}_\text{gauge}(\hat u)\big|\,
    \mathcal{Z}(\hat u)\,H(\hat u)^{-1}\ ,
\end{equation}
where $|\mathcal{S}_\text{gauge}(\hat u)|$, the size of the orbit of $\hat u$, is
its \emph{multiplicity}. Each summand, multiplicity included, is independent of
the choice of global form and basis. In the reduced presentation the center
symmetry is trivial, and the multiplicity is the size of the Weyl orbit,
\begin{equation}\label{eq:multiplicity}
    \big|\mathcal{S}_\text{gauge}(\hat u)\big|=\big|\mathcal{W}_\alg\cdot\hat u\big|
    =\frac{|\mathcal{W}_\alg|}{\big|\mathrm{Stab}_{\mathcal{W}_\alg}(\hat u)\big|}\ ,
\end{equation}
where the stabilizer consists of the Weyl elements $w$ fixing $\hat u$ on the torus,
i.e.\ $w(\hat u)-\hat u\in L+\omega L$. A solution fixed by a larger subgroup of
$\mathcal{W}_\alg$ thus has a smaller multiplicity. Weyl-fixed solutions not
annihilated by any root, on the other hand, can contribute
\cite[Sec.~2.3.4]{Fazzi:2026fao}. 

The stabilizer also enters the comparison of physical solutions across S-duality, which for $\mathcal{N}=4$ SYM relates theories with Langlands-dual gauge algebras. For a contributing solution $\hat u$,
we define its \emph{degeneracy number}
\begin{equation}\label{eq:degeneracy}
    d(\hat u)\coloneqq\Big|\big\{w\in\mathrm{Stab}_{\mathcal{W}_\alg}(\hat u)\,:\,
    (1-w)\hat u\in\Lambda_\text{cr}+\omega\Lambda_\text{cr}\big\}\Big|\ ,
\end{equation}
with $\Lambda_\text{cr}$ the coroot lattice. It depends neither on the global form nor on
the representative of $\hat u$, since $\mathcal{W}_\alg$ acts trivially on
$\Lambda_\text{mat}/\Lambda_\text{cr}$: it is the order of the stabilizer of $\hat u$ on the
torus $\mathfrak{h}/(\Lambda_\text{cr}+\omega\Lambda_\text{cr})$ of the simply connected form,
i.e.\ of the isotropy group of the point that $\hat u$ defines in the Weyl quotient of this
torus. We interpret $d(\hat u)$ as the
number of solutions that have merged into $\hat u$, and the contribution of a Weyl-fixed
solution to the index as the sum of the contributions of the merged ones. We then define the \emph{weighted number of physical solutions}
\begin{equation}\label{eq:number_of_physical}
    \mathcal{I}^\text{BAEs}_{T^3}\coloneqq
    \sum_{\substack{\hat u\,\in\,\text{physical}\\ \text{solutions}}} d(\hat u)\ ,
\end{equation}
which coincides with the Witten index on $T^3$ of the $\mathcal{N}=1$ theory with simply
connected gauge group, regularized by the chemical potentials $\Delta_I$ and restricted to
the states invariant under center shifts along the three one-cycles of $T^3$
\cite{Fazzi:2026fao}. We propose it as the count that should be invariant under S-duality in
the absence of continuous families, and test this on the $B_N$ and $C_N$ BAEs in
section~\ref{sub:N4results}. For $\mathcal{N}=4$ SYM we further conjecture that it coincides
with the Witten index on $T^3$ of the $\mathcal{N}=1^\ast$ mass deformation, with the same
restriction, and verify this for $B_N$ and $C_N$ at $N=3,4$ in appendix~\ref{app:nilpotent}.

\subsubsection{Quivers}
\label{subsub:quivers}

For a quiver theory, with one simple summand $\alg_a$ per node,
$a=1,\ldots,n_\text{G}$, one has $\mathfrak{h}=\bigoplus_a\mathfrak{h}_a$,
$\Phi=\bigsqcup_a\Phi_a$ (the roots of $\alg_a$ vanishing on $\mathfrak{h}_b$ for
$b\neq a$), and $\mathcal{W}_\alg=\prod_a\mathcal{W}_{\alg_a}$. We first take
$\alg_a=\mathfrak{su}(N_a)$, i.e.\ $\SU$ (and discrete quotients) rather than $\U$ nodes, the
abelian factors being either decoupled or massive, and chiral multiplets either in
the adjoint of a single node or, for each arrow $a\to b$, in the bifundamental
$\mathbf{R}_I=\mathbf{N}_a\otimes\overline{\mathbf{N}}_b$, whose weights are
$\rho=\mu_a-\mu'_b$, with $\mu_a$ and $\mu'_b$ weights of the fundamental
representations of $\alg_a$ and $\alg_b$; orthosymplectic nodes are discussed at
the end of this subsection.\footnote{Further generalizations to quivers with exceptional nodes or higher-rank matter representations are possible (i.e., the polynomial method of section \ref{sec:poly} would still apply), but are not discussed here.} The cubic gauge anomaly cancels node by node when, at
each node, the outgoing and incoming arrows, weighted by the ranks of the nodes at
their other ends, balance. Everything above then holds as written, with
$r=\sum_a(N_a-1)$. Three features are new relative to a single-node theory.

\paragraph{The global form does not factorize.}
An element $(\zeta_1,\ldots,\zeta_{n_\text{G}})$ of
$Z(\widetilde G)=\prod_a\zz_{N_a}$ acts on
$\mathbf{N}_a\otimes\overline{\mathbf{N}}_b$ by $\zeta_a\zeta_b^{-1}$, and
trivially on adjoints, so that $Z_\text{mat}$ consists of the center elements
that agree across every arrow. For a connected quiver this is the diagonal
subgroup
\begin{equation}\label{eq:Zmat_quiver}
    Z_\text{mat}=\big\{(\zeta,\ldots,\zeta)\,:\,\zeta^{\gcd_aN_a}=1\big\}
    \cong\zz_{\gcd_aN_a}\ ,
\end{equation}
which is not a product of subgroups of the individual centers. Let
$\Lambda_{\text{cr},a}\subset\Lambda_{\text{cw},a}$ be the coroot and coweight
lattices of $\alg_a$. For equal ranks, $N_a=N$, the lattice $\Lambda_\text{mat}$
consists of the elements of $\bigoplus_a\Lambda_{\text{cw},a}$ whose components
all lie in the same class of $\Lambda_{\text{cw},a}/\Lambda_{\text{cr},a}\cong\zz_N$,
and is therefore \emph{not} a direct sum of per-node lattices. A primitive basis of
$\Lambda_\text{mat}$ is obtained, for instance, from the simple coroots of all nodes
by replacing the last simple coroot of one node with the diagonal fundamental
coweight $(\varpi_1^\vee,\ldots,\varpi_1^\vee)$. In such a basis, a single Bethe
operator receives contributions from the roots and weights of several nodes,
which are then coupled not only by the bifundamentals, but also by the lattice
itself. Factorized presentations, such as the simply connected form
$\prod_a\mathrm{SU}(N_a)$ in the per-node simple-coroot basis, remain admissible:
by \eqref{eq:Qwv}, they contain the reduced solutions together with their center
images, and possibly additional sectors of vanishing total contribution, with
$|\det M|=|Z_\text{mat}|$ independently of the number of nodes.

\paragraph{Symmetries.}
The center symmetry is $(Z_\text{mat})_1\times (Z_\text{mat})_\omega$ in the simply connected
form, with $Z_\text{mat}$ as in \eqref{eq:Zmat_quiver}, and trivial in the reduced
presentation; the Weyl group acts node by node. The group
$\mathrm{Out}_\text{mat}(\alg)$ now contains the \emph{automorphisms of the
quiver}: permutations of nodes of equal rank, possibly composed with charge
conjugation, that map the set of arrows, together with their chemical potentials,
and the superpotential to themselves. Examples are the cyclic $\zz_{n_\text{G}}$
of a necklace quiver and the exchange of the two nodes of the well-known conifold quiver, when the
chemical potentials are compatible with them. 

The sign flip $u\mapsto-u$ maps
solutions to solutions of the conjugate theory, with every $\mathbf{R}_I$ replaced
by $\overline{\mathbf{R}}_I$ at fixed $\Delta_I$. For a vector-like quiver, in
which every arrow is paired with a reversed one, this is the same quiver with the
chemical potentials of each pair exchanged. Hence $Q_i(-u)=Q_i(u)^{-1}$ holds when
the two arrows of each pair carry the same chemical potential; otherwise,
$u\mapsto-u$ is a symmetry only when composed with a quiver automorphism that
undoes the exchange.

\paragraph{Couplings between nodes.}
In a factorized basis, a bifundamental weight pairs nontrivially with the basis
vectors of two nodes, so that the arguments $\langle\rho,u\rangle$ couple the
holonomies of adjacent nodes. In any primitive basis they are integer
combinations of the $u^i$, and the construction of section~\ref{sec:poly} applies
unchanged, with the addition theorems used in several variables. Moreover, the
products of $P$ functions over the chirals sharing a weight need not assemble into
the single universal function $f$ of \eqref{eq:fdef}, so that the streamlined
route of section~\ref{subsub:specialSYM} does not apply in general.

\paragraph{Orthosymplectic theories.}
Nodes may also carry $\mathfrak{so}(N)$ or $\mathfrak{usp}(2N)$, with
bifundamentals of two such nodes, or of one of them and an $\mathfrak{su}(N)$ node,
and two-index (or higher-rank) tensors at the ends of the quiver, as e.g.\ in the orientifold
constructions of \cite{Amariti:2021lhk} and references therein (section~\ref{sub:quiver-results}). The three features
above persist, with three modifications. First, the vector of $\mathfrak{so}(N)$ is
real and the fundamental of $\mathfrak{usp}(2N)$ is pseudoreal, so that a
bifundamental of two such nodes is self-conjugate: the two chirals $X_{ab}$ and
$X_{ba}$ of a hypermultiplet carry the same weights, and the block of a pair $\pm\rho$
collects four $P$ functions, two from each chiral. When
$\mathfrak{so}(4)\cong\mathfrak{su}(2)\oplus\mathfrak{su}(2)$ appears, the
bifundamental of $\mathfrak{so}(4)\oplus\mathfrak{usp}(2M)$ is a trifundamental,
which couples three nodes at once. Second, $Z_\text{mat}$ need no longer be
diagonal. The center of $\mathrm{Spin}(N)$ contains the element that acts as $-1$
on spinors and trivially on vectors, which acts trivially on all the matter in the absence of spinors,
so that $Z_\text{mat}$ can contain a factor supported on a single node; for
$\mathfrak{so}(2N+1)$ this factor is the whole center, and $\Lambda_\text{mat}$ then
contains the cocharacters of $\mathrm{SO}(2N+1)$, i.e.\ the weights of the vector
in the orthogonal basis. Along these, $\langle2\rho_{\mathcal{W}},v\rangle$ is odd,
and the sign in \eqref{eq:Qoperators} is $-1$, as for $B_2\cong C_2$ SYM \cite{Fazzi:2026fao}. Third, for $\mathfrak{so}(2N+1)$, $\mathfrak{usp}(2N)$ and
$\mathfrak{so}(4N)$ nodes the Weyl group contains $-1$, so the sign flip
$u\mapsto-u$ restricted to such a node is a Weyl transformation rather than an
outer automorphism. Everything else holds as written, with
$r=\sum_a\operatorname{rk}\alg_a$.

\section{The polynomial method for \texorpdfstring{$\None$}{N=1} theories}
\label{sec:poly}

In this section, we present a method for turning the transcendental elliptic
BAEs into a system of polynomial equations. The method is algorithmic
and applicable to any 4D $\None$ gauge theory. This is the technical core of the
paper: readers interested mainly in the results can skip to
sections~\ref{sub:N4eqs} and~\ref{sub:quivereqs}, referring back to
section~\ref{sub:practice} for the numerical tools as needed.

We stress that there are infinitely many routes for turning the BAEs into
polynomials, but all of them must give equivalent results, once the spurious
solutions introduced in the process have been pruned and the solutions at the
poles of the chosen variables recovered (section~\ref{subsub:spurious}). Below, we
present a general algorithm that works for all $\None$ theories. It is not
necessarily the most efficient one as far as the degree of the resulting
polynomials goes, and in sections~\ref{subsub:specialSYM} and~\ref{subsub:shiftable} we
present alternative routes, more efficient for $\mathcal{N}=4$ SYM and for a class
of quivers; they are all different guises of the same idea.

\subsection{From transcendental to polynomial equations}
\label{sub:general_algo}

We now convert the BAEs into a system of polynomial equations. The construction
uses only the form \eqref{eq:Qoperators} of the Bethe operators, a product of
powers of the function $P$ evaluated at integer combinations of the holonomy
coordinates shifted by the chemical potentials, and is therefore valid for any
4D $\mathcal{N}=1$ gauge theory, with any gauge algebra and matter content,
quivers included.

The property of the Bethe operators allowing for polynomialization is their
ellipticity in each $u^i$ (section~\ref{subsub:eqs}). In other words, they are
meromorphic functions on the projective variety $E^r$, so by GAGA (``g\'eom\'etrie alg\'ebrique et g\'eom\'etrie analytique'') \cite{Serre:1956GAGA,GriffithsHarris} they are elements of its function
field $\cc(E^r)$, which is generated by the Weierstrass functions $\wp(u^i)$ and
$\wp'(u^i)\coloneqq d\wp(u^i)/du^i$, $i=1,\ldots,r$. Therefore, the $Q_i$ are rational functions of these
variables. The same holds for any other choice of generators of the function
field, such as the Jacobi elliptic functions at doubled argument used for
$\mathcal{N}=4$ SYM in section~\ref{subsub:specialSYM}; all choices are
equivalent. Note that the Gaussian exponentials in $P$, which are not
individually periodic, play no role here: $Q_i$ as a whole is elliptic, and its
zeros and poles come only from the zeros of $\theta_0$. To rewrite the BAEs
constructively as rational functions, and then as polynomials, we rationalize
the dependence on the holonomies one component at a time.

\paragraph{Zeros and poles.}
Fix a generic base point $u_\ast=(u^1_\ast,\ldots,u^r_\ast)$,\footnote{That is, $Q_i(u_\ast)$ is finite and nonzero for all $i$, and no
$u^k_\ast$ is a lattice point. The determinants evaluated at $u^k_\ast$ below
still vanish for special values of the remaining components, namely where one of
the locations \eqref{eq:zeropole} passes through $u^k_\ast$; this is how the zeros
and poles of $\tilde{Q}_{i,k+1}$ arise, and the possible extra solutions introduced by
clearing denominators there are removed by the pruning of
section~\ref{subsub:spurious}. The choice of $u_\ast$ does not affect the final solution set; in practice we take
it at random, away from the lattice points, where $\wp$ blows up, so that the
coefficients of the polynomial system do not span too many orders of magnitude.} and for
$k=1,\ldots,r$ let
\begin{equation}
    \tilde{Q}_{i,k}(u^k,\ldots,u^r)\coloneqq
    Q_i(u^1_\ast,\ldots,u^{k-1}_\ast,u^k,\ldots,u^r)\ ,
\end{equation}
so that $\tilde{Q}_{i,1}=Q_i$. As a function of $u^k$ at fixed $u^{j>k}$, $\tilde{Q}_{i,k}$ is
elliptic, and its zeros and poles can be read off from \eqref{eq:Qoperators}:
their only source is the zeros of $\theta_0$, which vanishes exactly on
$\zz+\omega\zz$. Each weight $\rho$ with $\rho_k\neq0$ and $\rho_i\neq0$
contributes the $\rho_k^2$ points
\begin{equation}\label{eq:zeropole}
    u^k=\frac{1}{\rho_k}\left(-\sum_{j<k}\rho_j\,u^j_\ast-\sum_{j>k}\rho_j\,u^j
    -\Delta_\rho+m+n\omega\right)\ ,\quad m,n\in\{0,\ldots,|\rho_k|-1\}\ ,
\end{equation}
each a zero of order $|\rho_i|$ if $\rho_i<0$, and a pole of order $\rho_i$ if
$\rho_i>0$, after cancelling zeros and poles that coincide identically. Weights
with $\rho_k=0$ do not depend on $u^k$.

\paragraph{Reconstruction.}
An elliptic function is determined by its zeros and poles up to a multiplicative
constant. Given these, lemma~\ref{lemma:FSdet} of appendix~\ref{app:sub:divisor}
constructs explicitly an elliptic function with the same zeros and poles, as a
ratio $g_0/g_\infty$ of Frobenius--Stickelberger determinants whose entries are
$\wp$ and its derivatives evaluated at $u^k$ and at the zeros (respectively,
poles). By Liouville's theorem, $\tilde{Q}_{i,k}/(g_0/g_\infty)$ is constant in $u^k$, and
can be fixed by evaluation at $u^k=u^k_\ast$. Since
$\tilde{Q}_{i,k}(u^k_\ast,u^{j>k})=\tilde{Q}_{i,k+1}(u^{j>k})$, this gives
\begin{equation}
    \tilde{Q}_{i,k}=\tilde{Q}_{i,k+1}\,R_{i,k}\ ,\quad
    R_{i,k}\coloneqq\frac{g^{(i,k)}_0(u^k)\,g^{(i,k)}_\infty(u^k_\ast)}
         {g^{(i,k)}_\infty(u^k)\,g^{(i,k)}_0(u^k_\ast)}\ ,
\end{equation}
and iterating over $k$, with $\tilde{Q}_{i,r+1}\coloneqq Q_i(u_\ast)$,
\begin{equation}\label{eq:Qfactorized}
    Q_i(u)=Q_i(u_\ast)\prod_{k=1}^{r}R_{i,k}\ .
\end{equation}
The dependence of $R_{i,k}$ on the $u^{j>k}$ enters only through the locations
\eqref{eq:zeropole} of its zeros and poles. Since shifting any $u^j$ by a period
permutes these locations, this factor is elliptic in every $u^j$, $j\geq k$, and
hence, again by GAGA, a rational function of the $\wp(u^j)$, $\wp'(u^j)$.
Explicitly, it is obtained by applying the addition theorems of $\wp$ and $\wp'$
to the arguments \eqref{eq:zeropole}. When $|\rho_k|=1$, these are integer
combinations of the $u^j$ shifted by constants, and the addition theorems directly
give rational functions. When $|\rho_k|>1$, one needs $\wp$ at a fraction of an
argument, which lemma~\ref{lemma:xq_algebraic_decomposition} expresses as an
algebraic function involving radicals. The radicals in $R_{i,k}$ must be cancelable, by
its ellipticity, but in practice it may be simpler to clear them by raising the
equations to suitable powers, at the cost of introducing spurious solutions (see
section~\ref{subsub:spurious}).\footnote{It is therefore desirable to keep the
number of weights with $|\rho_k|>1$ low, which can often be achieved by a
suitable choice of basis or of the order in which the components are treated.}

\paragraph{The polynomial system.}
Writing 
\begin{equation}
    X_j\coloneqq\wp(u^j)\ , \quad Y_j\coloneqq\wp'(u^j)\ , \quad \frac{\mathcal{N}_{i,k}(X_j,Y_j)}{\mathcal{D}_{i,k}(X_j,Y_j)} \coloneqq  \frac{g^{(i,k)}_0(u^k)\,g^{(i,k)}_\infty(u^k_\ast)} 
         {g^{(i,k)}_\infty(u^k)\,g^{(i,k)}_0(u^k_\ast)} = R_{i,k}
\end{equation}
with $\mathcal{N}_{i,k}$ and $\mathcal{D}_{i,k}$ polynomials in the $X_j$,
$Y_j$ ($j\geq k$), clearing denominators in \eqref{eq:Qfactorized} turns the BAEs
into the polynomial system
\begin{equation}\label{eq:generic_polynomial_system}
    \begin{cases}
        Q_i(u_\ast)\prod_{k=1}^{r}\mathcal{N}_{i,k}(X_j,Y_j)-\prod_{k=1}^{r}\mathcal{D}_{i,k}(X_j,Y_j)=0\ ,\\[1ex]
        Y_i^2=4\,(X_i-e_1)(X_i-e_2)(X_i-e_3)\ ,
    \end{cases}
    \quad i=1,\ldots,r\ ,
\end{equation}
with $e_1\coloneqq\wp(\tfrac12)$, $e_2\coloneqq\wp(\tfrac{\omega}{2})$, and
$e_3\coloneqq\wp(\tfrac{1+\omega}{2})$. It consists of $2r$ equations in $2r$
unknowns, the second set being the Weierstrass relations.

\subsection{Solvability in principle}
\label{sub:solvability}

What have we gained? By rendering the BAEs polynomial we bring to bear the
machinery of computational commutative algebra, which is guaranteed to
\emph{terminate} and to return the complete decomposition of the solution set
into irreducible pieces of every dimension, thereby reducing the original
transcendental problem to a finite algebraic one. We stress at the outset what
this does and does not provide: it identifies all solution components and their
dimensions exactly, but it does not by itself return closed-form solutions. The
zero-dimensional components (i.e., isolated points) still require solving univariate polynomials,
generically not solvable by radicals, and positive-dimensional families are
returned as ideals rather than as explicit parameterizations. Closed forms are known
only in a few cases: the $\mathfrak{su}(3)$ family \cite[Eq.~(4.18)]{Benini:2021ano},
which we recover as an irreducible polynomial in appendix~\ref{app:sub:A2}, and the
families of the genus-two theory in its two S-duality frames, $\mathcal{G}$ and
$\mathcal{G}'$ (appendices~\ref{app:sub:famG} and~\ref{app:sub:dumbG}).

The relevant facts are classical \cite{CoxLittleOShea}, so we only recall them.
The solution set of a polynomial system depends only on the ideal $I$ generated by the polynomials, and by Hilbert's Nullstellensatz it determines the radical $\sqrt{I}$. By the Lasker--Noether
theorem, $I$ admits a decomposition into finitely many primary ideals, whose
radicals are prime ideals; the minimal ones among these primes cut out the
irreducible components of the solution variety, and the dimension of each
component equals the Krull dimension of the quotient of the polynomial ring by the
corresponding prime. In particular, up
to the spurious and missing solutions discussed in section~\ref{subsub:spurious},
isolated BAE solutions correspond to zero-dimensional components and continuous
families to positive-dimensional ones, so that the decomposition detects, and
dimensionally classifies, exactly the structure on which the validity of
\eqref{eq:BAformula} turns. The decomposition is algorithmic: it can be computed
by primary-decomposition algorithms \cite{GianniTragerZacharias,ShimoyamaYokoyama}
or by triangular-set methods \cite{Wang1993,Wang2001,Wu1986,Lazard1991}.

To recover the holonomy components of a solution $\hat u$ we invert the chosen parameterization. In the
Weierstrass parameterization, the pair $(X_i,Y_i)$ determines $\hat{u}^{\,i}$ uniquely
modulo $\zz+\omega\zz$, as the elliptic logarithm
\begin{equation}
    \hat{u}^{\,i}=\wp^{-1}(X_i)=\int_{\infty}^{(X_i,Y_i)}\frac{dX}{Y}\ ,
\end{equation}
the integral running along a path on the curve $Y^2=4\prod_a(X-e_a)$, with the $e_a$ given below \eqref{eq:generic_polynomial_system}.

\subsection{Solvability in practice: numerical algebraic geometry}
\label{sub:practice}

Symbolic manipulation of polynomial ideals is expensive, and a direct primary
decomposition of \eqref{eq:generic_polynomial_system}, or of its specialized
versions in sections~\ref{sub:N4eqs} and~\ref{sub:quivereqs}, is out of reach
beyond the lowest ranks. The three stages of the computation have very different
costs. Writing down the polynomial system is cheap, since it only requires
repeated polynomial multiplication to clear denominators; so is recovering the
holonomies from its solutions and discarding the spurious ones. The bottleneck is
the decomposition itself: the underlying Gr\"obner-basis computations have
worst-case complexity of order $d^{2^n}$ in the degree $d$ of the polynomials and
the number $n$ of variables. One can often simplify the system first by
elementary manipulations (factoring individual equations, polynomial division,
elimination of variables), and we do so repeatedly below; but in general we solve
the systems numerically, with the standard tools of numerical algebraic geometry
\cite{SommeseWampler,BertiniBook}, which we now describe. Our computations use
the Julia implementation \textsc{HomotopyContinuation.jl} \cite{BreidingTimme}. The two approaches are complementary: the symbolic statement of section~\ref{sub:solvability}
guarantees that a complete answer exists and specifies what it consists of, while
the numerical computation is what produces it.

\subsubsection{Homotopy continuation}
\label{subsub:HC}

The idea is to start from a system whose solutions are known, and deform it
continuously into the one we want to solve, following each solution along the
way. The simplest example is a single equation, $x^2-s=0$: its roots at $s=1$ are
$x=\pm1$, and, as $s$ is varied continuously from $1$ to, say, $s=4$, along a path
in the complex $s$-plane avoiding $s=0$, where the two roots collide, each root
traces a curve in the complex $x$-plane, a \emph{path}, ending at one of the roots
$x=\pm2$ of $x^2-4=0$.

In general, let $F=(F_1,\ldots,F_n)$ be the polynomial system to be solved, in the
variables $x=(x_1,\ldots,x_n)$. One chooses a \emph{start system} $\mathcal{S}$,
i.e.\ an auxiliary system with the same degrees as $F$ (or, below, the same Newton
polytopes), whose solutions are all known, and deforms one into the other along
\begin{equation}\label{eq:homotopy}
    \mathcal{H}(x,t)=(1-t)\,\mathcal{S}(x)+\gamma\,t\,F(x)\ ,\quad t\in[0,1]\ ,
\end{equation}
following each solution of $\mathcal{S}$ numerically from $t=0$ to $t=1$. The
constant $\gamma\in\cc^\ast$ is chosen at random: for all but finitely many values
of its phase, no two paths collide for $t<1$, so that with probability one every
path is smooth, and the endpoints at $t=1$ include every isolated solution of $F$
(other paths may diverge, or end on positive-dimensional components). Since each
path is followed independently of the others, the computation is trivially
parallelizable.

\begin{figure}[ht!]
\centering
\includegraphics[width=\textwidth]{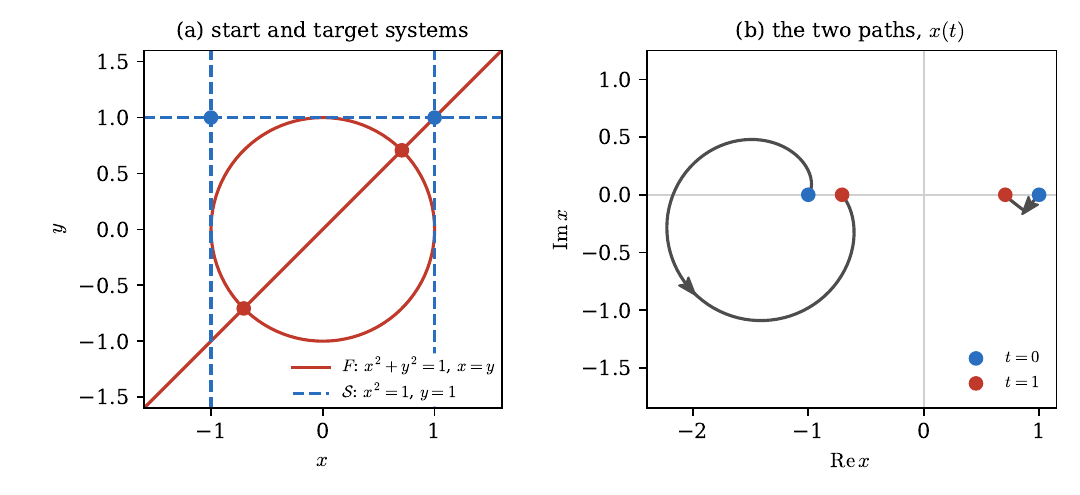}
\caption{Homotopy continuation for $F=\{x^2+y^2-1,\ x-y\}$ with start system
$\mathcal{S}=\{x^2-1,\ y-1\}$. (a) The real solution sets of $\mathcal{S}$
(dashed) and of $F$ (solid), and their intersection points, the solutions of the
two systems. (b) The two paths followed by $x$ as $t$ goes from $0$ to $1$ in
\eqref{eq:homotopy}, with $\gamma=e^{0.9i}$: they leave the real axis at
intermediate values of $t$, and end at the solutions $x=\pm\tfrac{1}{\sqrt2}$ of
$F$.}
\label{fig:hc}
\end{figure}

The cost is governed by the number of paths, i.e.\ by the number of solutions of
the start system. The simplest choice is $\mathcal{S}_i=x_i^{d_i}-1$, with
$d_i=\deg F_i$, whose solutions are tuples of roots of unity, and whose number is
the B\'ezout number $\prod_id_i$, the maximal number of isolated solutions of $n$
equations of these degrees (two conics, for instance, meet in at most four
points). As an illustration, to solve $F=\{x^2+y^2-1,\ x-y\}$ one may start from
$\mathcal{S}=\{x^2-1,\ y-1\}$ and follow its two solutions $(\pm1,1)$, which arrive
at $\pm\tfrac{1}{\sqrt2}(1,1)$ (figure~\ref{fig:hc}).
The B\'ezout number overestimates the number of solutions when the equations are
\emph{sparse}, i.e.\ when most of the monomials allowed by their degrees are
absent, as is the case for the systems of sections~\ref{sub:N4eqs}
and~\ref{sub:quivereqs}; many paths then diverge, and are wasted. A sharper count
takes into account which monomials actually appear. By the
Bernstein--Khovanskii--Kushnirenko theorem \cite{Bernstein1975}, the number of
isolated solutions with all coordinates nonzero is bounded by the \emph{mixed
volume} of the \emph{Newton polytopes} of the equations, i.e.\ of the convex hulls
of the exponent vectors of their monomials, and the bound is attained for generic
coefficients. The mixed volume is computed from the polytopes alone: in two
variables, for instance,
$\mathrm{MV}(P_1,P_2)=\mathrm{Area}(P_1+P_2)-\mathrm{Area}(P_1)-\mathrm{Area}(P_2)$,
with $P_1+P_2$ the Minkowski sum. For $F=\{xy-1,\ xy+x-2\}$ the B\'ezout number is
$4$, while the mixed volume is $1$, matching the single solution $(x,y)=(1,1)$
(figure~\ref{fig:newton}).
\begin{figure}[ht]
\centering
\begin{tikzpicture}[scale=1.05,
  dot/.style={circle,fill=black,inner sep=1.4pt},
  full/.style={draw=gray!70,dashed,fill=gray!8},
  poly/.style={draw=blue!60!black,thick,fill=blue!15}]
\begin{scope}
  \draw[->,gray] (-0.3,0)--(2.5,0) node[right,black]{\small $a$};
  \draw[->,gray] (0,-0.3)--(0,2.5) node[above,black]{\small $b$};
  \path[full] (0,0)--(2,0)--(0,2)--cycle;
  \draw[poly] (0,0)--(1,1);
  \node[dot] at (0,0) {}; \node[dot] at (1,1) {};
  \node[below left] at (0,0) {\scriptsize $1$};
  \node[above right] at (1,1) {\scriptsize $xy$};
  \node at (1.1,-0.75) {\small $P_1$: $xy-1$};
\end{scope}
\begin{scope}[xshift=3.6cm]
  \draw[->,gray] (-0.3,0)--(2.5,0) node[right,black]{\small $a$};
  \draw[->,gray] (0,-0.3)--(0,2.5) node[above,black]{\small $b$};
  \path[full] (0,0)--(2,0)--(0,2)--cycle;
  \draw[poly] (0,0)--(1,0)--(1,1)--cycle;
  \node[dot] at (0,0) {}; \node[dot] at (1,0) {}; \node[dot] at (1,1) {};
  \node[below left] at (0,0) {\scriptsize $1$};
  \node[below] at (1,0) {\scriptsize $x$};
  \node[above right] at (1,1) {\scriptsize $xy$};
  \node at (1.1,-0.75) {\small $P_2$: $xy+x-2$};
\end{scope}
\begin{scope}[xshift=7.2cm]
  \draw[->,gray] (-0.3,0)--(2.7,0) node[right,black]{\small $a$};
  \draw[->,gray] (0,-0.3)--(0,2.7) node[above,black]{\small $b$};
  \draw[poly] (0,0)--(1,0)--(2,1)--(2,2)--cycle;
  \draw[blue!60!black,densely dotted] (1,0)--(1,1);
  \foreach \p in {(0,0),(1,0),(1,1),(2,1),(2,2)} \node[dot] at \p {};
  \node at (1.3,-0.75) {\small $P_1+P_2$};
\end{scope}
\node at (5.45,-1.55) {\small $\mathrm{MV}(P_1,P_2)=\mathrm{Area}(P_1+P_2)
  -\mathrm{Area}(P_1)-\mathrm{Area}(P_2)=\tfrac32-0-\tfrac12=1$};
\end{tikzpicture}
\caption{Newton polytopes for $F=\{xy-1,\ xy+x-2\}$. Each monomial $x^ay^b$ is
represented by the point $(a,b)$, and the Newton polytope of a polynomial is the
convex hull of its points. The dashed triangles contain all monomials of degree at
most $2$, which a dense system of two quadrics would have, and whose mixed volume
is the B\'ezout number $4$. In two variables, the mixed volume is computed from
the Minkowski sum $P_1+P_2=\{p_1+p_2:p_i\in P_i\}$ as shown.}
\label{fig:newton}
\end{figure}%
Solutions with vanishing coordinates are not counted by the mixed volume. In one
variable, for instance, $x^2-x$ has Newton polytope the segment $[1,2]$, of length
$1$, which counts the root $x=1$ but not $x=0$. They are counted by adding the
origin to every Newton polytope, i.e.\ by allowing a constant term in every
equation \cite{LiWang1996}: for $x^2-x$ this gives the segment $[0,2]$, which
counts both roots. The \emph{polyhedral} start system \cite{HuberSturmfels} has
exactly as many solutions as the mixed volume of the chosen polytopes, so that a
polyhedral homotopy follows one path per potential solution. Since our variables
vanish at physically relevant points (e.g.\ $Y_i=\wp'(u^i)=0$ at the
half-periods), we use its \emph{affine} version, built from the enlarged
polytopes, which follows slightly more paths than the mixed volume.

A solution of $F$ is \emph{nonsingular} if the Jacobian matrix
$\partial F_i/\partial x_j$ is invertible there, and \emph{singular} otherwise.
Homotopy continuation computes nonsingular solutions to high accuracy, whereas
singular endpoints arise at multiple roots and at points of positive-dimensional
components, and require the tools of section~\ref{subsub:NID}. For the systems of
interest here, a genuine BAE solution $\hat u$ is a nonsingular solution of the polynomial
system precisely when it is nondegenerate (i.e.\ $H(\hat u)\neq 0$), provided none of the factors introduced in clearing denominators vanishes there. By ``finite'' solutions we mean
endpoints of paths that do not diverge.

Two refinements reduce the number of paths further, as the toy system
$F=\{x(x^2-2y^2+1),\ y(y^2-2x^2+1)\}$, with B\'ezout number $9$, illustrates.
First, when the system is invariant under a group acting on the variables (here
$x\leftrightarrow y$; for the BAEs, a subgroup of the Weyl group permuting the
variables), one can choose a start system invariant under the same group (here
$\mathcal{S}=\{x^3-1,\ y^3-1\}$), and a single $\gamma$. Paths related by the
group action are then mapped into one another, and it suffices to follow one path
per orbit of start points: here $6$ instead of $9$, since three start points lie
on the diagonal and the other six are exchanged in pairs (this happens e.g.\ in the $A_4$ SYM BAEs). Second, when a reflection symmetry makes an equation
odd in one of the variables (here $x\mapsto-x$ for the first equation; for the
BAEs, $u^i\mapsto-u^i$, under which $S_i\mapsto-S_i$), the equation factorizes,
and the resulting branches can be solved separately, each with fewer paths; the
remaining even factors depend only on squares, which can be eliminated (for the
BAEs, by $S_i^2=1-C_i^2$). Here the branches give $(0,0)$, $(0,\pm i)$, and
$(\pm i,0)$, while on the last one, $x^2-2y^2+1=y^2-2x^2+1=0$, the equations are
linear in $x^2$ and $y^2$, with the single solution $x^2=y^2=1$, i.e.\ the four
points $(\pm1,\pm1)$; all nine solutions are recovered, each branch requiring at
most a handful of paths (section~\ref{subsub:simplif}).

\subsubsection{Numerical irreducible decomposition}
\label{subsub:NID}

Homotopy continuation as described returns the isolated solutions. To detect
positive-dimensional components of the solution set (for us, the continuous
families of BAE solutions) one uses \emph{witness sets}
\cite{SommeseVerscheldeWampler}. The idea is to reduce each component to finitely
many points by slicing it. A component $\mathcal{V}$ of dimension $k$ is cut by a generic
affine subspace $\mathcal{L}$ of codimension $k$, i.e.\ by $k$ random linear
equations added to $F$, in finitely many points. Their number is the
\emph{degree} $\deg \mathcal{V}$: for instance, a generic line meets the circle
$x^2+y^2=1$ in two points, and also the pair of lines $xy=0$, so both curves have
degree two. The points of $\mathcal{V}\cap\mathcal{L}$ are the \emph{witness points} of $\mathcal{V}$,
and they are found by homotopy continuation applied to $F$ together with the
equations of $\mathcal{L}$; the triple $(F,\mathcal{L},\mathcal{V}\cap\mathcal{L})$ is the
witness set.

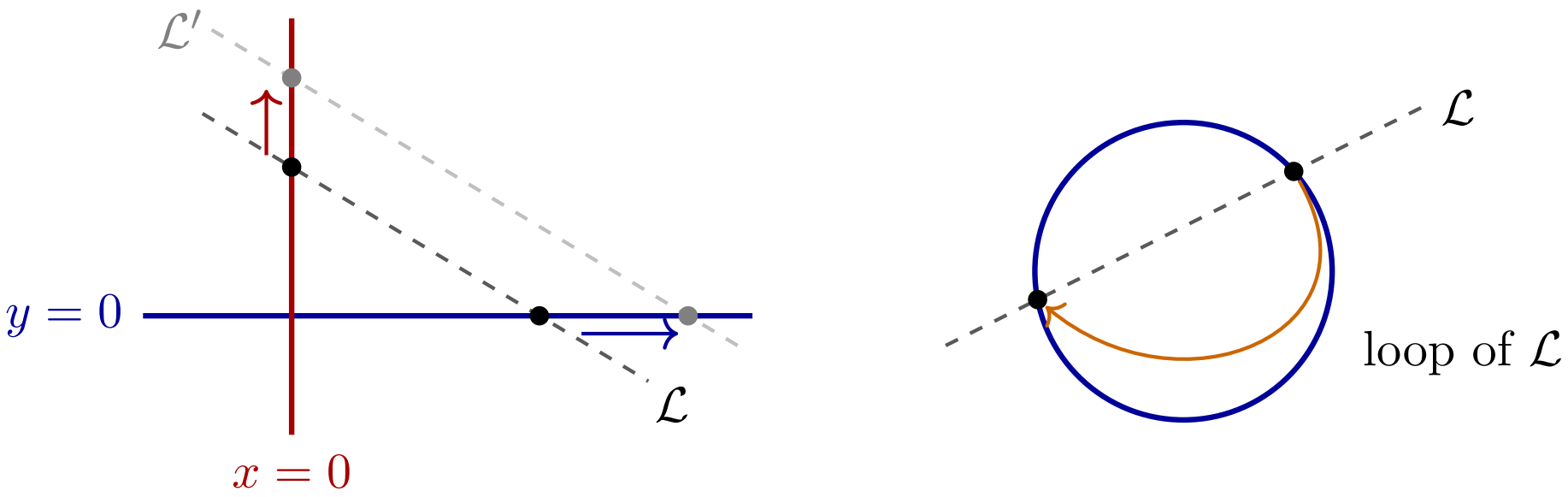
\begin{figure}[ht]
\centering
\begin{tikzpicture}[scale=1.15,
  dot/.style={circle,fill=black,inner sep=1.5pt},
  slice/.style={gray!70!black,dashed,thick}]
\begin{scope}
  \draw[blue!60!black,very thick] (3.1,0)--(-1.0,0) node[left]{\small $y=0$};
  \draw[red!65!black,very thick] (0,2.0)--(0,-0.8) node[below]{\small $x=0$};
  \draw[slice] (-0.6,1.36)--(2.4,-0.44) node[below right,black,inner sep=1pt]{\small $\mathcal{L}$};
  \draw[slice,gray!50] (3.0,-0.2)--(-0.55,1.93) node[left,gray,inner sep=1pt]{\small $\mathcal{L}'$};
  \node[dot] at (1.667,0) {}; \node[dot] at (0,1) {};
  \node[dot,gray] at (2.667,0) {}; \node[dot,gray] at (0,1.6) {};
  \draw[->,thick,blue!60!black] (1.95,-0.12)--(2.6,-0.12);
  \draw[->,thick,red!65!black] (-0.17,1.08)--(-0.17,1.52);
  \node at (1.0,-1.45) {\small (a) $xy=0$: two components};
\end{scope}
\begin{scope}[xshift=6.0cm,yshift=0.3cm]
  \draw[blue!60!black,very thick] (0,0) circle (1);
  \draw[slice] (-1.6,-0.5)--(1.6,1.1) node[right,black]{\small $\mathcal{L}$};
  \node[dot] (p) at (0.7416,0.6708) {}; \node[dot] (q) at (-0.9816,-0.1908) {};
  \draw[->,thick,orange!80!black] (p) to[out=-60,in=-40,looseness=1.6] (q);
  \node[anchor=west] at (1.08,-0.55) {\small loop of $\mathcal{L}$};
  \node at (0,-1.75) {\small (b) $x^2+y^2=1$: one component};
\end{scope}
\end{tikzpicture}
\caption{Witness points and monodromy for two curves of degree two. A generic
line $\mathcal{L}$ meets each curve in two witness points. (a) For $xy=0$, moving
$\mathcal{L}$ to $\mathcal{L}'$ (or along any closed loop) slides each point
along its own line, so the two points are never exchanged: two components.
(b) For the circle, a closed loop of slices passing through complex values and
around a tangent line exchanges the two points: one irreducible component.}
\label{fig:nid}
\end{figure}

The witness points alone do not say whether $\mathcal{V}$ is one piece or several. A
variety is \emph{irreducible} if it is not the union of two smaller varieties: the
circle is irreducible, while $xy=0$ is obviously the union of the lines $x=0$ and $y=0$.
The two cases are told apart by \emph{monodromy}. Moving the slice $\mathcal{L}$
along a closed loop in the space of slices and tracking the witness points, these
come back to the same set, possibly permuted. Points exchanged by some loop lie on
the same irreducible component, while points on different components are never
exchanged \cite{DuffHillJensenLeeLeykinSommars}. The simplest instance is the equation $x^2-s=0$ of section~\ref{subsub:HC}:
along the loop $s=e^{i\alpha}$, $\alpha\in[0,2\pi]$, around the point $s=0$ where
the two roots collide, the root $x=e^{i\alpha/2}$ moves from $1$ to $-1$, so the
two roots are exchanged. For $xy=0$, each witness point stays on its own line however
$\mathcal{L}$ moves, so the algorithm concludes that there are two components of
degree one. For the circle, slicing with the horizontal lines $y=c$ gives the witness points
$x=\pm\sqrt{1-c^2}$, which is the previous example with $s=1-c^2$: the two
points merge when the line is tangent ($c=\pm1$), and a loop of $c$ in the
complex plane around $c=1$ exchanges them, so they lie on a single component of
degree two; see figure~\ref{fig:nid}. In practice,
the witness points of all dimensions are computed at once, and standard tests
certify that the decomposition is complete \cite{SommeseWampler}.

For us, the $A_2$ continuous family of
\cite{Benini:2021ano,GonzalezLezcano:2021nzk} appears as a one-dimensional
component of degree $16$ in the variables $(S_i,C_i,D_i)$, whose $16$ witness
points monodromy shows to form a single irreducible component
(section~\ref{app:sub:A2}).

A caveat is in order. The algorithm decides whether a point lies on a
positive-dimensional component by testing whether the Jacobian of the system
drops rank there, and this test is numerically delicate. Near a solution where
the Jacobian is nearly singular, its smallest singular value is close to zero,
and a tight cluster of isolated solutions is hard to tell apart from a genuine
component. Spurious positive-dimensional components can therefore be reported
when the coefficients or the solutions of the system span many orders of
magnitude, or when solutions nearly coincide. We encounter this for $A_3\cong D_3$, in both of its bases, where the algorithm returns $75$ two-dimensional components which back-substitution shows to be spurious.
Any positive-dimensional component reported by the algorithm should therefore be
confirmed independently, which for us means back-substitution into the original
BAEs at several parameter values.

\subsubsection{Spurious and missing solutions}
\label{subsub:spurious}

The passage from the BAEs to a polynomial system, and back, can both add and lose
solutions, and both effects must be corrected for. We illustrate each with an
elementary example in one variable, where trigonometric functions play the role
of the elliptic ones: the Jacobi functions $\sn(\zeta,m)$ and $\cn(\zeta,m)$ of
appendix~\ref{app:sub:theta-to-jacobi} reduce to $\sin\zeta$ and $\cos\zeta$ as
$m\to0$, i.e.\ as $\omega\to i\infty$.

\paragraph{Spurious solutions.}
Three mechanisms add solutions. First, clearing denominators adds the common
zeros of numerators and denominators: $(x^2-1)/(x-1)=0$ has no solution at $x=1$,
but $x^2-1=0$ does. The insertion of $1=-\theta_1(-x)/\theta_1(x)$ used to reach
\eqref{eq:QinF} in the $\mathcal{N}=4$ route of section~\ref{subsub:specialSYM} is
of this type, and can add solutions on the walls
$\langle\alpha,u\rangle\in\zz+\omega\zz$, where $\theta_1$ vanishes. Second,
raising an equation to a power to clear a radical adds the solutions on which a
Bethe operator equals a nontrivial root of unity instead of $1$. In the running
example, squaring $x=\sqrt{s}$ gives $x^2-s=0$, which also admits $x=-\sqrt{s}$:
for the ``Bethe operator'' $Q=x/\sqrt{s}$, the equation $Q=1$ is replaced by
$Q^2=1$, which admits $Q=-1$. The half-argument formulae
\eqref{eq:jacobi-half}, needed only when the holonomies are expanded along vectors
outside the cocharacter lattice, are of this type: they fix $\sn$, $\cn$, $\dn$
only up to a sign, just as $\cos(\phi/2)=\pm\sqrt{(1+\cos\phi)/2}$. Third,
inverting a single elliptic function leaves a finite ambiguity: $\sin\phi=a$
fixes $\phi$ only up to $\phi\to\pi-\phi$, and likewise for $\sn$ in
\eqref{eq:sninverse}. The pair $(\sin\phi,\cos\phi)$ fixes $\phi$ uniquely, and
in the same way the full set of variables (the pair $(X_i,Y_i)$, or the triple
$(S_i,C_i,D_i)$ at doubled argument) determines $\hat{u}^{\,i}$ uniquely on the torus.
All spurious solutions are removed by back-substitution into the original BAEs,
\eqref{eq:Qoperators} or, for $\mathcal{N}=4$ SYM, \eqref{eq:theta1_BAE},
evaluated numerically at the parameter values used. This is the same pruning
performed by hand in \cite{Fazzi:2026fao} for $B_2\cong C_2$.

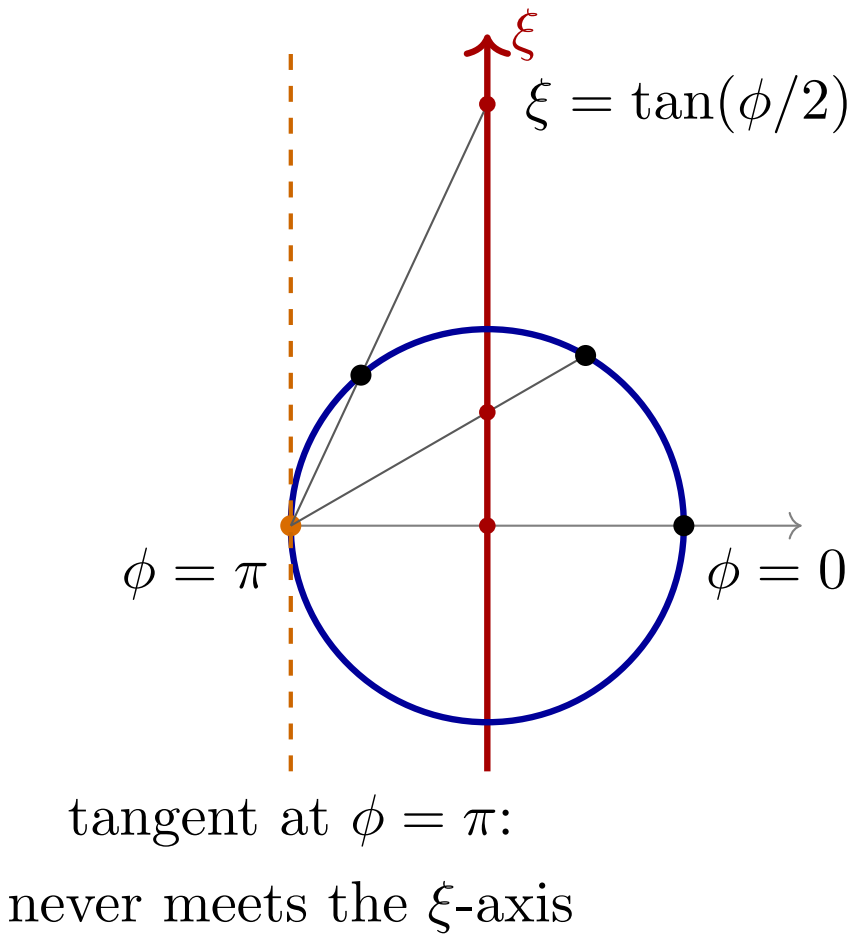
\begin{figure}[ht]
\centering
\begin{tikzpicture}[scale=1.3,
  dot/.style={circle,fill=black,inner sep=1.4pt}]
  \draw[->,gray] (-1,0)--(1.6,0);
  \draw[->,very thick,red!65!black] (0,-1.25)--(0,2.5) node[right]{\small $\xi$};
  \draw[blue!60!black,very thick] (0,0) circle (1);
  \node[dot,orange!85!black] (P) at (-1,0) {};
  \node[below left] at (P) {\small $\phi=\pi$};
  \draw[dashed,orange!80!black,thick] (-1,2.4)--(-1,-1.25)
    node[below,black,align=center,font=\small]{tangent at $\phi=\pi$:\\ never meets the $\xi$-axis};
  \draw[gray!70!black] (-1,0)--(0.5,0.866);
  \node[dot] at (0.5,0.866) {};
  \node[dot,red!65!black,inner sep=1.1pt] at (0,0.577) {};
  \draw[gray!70!black] (-1,0)--(0,2.145);
  \node[dot] at (-0.643,0.766) {};
  \node[dot,red!65!black,inner sep=1.1pt] at (0,2.145) {};
  \node[dot] at (1,0) {};
  \node[below right] at (1,0) {\small $\phi=0$};
  \node[dot,red!65!black,inner sep=1.1pt] at (0,0) {};
  \node[right] at (0.08,2.145) {\small $\xi=\tan(\phi/2)$};
\end{tikzpicture}
\caption{How a change of variables loses a solution. The point
$(\cos\phi,\sin\phi)$ of the unit circle is sent to the point
$\xi=\tan(\phi/2)$ where the line through it and $(-1,0)$ meets the vertical
axis. As $\phi\to\pi$ the line becomes tangent to the circle and $\xi\to\infty$,
so a solution at $\phi=\pi$ has no finite image, and a solution near $\phi=\pi$
has a very large one. The polar points of the elliptic variables play the role
of $\phi=\pi$.}
\label{fig:poles}
\end{figure}

\paragraph{Missing solutions.}
Conversely, some genuine solutions can be lost. The polynomial variables are
elliptic functions of the holonomies, and as such they blow up at certain points
of the torus: $\wp$ and $\wp'$ at $u^i\in\zz+\omega\zz$, and $\sn$, $\cn$, $\dn$ at
doubled argument at their common poles. A BAE solution with one or more holonomy
components at such a point corresponds to infinite values of the polynomial
variables, and is therefore invisible to the polynomial system. The trigonometric
analogue is the substitution $\xi=\tan(\phi/2)$, under which
$\sin\phi=2\xi/(1+\xi^2)$ and $\cos\phi=(1-\xi^2)/(1+\xi^2)$ are rational in
$\xi$, and $\phi=\pi$ sits at $\xi=\infty$ (figure~\ref{fig:poles}). The equation
$\sin\phi=0$ has the two solutions $\phi=0,\pi$, but its polynomial form $\xi=0$
has only the first. Since every nonconstant elliptic function has poles, no
choice of variables avoids this; a different choice only moves the problematic
points elsewhere on the torus. In the example, the shifted variable
$\xi'=\tan((\phi-\pi)/2)$ turns $\sin\phi=0$ into $\xi'=0$, which recovers
$\phi=\pi$ but now loses $\phi=0$. The remedy is to check these points
separately. They are finitely many for each holonomy component, so one sets one
or more components to these values and solves the BAEs for the remaining ones,
by the same method. Alternatively, one can repeat the computation in variables
shifted by a half or a quarter period (see \eqref{eq:jacobi-shift}), in which the
problematic points are regular. A milder version of the same issue arises for
solutions lying close to such a point. The corresponding values of the polynomial
variables are large: for $\sin\phi=\varepsilon$ with $\varepsilon$ small, the
roots are $\xi\simeq\varepsilon/2$ and $\xi\simeq2/\varepsilon$. The numerical
solver may then classify such solutions as diverging or singular, so these
candidates must be rechecked rather than discarded (this happens e.g.\ in $C_4$ SYM).

\section{Results}
\label{sec:results}

\subsection{The polynomial equations for \texorpdfstring{$\mathcal{N}=4$}{N=4} SYM}
\label{sub:N4eqs}

In $\mathcal{N}=1$ language, 4D $\mathcal{N}=4$ SYM with gauge algebra $\alg$ is a
single-node theory (i.e.\ $n_\text{G}=1$) with $n_\chi=3$ adjoint chiral multiplets $X_{1,2,3}$,
superpotential $W=\Tr X_1[X_2,X_3]$, and R-charges satisfying $r_1+r_2+r_3=2$.
The constraint \eqref{eq:Wconstraint} on the chemical potentials then reads
\begin{equation}\label{eq:Delta_constraint}
    \Delta_1+\Delta_2+\Delta_3-2\omega\in\zz\ ,
\end{equation}
which we solve as $\Delta_3=2\omega-\Delta_1-\Delta_2$. The nonzero adjoint weights
are the roots, which we group into pairs $\pm\alpha$ with $\alpha>0$ for a choice
of simple roots; the zero weights enter with exponent zero and drop out. Rewriting
$P$ in terms of $\theta_1$ via \eqref{eq:Ptheta1}, and using the quasi-periodicity
of $\theta_1$ to trade $\Delta_3$ for $-\Delta_1-\Delta_2$, the Bethe operators
\eqref{eq:Qoperators} become
\begin{equation}\label{eq:theta1_BAE}
    Q_i=\prod_{\alpha>0}\left(-\,
    \frac{\theta_1(-\langle\alpha,u\rangle+\Delta_1)\,\theta_1(-\langle\alpha,u\rangle+\Delta_2)\,
    \theta_1(-\langle\alpha,u\rangle-\Delta_1-\Delta_2)}
    {\theta_1(\langle\alpha,u\rangle+\Delta_1)\,\theta_1(\langle\alpha,u\rangle+\Delta_2)\,
    \theta_1(\langle\alpha,u\rangle-\Delta_1-\Delta_2)}\right)^{\alpha_i}\ ,
\end{equation}
for $i=1,\ldots,r$. This is the form in which the BAEs of $\mathfrak{su}(N)$ usually
appear, starting with \cite{Benini:2018ywd}. As in \cite{Fazzi:2026fao}, we
abbreviate the per-root factor as
\begin{equation}\label{eq:Fdef}
    \mathcal{F}(x)\coloneqq-\,\frac{\theta_1(-x+\Delta_1)\,\theta_1(-x+\Delta_2)\,
    \theta_1(-x-\Delta_1-\Delta_2)}
    {\theta_1(x+\Delta_1)\,\theta_1(x+\Delta_2)\,\theta_1(x-\Delta_1-\Delta_2)}\ ,
\end{equation}
so that the BAEs read $Q_i=\prod_{\alpha>0}\mathcal{F}(\langle\alpha,u\rangle)^{\alpha_i}=1$.

Since all matter is adjoint, $\Lambda_\text{mat}$ is the coweight lattice, and the reduced
presentation of section~\ref{subsub:choices} corresponds to the adjoint form of the gauge
group. For $\mathfrak{su}(N)$ this is $\mathrm{PSU}(N)$, and the reduced presentation
reproduces the reduced BAEs of \cite{Benini:2021ano}, obtained there from the
$\mathrm{SU}(N)$ BAEs by keeping a single sector of solutions, the one with
$\lambda=N(N-1)/2\mod N$ in their notation. Different primitive bases of the coweight
lattice, such as the $\boldsymbol{\alpha}$-basis and the star basis of
section~\ref{subsub:basischoice}, give the same solutions in different coordinates. For $\alg$ of type $C$ and $D$, however, the reduced presentation does not minimize the
complexity of the polynomial system, and we solve the BAEs on the lattice $\zz^N$, in the
orthonormal basis, filtering the solutions as in section~\ref{subsub:choices}.

\subsubsection{Specialization of the polynomial method}
\label{subsub:specialSYM}

For $\mathcal{N}=4$ SYM there is an alternative to the general route of
section~\ref{sub:general_algo}, which leads to polynomial systems of much lower
degree. It rests on two features. First, the matter is vector-like, so the factors
of opposite weights $\pm\alpha$ combine into the single per-root factor
$\mathcal{F}(\langle\alpha,u\rangle)$ of \eqref{eq:theta1_BAE}. Second,
$\mathcal{F}$ is elliptic on its own, i.e.\ without the factors of the other
roots.\footnote{From now on, we will always use $\mathcal{F}$ to denote nontrivial elliptic blocks for any theory (if they are present).} Each per-root factor can therefore be made rational independently, by
elliptic-function identities, instead of reconstructing the whole Bethe operator
from its zeros and poles. The construction has four steps.

The first step, following \cite{Benini:2021ano}, separates the dependence on the
holonomies from that on the chemical potentials. Define, as in
\cite[Eq.~(3.2)]{Benini:2021ano},
\begin{equation}\label{eq:fdef}
    f(x)\equiv f(x;\Delta,\omega)\coloneqq\theta_1(x)\,\theta_1(x+\Delta_1)\,
    \theta_1(x+\Delta_2)\,\theta_1(x-\Delta_1-\Delta_2)
    =\sum_{j=1}^{4}c_j\,\theta_j(2x)\ ,
\end{equation}
where the coefficients
\begin{equation}\label{eq:cdef}
    c_j\coloneqq\begin{cases}
        -\tfrac12\,\theta_j(\Delta_1)\,\theta_j(\Delta_2)\,
        \theta_j(\Delta_1+\Delta_2)\ , & j\in\{1,2,4\}\ ,\\[1ex]
        +\tfrac12\,\theta_j(\Delta_1)\,\theta_j(\Delta_2)\,
        \theta_j(\Delta_1+\Delta_2)\ , & j=3\ ,
    \end{cases}
\end{equation}
carry all the dependence on the chemical potentials. Multiplying each per-root
factor by $1=-\theta_1(-x)/\theta_1(x)$, valid away from the zeros
$x\in\zz+\omega\zz$ of $\theta_1$, gives $\mathcal{F}(x)=f(-x)/f(x)$, so that the
BAEs become
\begin{equation}\label{eq:QinF}
    Q_i=\prod_{\alpha>0}\left(\frac{f(-\langle\alpha,u\rangle)}{f(\langle\alpha,u\rangle)}
    \right)^{\alpha_i}=1\ ,\quad i=1,\ldots,r\ .
\end{equation}
From here on, the chemical potentials enter only through the constants $c_j$,
which we treat as numerical parameters. They are not independent: since
$\theta_1(0)=0$, the condition $f(0)=0$ gives
\begin{equation}\label{eq:c-relation}
    \theta_2(0)\,c_2+\theta_3(0)\,c_3+\theta_4(0)\,c_4=0\ .
\end{equation}

The second step expresses $f$ through the Jacobi elliptic functions, which are
more convenient here than the $\wp,\wp'$ of section~\ref{sub:general_algo}. By the
dictionary \eqref{eq:theta-to-jacobi} and the prefactors \eqref{eq:prefactors} of
appendix~\ref{app:sub:theta-to-jacobi}, in the normalization
$\sn(x)\equiv\sn(2K(m)\,x,m)$ with $m$ as in \eqref{eq:m-def},
\begin{equation}\label{eq:fJacobi}
    \frac{f(x)}{\theta_4(2x)}
    =c_1\frac{\theta_2(0)}{\theta_3(0)}\,\sn(2x)
    +c_2\frac{\theta_2(0)}{\theta_4(0)}\,\cn(2x)
    +c_3\frac{\theta_3(0)}{\theta_4(0)}\,\dn(2x)
    +c_4\ .
\end{equation}
Eliminating $c_4$ by \eqref{eq:c-relation}, the right-hand side becomes
$c_3\,\tfrac{\theta_3(0)}{\theta_4(0)}\,\varphi(x)$, with
\begin{equation}\label{eq:f-sub}
    \varphi(x)\coloneqq d_1\,\sn(2x)+d_2\big(\cn(2x)-1\big)+\big(\dn(2x)-1\big)\ ,
\end{equation}
and
\begin{equation}\label{eq:d12}
    d_1\coloneqq\frac{c_1\,\theta_2(0)\,\theta_4(0)}{c_3\,\theta_3(0)^2}\ ,
    \quad
    d_2\coloneqq\frac{c_2\,\theta_2(0)}{c_3\,\theta_3(0)}\ .
\end{equation}
Since $\theta_4$ is even, the prefactor $\theta_4(2x)$ cancels in the ratio
entering \eqref{eq:QinF}, as does the constant $c_3\,\theta_3(0)/\theta_4(0)$, so
that
\begin{equation}\label{eq:atomic}
    \frac{f(-x)}{f(x)}=\frac{\varphi(-x)}{\varphi(x)}
    =\frac{-d_1\,\sn(2x)+d_2\big(\cn(2x)-1\big)+\big(\dn(2x)-1\big)}
          {d_1\,\sn(2x)+d_2\big(\cn(2x)-1\big)+\big(\dn(2x)-1\big)}\ .
\end{equation}
In other words, in \eqref{eq:QinF} we can just perform the substitution
\begin{equation}\label{eq:substitution1}
    f(x) \longmapsto \varphi(x).
\end{equation}
Together with
$m$, the two constants $d_{1,2}$ encode the three independent parameters
$(\Delta_1,\Delta_2,\omega)$.

The third step reduces every Jacobi function to functions of single holonomy
components. In a primitive basis $\{v_i\}$,
$\langle\alpha,u\rangle=\sum_j\alpha_j u^j$ with integer $\alpha_j$
(section~\ref{subsub:eqs}), and repeated use of the addition and multiplication
theorems of appendix~\ref{app:sub:jacobi-addmult} expresses $\sn$, $\cn$, $\dn$ at
$2\langle\alpha,u\rangle$ through their values at the $2u^j$.

The fourth step is the substitution
\begin{equation}\label{eq:SCDdef}
    S_i\coloneqq\sn(2u^i)\ ,\quad C_i\coloneqq\cn(2u^i)\ ,\quad
    D_i\coloneqq\dn(2u^i)\ ,
\end{equation}
which are elliptic on $E$ and subject to the Pythagorean
identities of appendix~\ref{app:sub:jacobi-pyth},
\begin{equation}\label{eq:pythagoras}
    S_i^2+C_i^2=1\ ,\quad m\,S_i^2+D_i^2=1\ .
\end{equation}
After clearing denominators, the BAEs become a polynomial system in the
$(S_i,C_i,D_i)$ whose coefficients depend only on $d_1$, $d_2$, and $m$:
\begin{equation}\label{eq:BAE_poly}
    \begin{cases}
        \mathcal{N}_i(S_j,C_j,D_j)-\mathcal{D}_i(S_j,C_j,D_j)=0\ ,\\
        S_i^2+C_i^2-1=0\ ,\\
        m\,S_i^2+D_i^2-1=0\ ,
    \end{cases}
    \quad i=1,\ldots,r\ .
\end{equation}
Here $\mathcal{N}_i(S_j,C_j,D_j)$, respectively $\mathcal{D}_i(S_j,C_j,D_j)$, comes from the numerator, respectively denominator, of the Bethe operators \eqref{eq:QinF} expressed in terms of $\varphi$ (after clearing denominators), which in turn is a function of $\sn,\cn,\dn$. This is the $\mathcal{N}=4$ counterpart of \eqref{eq:generic_polynomial_system} (using the elliptic basis $\sn, \cn,\dn$ rather than $\wp, \wp'$), and the object we study in
this section.

To recover the holonomies of a solution of the above system, note that the triple $(S_i,C_i,D_i)$
determines $\hat{u}^{\,i}$ uniquely modulo $\zz+\omega\zz$, the common period lattice
of $\sn$, $\cn$, $\dn$ at doubled argument. In practice one inverts $\sn$ on the
principal branch, $\tilde u^i\coloneqq\tfrac12\sn^{-1}(S_i)$, which leaves the four
candidates
\begin{equation}\label{eq:sninverse}
    \hat{u}^{\,i}\in\Big\{\tilde u^i,\ \tfrac12-\tilde u^i\Big\}+\Big\{0,\ \tfrac{\omega}{2}\Big\}
    \pmod{\zz+\omega\zz}\ ,
\end{equation}
among which $C_i$ and $D_i$ select the correct one. Finally, as discussed in
section~\ref{subsub:spurious}, the solutions on the walls
$\langle\alpha,u\rangle\in\zz+\omega\zz$ that the insertion of
$1=-\theta_1(-x)/\theta_1(x)$ may add are removed by back-substitution into
\eqref{eq:theta1_BAE}. Moreover, the solutions with some $\hat{u}^{\,i}$ at the common
poles of $\sn$, $\cn$, $\dn$ at doubled argument,
$\hat{u}^{\,i}\in\{\tfrac{\omega}{4},\tfrac{3\omega}{4},\tfrac12+\tfrac{\omega}{4},
\tfrac12+\tfrac{3\omega}{4}\}$, are found by a separate solve. Together, the
pruned solutions of \eqref{eq:BAE_poly} and the pole solutions account for all
solutions of the original BAEs.

Two remarks are in order. First, the $2r$ quadratic constraints in
\eqref{eq:BAE_poly} cut out an $r$-dimensional space, a copy of the torus, on
which the $r$ equations $\mathcal{N}_i-\mathcal{D}_i=0$ have generically isolated solutions.
Second, the physical solutions are orbits under the group
$\mathcal{S}_\text{gauge}$ of \eqref{eq:Sgauge}, which acts on the $u^i$, and
hence on the $(S_i,C_i,D_i)$.

\subsubsection{Simplification tricks}
\label{subsub:simplif}

\paragraph{Pairs of arguments.}

Whenever two positive roots $\alpha,\beta$ give a pair of arguments
$\langle\alpha,u\rangle=a+b$, $\langle\beta,u\rangle=a-b$, the product of the
corresponding factors simplifies considerably. By the addition theorems of
appendix~\ref{app:sub:jacobi-addmult} (equivalently, Riemann's three-term identities
\eqref{eq:theta-threeterm}), the function $\varphi$ of \eqref{eq:f-sub} satisfies
\begin{equation}\label{eq:ff_quartic}
    \varphi(a+b)\,\varphi(a-b)
    =\frac{\Sigma(2a,2b)+\Omega(2a,2b)}{1-m\,\sn^2(2a)\,\sn^2(2b)}\ ,
\end{equation}
with
\begin{subequations}\label{eq:SigmaOmega}
    \begin{align}
        \Sigma(x,y) &\coloneqq d_1^2\big(\sn^2(x)-\sn^2(y)\big)
        +d_2^2\big(\cn(x)-\cn(y)\big)^2+\big(\dn(x)-\dn(y)\big)^2\nonumber \\
        &\quad\ +2d_2\Big[\big(\cn(x)\cn(y)-1\big)\big(\dn(x)\dn(y)-1\big)
        -m\,\sn^2(x)\,\sn^2(y)\Big]\ ,\\
        \Omega(x,y) &\coloneqq 2d_1\,\sn(x)\Big[d_2\,\dn(y)\big(\cn(x)-\cn(y)\big)
        +\cn(y)\big(\dn(x)-\dn(y)\big)\Big]\ .
    \end{align}
\end{subequations}
Here $\Sigma$ is even in both arguments, while $\Omega$ is odd in $x$ and even in
$y$, so that $a\mapsto-a$ exchanges $\Sigma+\Omega$ and $\Sigma-\Omega$. The
denominator in \eqref{eq:ff_quartic} is even in both arguments, and cancels in
the ratios entering the BAEs:
\begin{equation}\label{eq:pair_ratio}
    \frac{f(a+b)\,f(a-b)}{f(-a-b)\,f(-a+b)}
    =\frac{\Sigma(2a,2b)+\Omega(2a,2b)}{\Sigma(2a,2b)-\Omega(2a,2b)}\ .
\end{equation}
In particular, for such $\pm$ pairs of arguments, we get an improved substitution rule
\begin{equation}\label{eq:substitution2}
    f(a+b)f(a-b) \longmapsto \Sigma(2a,2b)+\Omega(2a,2b).
\end{equation}
Indeed, when $a$ and $b$ are single holonomy components, $\Sigma$ and $\Omega$ are
quartic polynomials in the variables \eqref{eq:SCDdef}, whereas expanding each of
$f(a\pm b)$ by the addition theorems and multiplying would give polynomials
of degree eight. It is therefore advantageous to first identify all such pairs
and apply \eqref{eq:pair_ratio}, and only then to treat the remaining factors with
the addition theorems.

\paragraph{Parity reduction.}

In the orthonormal basis $\{e_i\}$ used for the $BC\!D$ series
(section~\ref{subsub:basischoice}), the positive roots are $e_i\pm e_j$ with $i<j$, together
with $e_i$ for type $B$ and $2e_i$ for type $C$. The roots $e_i\pm e_j$ give pairs of
arguments as above, and by \eqref{eq:pair_ratio} with $a=u^i$ and $b=u^j$ each pair
contributes $(\Sigma-\Omega)/(\Sigma+\Omega)$ at $(2u^i,2u^j)$ to $Q_i$, for every
$j\neq i$. For type $D$ these are all the roots, and with the substitution
\eqref{eq:substitution2} the polynomials of \eqref{eq:BAE_poly} become
\begin{equation}\label{eq:pair_BAE}
    \mathcal{N}_i=\prod_{j\neq i}\big(\Sigma-\Omega\big)(2u^i,2u^j)\ ,\quad
    \mathcal{D}_i=\prod_{j\neq i}\big(\Sigma+\Omega\big)(2u^i,2u^j)\ .
\end{equation}
For type $B$, the root $e_i$ multiplies $\mathcal{N}_i$ and $\mathcal{D}_i$ by $\varphi(-u^i)$ and
$\varphi(u^i)$, where by \eqref{eq:f-sub}
\begin{equation}\label{eq:Phi_single}
    \varphi(\pm u^i)=\pm d_1S_i+d_2(C_i-1)+(D_i-1)\ .
\end{equation}
For type $C$, the root $2e_i$ multiplies them by $\varphi(-2u^i)^2$ and
$\varphi(2u^i)^2$. The double-argument formulae \eqref{eq:jacobi-double} give
\begin{equation}
    \varphi(\pm2u^i)=\frac{2S_i}{1-m\,S_i^4}
    \Big(\pm d_1C_iD_i-\big(d_2D_i^2+m\,C_i^2\big)S_i\Big)\ ,
\end{equation}
and since the prefactor is common to both signs, the factors entering $\mathcal{N}_i$ and $\mathcal{D}_i$
are $\big(d_1C_iD_i\pm(d_2D_i^2+m\,C_i^2)S_i\big)^2$ respectively.

Changing the sign of $S_i$ at fixed $C_i$ and $D_i$ amounts to $u^i\mapsto-u^i$, since
$\sn$ is odd while $\cn$ and $\dn$ are even. By the parities of $\Sigma$ and $\Omega$, this
leaves every $\Sigma(2u^i,2u^j)$ unchanged and flips the sign of every
$\Omega(2u^i,2u^j)$, and it exchanges the factors of the root $e_i$ or $2e_i$ in $\mathcal{N}_i$
and $\mathcal{D}_i$. Hence
\begin{equation}\label{eq:parity_split}
    \mathcal{N}_i\big|_{S_i\to-S_i}=\mathcal{D}_i\ ,
\end{equation}
so that $\mathcal{N}_i-\mathcal{D}_i$ is odd in $S_i$, and thus divisible by it. Every other $S_j$ enters only
through $\Sigma(2u^i,2u^j)$ and $\Omega(2u^i,2u^j)$, which are even in their second
argument, hence only through $S_j^2$. The quotient $(\mathcal{N}_i-\mathcal{D}_i)/S_i$ therefore depends on
the $S$'s only through their squares, and \eqref{eq:pythagoras} turns it into a
polynomial in the $C$'s and $D$'s alone. For types $B$ and $C$ this is expected, since
$u^i\mapsto-u^i$ is a Weyl reflection. For type $D$ it is an outer automorphism, as the
Weyl group only changes even numbers of signs, but \eqref{eq:parity_split} holds all the
same, since it only relies on the form of \eqref{eq:pair_BAE}.

The $i$-th equation is therefore solved either by $S_i=0$ or by $(\mathcal{N}_i-\mathcal{D}_i)/S_i=0$, and
the system \eqref{eq:BAE_poly} splits into branches, labeled by the subset
$I\subseteq\{1,\ldots,r\}$ of indices with $S_i=0$. For $i\in I$, \eqref{eq:pythagoras}
gives $C_i,D_i\in\{\pm1\}$, so that $\hat u^{\,i}$ is one of the four half-periods
$\{0,\tfrac12,\tfrac\omega2,\tfrac{1+\omega}2\}$. Once these are chosen, the remaining
unknowns $C_j$ and $D_j$ solve
\begin{equation}\label{eq:branch_system}
    \frac{\mathcal{N}_j-\mathcal{D}_j}{S_j}=0\ ,\quad D_j^2-m\,C_j^2-(1-m)=0\ ,\quad j\notin I\ ,
\end{equation}
the second equation being \eqref{eq:pythagoras} with $S_j$ eliminated. Each branch is
solved separately by homotopy continuation (section~\ref{subsub:HC}), in $2(r-|I|)$
unknowns instead of $3r$ and with far fewer paths. Each of its solutions fixes the $S_j$
up to sign, and so gives $2^{\,r-|I|}$ points, related by the reflections
$u^j\mapsto-u^j$. As for any solution of the polynomial system, these are kept only if
they pass the back-substitution of section~\ref{subsub:spurious}.

\subsubsection{Choice of basis for simple gauge algebras}
\label{subsub:basischoice}

Whatever the global form and the basis, we start from the BAEs \eqref{eq:QinF}, apply
\eqref{eq:substitution2} to every pair of arguments, and treat the remaining factors by
\eqref{eq:substitution1} and the addition theorems. The degree of the resulting polynomial
system \eqref{eq:BAE_poly} depends on the lattice $L$ and on its primitive basis
$\{v_i\}$ through three quantities:
\begin{itemize}
    \item the total exponent
    \begin{equation}\label{eq:totalexpN4}
        \mathrm{TotalExp}_{\alg}(L,\{v_i\})\coloneqq\max_{1\leq i\leq r}\
        \sum_{\alpha>0}|\alpha_i|\ ,
    \end{equation}
    to be minimized;
    \item the number of additions in the arguments, $\sum_{\alpha>0}(n_\alpha-1)$ with
    $n_\alpha$ the number of nonzero $\alpha_i$, to be minimized, since the additions
    outside the pairs call for the addition theorems, which raise the degree quickly;
    \item the number of pairs of positive roots giving arguments $u^i\pm u^j$, to be
    maximized, since each pair is treated by \eqref{eq:pair_ratio} without addition
    theorems.
\end{itemize}
Since the index does not depend on these choices (section~\ref{subsub:choices}), we take
for each $\alg$ the one of lowest degree:
\begin{itemize}
    \item \emph{Type $A$}: adjoint lattice with the star basis, in which the coordinates
    are $u^k=\langle e_1-e_{k+1},u\rangle$, $k=1,\ldots,N-1$. No pairs are available
    (except for $A_3\cong D_3$), so we minimize the total exponent,
    $\mathrm{TotalExp}=N-1$ for $\mathfrak{su}(N)$.
    \item \emph{Type $B$}: adjoint lattice $\zz^N$ with the orthonormal basis:
    $\mathrm{TotalExp}=2N-1$, every addition paired.
    \item \emph{Type $C$}: simply connected lattice $\zz^N$ with the orthonormal basis:
    $\mathrm{TotalExp}=2N$, every addition paired.
    \item \emph{Type $D$}: the $\mathrm{SO}(2N)$ lattice $\zz^N$ with the orthonormal
    basis: $\mathrm{TotalExp}=2N-2$, every addition paired.
    \item \emph{$G_2$}: the unipotent basis of \cite{Fazzi:2026fao}:
    $\mathrm{TotalExp}=6$, one pair.
    \item \emph{$F_4$}: the basis $\{e_2-e_3,\,e_2-e_4,\,e_2+e_4,\,e_1-e_4\}$ of long
    roots: $\mathrm{TotalExp}=16$ (the minimum), two pairs.\footnote{We do not report $F_4$ results in this section: the
    polynomial method applies, but solving the resulting system would require a more
    powerful cluster.}
    \item \emph{Type $E$}: adjoint lattice with the basis drawn from the minuscule orbit
    of $\varpi_1^\vee$ for $E_6$ and of $\varpi_7^\vee$ for $E_7$, and from the root orbit
    for $E_8$: $\mathrm{TotalExp}=16$, $27$, $58$, respectively. Since no pairs exist,
    this is optimal.
\end{itemize}
For all types except $C$ and $D$, the optimal lattice is the coweight lattice
$\Lambda_\text{mat}$, and the presentation is reduced; for $G_2$, $F_4$ and $E_8$ it is
the only lattice. For types $C$ and $D$, instead, $\zz^N$ has index $2$ in the coweight
lattice, which also contains $v=\tfrac12(e_1+\cdots+e_N)$, and the solutions are filtered
as in section~\ref{subsub:choices}. On every solution, \eqref{eq:QinF} with $\alpha_i$
replaced by $\langle\alpha,v\rangle$ equals $\pm1$, and the solutions on which it equals
$-1$ are discarded. The remaining ones come in groups of four, related by the shifts by
$v$ and $\omega v$, and we keep one of each group.

\subsection{\texorpdfstring{$\Nfour$}{N=4} SYM results}
\label{sub:N4results}

We have applied the method to every classical simple gauge algebra of rank at most four,
to the simply-laced ones of rank five, and to the exceptional $G_2$, together with the
semisimple $D_2\cong A_1\oplus A_1$. All computations are performed at a single
generic point of parameter space,
\begin{equation}\label{eq:parpoint}
    \omega=1.82\,i\ ,\quad \Delta_1=0.421+0.411\,i\ ,\quad
    \Delta_2=0.34+\tfrac{i}{3}\ ,
\end{equation}
corresponding through \eqref{eq:m-def} and \eqref{eq:d12} to $m\approx 0.0512$,
$d_1\approx-0.6835+0.3551\,i$, and $d_2\approx-0.1282-0.5863\,i$. As an independent
check, we evaluate the index directly from the integral \eqref{eq:int_formula}
over the real torus $\mathfrak{h}_\rr/L$, by the trapezoidal rule,\footnote{That is, the integrand is
averaged over a uniform grid of $M$ points in each direction of the real torus.
Since the integrand is periodic, the integral is its Fourier zero mode, and the
grid average differs from it only by the Fourier modes with momenta in
$M\zz^{r}$. For an integrand that is analytic in a strip around the real torus,
as here, these modes are exponentially suppressed in $M$, so the error decreases
exponentially with $M$, and doubling $M$ gives a reliable estimate of it.} which converges exponentially for a
smooth periodic integrand. When no continuous family is present, the sum
\eqref{eq:BAformula-phys} over the isolated solutions must reproduce this value.
The results are summarized in table~\ref{tab:poly}. The full lists of solutions, in the bases of section~\ref{subsub:basischoice}, are provided as
ancillary files with the \texttt{arXiv} submission, together with the details of each computation
(number of paths, the separate solve at the poles of the Jacobi functions, and the
independent Newton searches). As in section~\ref{subsub:physsol}, we count physical solutions, i.e.\ Weyl orbits in the
reduced presentation.

\begin{table}[ht!]
\centering\small
\setlength{\tabcolsep}{5pt}
\renewcommand{\arraystretch}{1.2}
\begin{tabular}{@{}lccl@{}}
\toprule
$\alg$ & \makecell{\# isolated \\ (rational + irrational)}
& \makecell{\# families \\ (complex dimension $\ell_\cc$)} & status \\
\midrule
$A_1\cong B_1\cong C_1$ & $3+0$ & $0$ & known \cite{Benini:2021ano} \\
$A_2$ & $4+0$ & $1$ ($1$) & known \cite{Benini:2021ano} \\
$A_3\cong D_3$ & $7+0$ & $3$ ($1$) & \makecell[l]{confirms conj.\ of \cite{ArabiArdehali:2019orz,Benini:2021ano},\\ saturates $\ell_\cc$ bound of \cite{ArabiArdehali:2019orz}}\\
$A_4$ & $6+0$ & $9$ ($1$) & \makecell[l]{confirms conj.\ of \cite{ArabiArdehali:2019orz,Benini:2021ano},\\ saturates $\ell_\cc$ bound of \cite{ArabiArdehali:2019orz}}\\
$A_5$ & $12+0$ & $1$ ($2$) $+\,57$ ($1$) & \makecell[l]{confirms conj.\ of \cite{ArabiArdehali:2019orz,Benini:2021ano},\\ saturates $\ell_\cc$ bound of \cite{ArabiArdehali:2019orz}}\\
\addlinespace
$B_2\cong C_2$ & $3+12$ & $0$ & known \cite{Fazzi:2026fao} \\
$B_3$ & $1+45$ & $0$ & new \\
$C_3$ & $0+47$ & $0$ & new \\
$B_4$ & $0+151$ & $0$ & new \\
$C_4$ & $3+157$ & $0$ & new \\
\addlinespace
$D_2\cong A_1\oplus A_1$ & $9+0$ & $0$ & \makecell[l]{known \cite{Fazzi:2026fao} \\ (two copies of $A_1$ HL)} \\
$D_4$ & $10+28$ & $1$ ($2$) & new \\
$D_5$ & $3+57$ & $9$ ($1$) & new \\
\addlinespace
$G_2$ & $1+28$ & $0$ & \makecell[l]{confirms completeness \\ of \cite{Fazzi:2026fao}} \\
\bottomrule
\end{tabular}
\caption{BAE solutions of $\mathcal{N}=4$ SYM at the parameter point \eqref{eq:parpoint}.
The second column gives the number of contributing isolated physical solutions, i.e.\ of
Weyl orbits in the reduced presentation (section~\ref{subsub:physsol}), split into
rational ones, all of whose coordinates are rational combinations of $1$ and $\omega$,
and irrational ones; in type $A$ the rational solutions are the Hong--Liu (HL) ones. The
third column gives the number of continuous families and, in parentheses, their complex
dimension $\ell_\cc$. In the last column, ``known'' means that the complete set of solutions was
known before, and ``new'' that it is determined here for the first time. The HL conjecture
of \cite{ArabiArdehali:2019orz,Benini:2021ano} states that the HL solutions exhaust the
isolated ones. Complete lists of the solutions, in the bases of
section~\ref{subsub:basischoice}, are provided as ancillary files.}
\label{tab:poly}
\end{table}

\paragraph{Low rank.}
For $A_1$, $A_2$, $D_2$, and $B_2\cong C_2$ the method reproduces the known Bethe
roots \cite{Benini:2021ano,GonzalezLezcano:2021nzk,Fazzi:2026fao}, in number and in value. The case $A_1$
can be followed by hand (see appendix~\ref{app:A1A2}): in terms of $S=\sn(2u)$, $C=\cn(2u)$, $D=\dn(2u)$, the
BAE \eqref{eq:QinF} collapses to $d_1S=0$, whose four solutions
$(S,C,D)=(0,\pm1,\pm1)$ are the four half-periods $u\in\{0,\tfrac12,\tfrac{\omega}{2},
\tfrac{1+\omega}{2}\}$; the first lies on the wall and does not contribute, and
the other three are the HL solutions for $N=2$. The one-dimensional family of $A_2$ \cite{Benini:2021ano} appears in the numerical
irreducible decomposition as a single irreducible curve of degree $16$
(section~\ref{subsub:NID}), on which $H$ vanishes identically. For $G_2$, where $29$ Weyl orbits had been found by a random Newton search in
\cite{Fazzi:2026fao} without a proof of completeness, the polynomial method finds
the same $29$ orbits and no family, and the isolated sum reproduces the index to
high precision: the $29$ orbits are all.

\paragraph{Type $A$: only HL solutions.}
For $A_3$, $A_4$, and $A_5$ the isolated BAE solutions are exactly the HL solutions,
$\sigma_1(N)=7$, $6$, and $12$ in number for $N=4$, $5$, $6$. They are rational,
and each has a Weyl orbit of size $(N-1)!$, i.e.\ a stabilizer of order $N$, the subgroup of $E$ on which the holonomies sit. We find no
isolated solution beyond them, in agreement with the conjecture of
\cite{ArabiArdehali:2019orz,Benini:2021ano}. Continuous families are present at
every rank $N-1\geq2$: the isolated sum differs from the index for $A_2,\ldots,A_5$. $A_5$ is the first case to have families of both dimension one and
two; the latter saturates the bound $(\ell_\cc+1)(\ell_\cc+2)\leq2N$ on the complex dimension
$\ell_\cc$ of the families conjectured in \cite[Sec.~4.3.2]{ArabiArdehali:2019orz}.

\paragraph{Types $B$, $C$, $D$: many new, mostly irrational solutions.}
For $B_3$, $C_3$, $B_4$, $C_4$, $D_4$, and $D_5$ we determine, to our knowledge for the first time, the complete solution sets. Unlike in type $A$, they are mostly irrational: their
coordinates are not rational combinations of $1$ and $\omega$, and move with the
chemical potentials. Many of them have at least one coordinate
$\langle\alpha_k,u\rangle$ at a half-period. In types $B$ and $C$ there is no
continuous family up to rank four,
 and, as expected, the isolated sum reproduces the index, to high numerical precision. The solution sets are
therefore complete at this point, and the Bethe Ansatz formula holds with the
isolated roots alone. Type $D$ differs: $D_4$ has a two-dimensional family, on
which $\mathcal{Z}$ is finite and nonzero while $H=0$, which must therefore account for the entire difference between the isolated sum and the index. With that of $A_5$, it is, to our knowledge, one of the first two-dimensional families of BAE solutions of SYM. Families are also present for $D_5$ ($9$ one-dimensional ones). The $38$ orbits of $D_4$ organize into $7$
triples and $17$ singlets of the triality group $S_3$, a nontrivial check of
completeness, as anticipated in \cite[Sec.~2.3.1]{Fazzi:2026fao}.

\paragraph{S-duality.}
$\mathcal{N}=4$ SYM with gauge algebra $\mathfrak{so}(2N+1)$ is S-dual to the theory with
$\mathfrak{usp}(2N)$, and since the index does not depend on the gauge coupling, the two
indices must coincide. They do: the integrals of $B_3$ and $C_3$, and of $B_4$ and $C_4$,
agree to $6\times10^{-11}$ and $3\times10^{-10}$, respectively, and so do the isolated sums,
within the accuracy discussed above. The comparison extends to the individual solutions,
although the BAEs of the two theories are different equations: every physical solution of
$B_N$ corresponds to one or two physical solutions of $C_N$ with the same total
contribution to \eqref{eq:BAformula-phys}. For $N=3$, $45$ of the $46$ physical solutions of
$B_3$ match those of $C_3$ one-to-one, while the rational one corresponds to two irrational
solutions of $C_3$, whose equal contributions add up to that of the $B_3$ solution,
identically in $\Delta$; the counting is $45+2=47$. For $N=4$, $142$ solutions match
one-to-one, and each of the remaining $9$ of $B_4$, all irrational, corresponds to two of
$C_4$, so that $142+2\cdot9=160$. The matching holds contribution by contribution, but not multiplicity by multiplicity: the
multiplicities \eqref{eq:multiplicity} generally differ on the two sides, and the
difference is compensated by $\mathcal{Z}/H$. The $B_N$ solutions matched to two $C_N$ ones
are precisely those with $d(\hat u)=2$, all other solutions having $d(\hat u)=1$ on both
sides, so that the weighted number of physical solutions \eqref{eq:number_of_physical}
takes the same value on the two sides, $47$ for $N=3$ and $160$ for $N=4$, as proposed in
section~\ref{subsub:physsol}: each $B_N$ solution matched to two $C_N$ ones is the point
where these two have merged. That merging occurs only on the $B_N$ side is expected. A
contributing solution with $d(\hat u)>1$ is a contributing Weyl-fixed solution, and these
cannot occur for $\mathfrak{usp}(2N)$, which has no commuting triples outside a maximal
torus, while they can for $\mathfrak{so}(2N+1)$ with $N\geq3$ \cite{Fazzi:2026fao}. A
physical argument for the merging, based on the 4D A-model of \cite{Closset:2017bse}, is
given in \cite{Fazzi:2026fao}.\footnote{In version~2 of the \texttt{arXiv} submission.}

\subsection{The polynomial equations for \texorpdfstring{$\mathcal{N}=1$}{N=1} quivers}
\label{sub:quivereqs}

We now turn to theories with more than one gauge node, $\alg=\bigoplus_a\alg_a$.
The holonomy $u$ splits into one block per node, and bifundamental matter couples
different blocks. Nothing in the construction of sections~\ref{sec:BAEs}
and~\ref{sec:poly} assumes a single node, so the general polynomial method of
section~\ref{sub:general_algo} applies to any quiver as it stands. What changes from
theory to theory is how much of the simpler $\mathcal{N}=4$ route of
section~\ref{subsub:specialSYM} survives. This is decided by two properties,
which we call shiftability and block-ellipticity
(section~\ref{subsub:shiftable}). We illustrate them on two distinct classes of examples. The
first consists of toric quivers: the conifold theory, which has both properties,
and the suspended pinch point (SPP) theory, which is shiftable but not
block-elliptic, so that the general route is needed. The second consists of $\mathcal{N}=2$ quivers with orthosymplectic nodes, from the
orientifold constructions of \cite{Uranga:1998uj,Amariti:2021lhk}: the genus-two $A_1$
class S theory, whose $\mathfrak{so}(4)\oplus\mathfrak{usp}(2)\cong\mathfrak{su}(2)^{\oplus3}$
nodes share a trifundamental hypermultiplet, which we also study in its other S-duality
frame, and the S-dual pair $\mathfrak{so}(5)\oplus\mathfrak{su}(3)$ and
$\mathfrak{usp}(2)\oplus\mathfrak{su}(4)$. These are not toric, and their nodes are not all
unitary, except accidentally for the class S theory; like the SPP, they are shiftable but
not block-elliptic. The results are summarized in
section~\ref{sub:quiver-results}.

\subsubsection{Relation to existing work}
\label{subsub:exist-quivers}

The Bethe Ansatz approach to quivers has mostly proceeded by proposing candidate solutions
and checking them, a procedure that by construction makes no claim to completeness. In
\cite{Benini:2020gjh}, for general holographic quivers dual to
$\mathrm{AdS}_5\times\mathrm{SE}_5$, and in \cite{GonzalezLezcano:2019nca,Lanir:2019abx},
for the infinite toric families $Y^{p,q}$, $X^{p,q}$, and $L^{a,b,c}$, the ``basic''
solution of \cite{Hosseini:2016cyf} is placed on every node and checked to solve the BAEs.
For the conifold at large $N$, for instance, this reproduces the entropy function of the
dual black hole in a region of the space of chemical potentials. At small rank,
\cite{Amariti:2025vjd} solves analytically one sector of the BAEs of the conifold with
$\mathfrak{su}(2)$ nodes. It finds six discrete solutions, which together reproduce the
index: three of HL type, and three in which the two nodes carry the same HL configuration
up to a half-period shift of one of them. It also points to a continuous family, which it
does not analyze; in the reduced presentation we find none
(section~\ref{sub:quiver-results}). For the SPP with $\mathfrak{su}(2)$ nodes the BAEs
could not be solved directly due to their complexity, and candidates built from the HL
solutions are checked to solve them instead. The divergences of their individual
contributions, which must cancel to reproduce the expansion of the index at small
R-symmetry fugacity, cancel only on a codimension-two slice of fugacity space, which the
authors read as a signal of missing solutions, isolated or continuous. Finally,
\cite{Amariti:2026pen} finds new solutions for the $\mathcal{N}=2$ necklace quivers at any
rank, by shifting the HL solutions independently on each node.

Our method, instead, determines in principle the complete solution set at any fixed rank.
For the SPP, it shows that even the complete set of isolated solutions, all of them
rational, does not reproduce the index, and that the mismatch is due to a continuous
family, a curve of genus one; we return to both theories in
section~\ref{sub:quiver-results}. The method is designed to reach the regime of increasing
rank, of nontoric quivers, and of gauge algebras not of type $A$. From this standpoint, a
single-node theory with an exceptional algebra, for instance, is a more demanding test than
a multi-node $\mathfrak{su}(N)$ quiver, which is why section~\ref{sub:N4eqs} came
first.

\subsubsection{Shiftable and block-elliptic quivers}
\label{subsub:shiftable}

\paragraph{Shiftability.}
Writing $P$ in terms of $\theta_1$ via \eqref{eq:Ptheta1}, each Bethe operator
splits into an exponential and a product of $\theta_1$ functions
(appendix~\ref{app:exponentials}),
\begin{equation}\label{eq:Qsplit-main}
    Q_i(u)=(-1)^{\langle2\rho_{\mathcal{W}},v_i\rangle}\,
    \exp\!\left(-\frac{2\pi i}{\omega}\sum_{j=1}^{r}\mathcal{M}_{ij}\,u^j\right)
    \prod_{\rho\in\mathcal{R}}\theta_1\big(\langle\rho,u\rangle+\Delta_\rho\big)^{-\rho_i}\ ,
\end{equation}
where
\begin{equation}\label{eq:M-main}
    \mathcal{M}_{ij}= \omega\sum_I r_I\sum_{\rho\in\mathcal{R}_I}\rho_i\,\rho_j\ ,
\end{equation}
with $\Delta_\rho\coloneqq\Delta_I$ for $\rho\in\mathcal{R}_I$. Since $\theta_1$
is quasi-periodic, shifting $\Delta_I\mapsto\Delta_I-m_I\omega$ with $m_I\in\zz$
rewrites the same $Q_i$ with $r_I$ replaced by $r_I-m_I$ in $\mathcal{M}$. We call
a theory \emph{shiftable} if integers $m_I$ exist for which $\mathcal{M}=0$; the
Bethe operators are then pure ratios of $\theta_1$ functions. As shown in
appendix~\ref{app:exponentials}, this amounts to one linear condition per node,
\eqref{eq:exp-criterion}, which has an integer solution if and only if the theory
admits an anomaly-free R-symmetry with integer charges (one then takes $m_I$ equal
to these charges). Every toric quiver is shiftable, $\mathfrak{su}(N)$ $\mathcal{N}=4$ SYM being the
simplest example, where the shift is the trade of $\Delta_3$ for
$-\Delta_1-\Delta_2$ of section~\ref{sub:N4eqs}. So is every $\mathcal{N}=2$ Lagrangian theory, toric or not: R-charge $1$ for every chiral
in a hypermultiplet, full or half, and $0$ for the adjoint chirals is an anomaly-free
integer R-symmetry, since at every node the adjoint chiral cancels the gaugini and the
hypermultiplet chirals do not contribute. The orthosymplectic quivers of
section~\ref{sub:quiver-results} are of this kind. Finally, shiftability can be understood as the Bethe Ansatz counterpart of a condition met in the Cardy-like
limit of the index, where the rescaled chemical potentials must satisfy the
anomaly-cancellation conditions of the R-symmetry, one per node, weighted by
Dynkin indices \cite[Eq.~(3.9)]{Amariti:2021ubd}: shiftability is the statement
that these conditions admit an integer solution.

\paragraph{Block-ellipticity.}
In $\mathcal{N}=4$ SYM the Bethe operators factorize into per-root factors, each
elliptic on its own, which is what makes the route of
section~\ref{subsub:specialSYM} possible. In a general theory the analogous
factors are the blocks of opposite weights. Suppose the matter is vector-like, so
that every weight $\rho\in\mathcal{R}$ comes with $-\rho$, with the same
multiplicity $n_\rho$. The factors of the pair $\pm\rho$ in \eqref{eq:Qsplit-main}
combine into $\mathcal{F}_\rho(\langle\rho,u\rangle)^{-\rho_i}$, with
\begin{equation}\label{eq:block}
    \mathcal{F}_\rho(x)\coloneqq
    \frac{\prod_{I:\,\rho\in\mathcal{R}_I}\theta_1(x+\Delta_I)}
         {\prod_{J:\,-\rho\in\mathcal{R}_J}\theta_1(-x+\Delta_J)}
    =(-1)^{n_\rho}\prod_{l=1}^{n_\rho}\frac{\theta_1(x-z_l)}{\theta_1(x-p_l)}\ ,
\end{equation}
whose zeros $z_l$ are the $-\Delta_I$ and whose poles $p_l$ are the $\Delta_J$.
We call a theory \emph{block-elliptic} if, after shifts of the $\Delta_I$ by
integers and by multiples of $\omega$,
\begin{equation}\label{eq:block-condition}
    \sum_{I:\,\rho\in\mathcal{R}_I}\Delta_I+\sum_{J:\,-\rho\in\mathcal{R}_J}\Delta_J=0
    \quad\text{for every }\rho\in\mathcal{R}\ ,
\end{equation}
i.e.\ $\sum_lz_l=\sum_lp_l$. Each block is then elliptic on
$E$, and its exponential vanishes separately, so that a
block-elliptic theory is shiftable. A block with two zeros and two poles takes
the Jacobi form
\begin{equation}\label{eq:Ejacobi}
    \frac{\theta_1(x-z_1)\,\theta_1(x-z_2)}{\theta_1(x-p_1)\,\theta_1(x-p_2)}
    =\frac{\theta_4(\alpha)^2}{\theta_4(\beta)^2}\,
    \frac{\sn^2(x-\mu)-\sn^2(\alpha)}{\sn^2(x-\mu)-\sn^2(\beta)}
    \eqqcolon\mathcal{E}(z_1,z_2;p_1,p_2)\ ,
\end{equation}
with $\mu\coloneqq\tfrac12(z_1+z_2)=\tfrac12(p_1+p_2)$,
$\alpha\coloneqq\tfrac12(z_1-z_2)$, $\beta\coloneqq\tfrac12(p_1-p_2)$, and $\sn$ in
the normalization of section~\ref{subsub:specialSYM}. A block with more zeros and
poles is reduced to blocks of this type. For $n_\rho=3$, as in $\mathcal{N}=4$
SYM, define $q\coloneqq z_1+z_2-p_1$, and write
$\mathcal{F}_\rho=-\,\mathcal{E}(z_1,z_2;p_1,q)\,\mathcal{E}(q,z_3;p_2,p_3)$:
the point $q$ is a pole of the first factor and a zero of the second, so it
cancels in the product, and each factor has two zeros and two poles with equal
sums, the second one by \eqref{eq:block-condition}. For general $n_\rho$ the same
step is repeated $n_\rho-2$ times, giving
\begin{equation}\label{eq:chain}
    \mathcal{F}_\rho=(-1)^{n_\rho}\,\mathcal{E}(z_1,z_2;p_1,q_1)\,
    \mathcal{E}(q_1,z_3;p_2,q_2)\cdots
    \mathcal{E}(q_{n_\rho-2},z_{n_\rho};p_{n_\rho-1},p_{n_\rho})\ ,
\end{equation}
with $q_0\coloneqq z_1$ and $q_k\coloneqq q_{k-1}+z_{k+1}-p_k$. Each $q_k$ is a
pole of one factor and a zero of the next, and the last factor has the correct
poles because $q_{n_\rho-1}=p_{n_\rho}$ by \eqref{eq:block-condition}. Since $\sn$ enters only through $\sn^2(x-\mu)=\big(1-\cn(2x-2\mu)\big)/\big(1+\dn(2x-2\mu)\big)$, which is elliptic on
$E$, expanding $\cn$ and $\dn$ at $2x-2\mu$ by the addition theorems, and
$x=\langle\rho,u\rangle=\sum_j\rho_ju^j$ by the addition and multiplication theorems, the
BAEs become polynomial in the variables \eqref{eq:SCDdef}, exactly as in
section~\ref{subsub:specialSYM}.

$\mathcal{N}=4$ SYM is block-elliptic, with $n_\alpha=3$ and
\eqref{eq:block-condition} reading $2(\Delta_1+\Delta_2+\Delta_3)=0$ after the
shift. So is the conifold theory, with $n_\rho=2$ and
\eqref{eq:block-condition} the superpotential constraint
$\Delta_1+\Delta_2+\Delta_3+\Delta_4=0$, again after the shift. The SPP theory is shiftable but not
block-elliptic: the block of the bifundamentals $X_{12}$ and $X_{21}$ has
$\Delta_{12}+\Delta_{21}=2\omega-\Delta_{11}$, with $\Delta_{11}$ the chemical
potential of the adjoint, which is not in $\zz+\omega\zz$ for generic chemical
potentials. In other words, the Bethe operators of the SPP are elliptic, as they must be, but not
block by block, and the general route of section~\ref{sub:general_algo} is
needed. The orthosymplectic quivers are shiftable, like every $\mathcal{N}=2$ Lagrangian theory,
but not block-elliptic. Each of their blocks collects either an adjoint chiral $\phi$ at
$\pm\alpha$, so that \eqref{eq:block-condition} would require $2\Delta_\phi=0$, or
hypermultiplets, whose chirals enter together and whose chemical potentials add up to
$2\omega-\Delta_\phi$ by the superpotential, so that it would require a multiple of
$2\omega-\Delta_\phi$ to vanish. Neither holds after shifts, since $\Delta_\phi$ is
generic. For the genus-two class S theory, however, the BAEs simplify enough to be solved
in closed form, in both of its S-duality frames (section~\ref{sub:quiver-results}).

\subsection{Quiver results}
\label{sub:quiver-results}

The quivers are shown in figure~\ref{fig:quivers}. The results are summarized in
table~\ref{tab:quivers}. For the conifold and the SPP we follow the conventions and charge assignments of
\cite{Amariti:2025vjd}, and for the orthosymplectic quivers those of
\cite{Amariti:2021lhk}. In all cases we work at $\omega=1.82\,i$. For the conifold, the SPP and the genus-two theory
we take the generic point
\begin{equation}\label{eq:parpoint-quivers}
    \Delta_1=0.421+0.411\,i\ ,\quad \Delta_2=0.34+\tfrac{i}{3}\ ,\quad
    \Delta_3=-0.21+0.53\,i\ ,\quad \Delta_4=0.17-0.29\,i\ ,
\end{equation}
assigned to the independent chemical potentials of each theory, the last one entering
only the SPP. For the S-dual pair $\mathcal{A}$, $\mathcal{B}$ we instead set all flavor
chemical potentials to zero, so that
\begin{equation}\label{eq:parpoint-AB}
    \Delta_I=\tfrac{2\omega}{3}\ ,
\end{equation}
for every chiral multiplet in each theory.
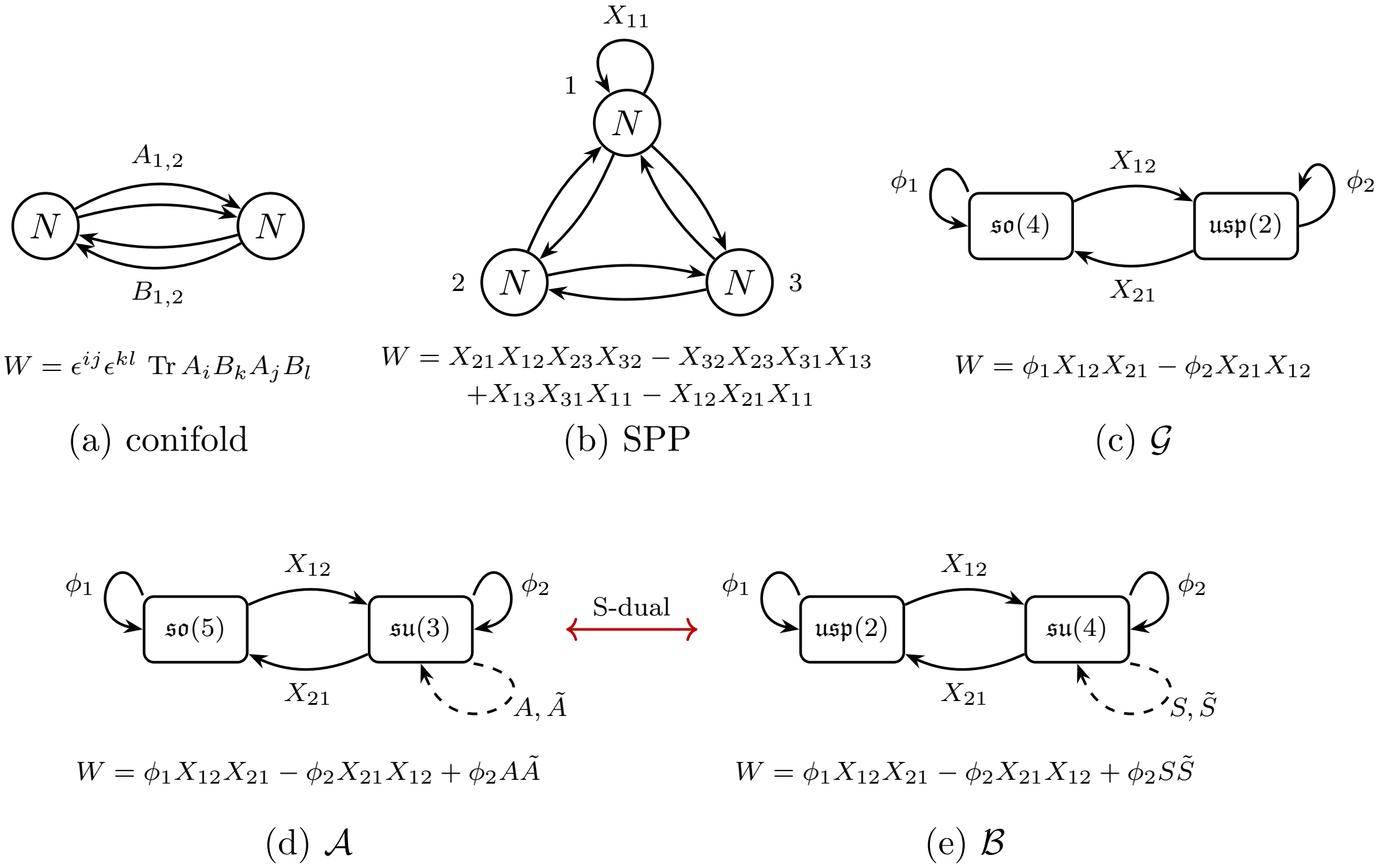
\begin{figure}[ht!]
\centering
\begin{tikzpicture}[
  node/.style={circle,draw,thick,minimum size=7mm,inner sep=0pt,font=\small},
  gnode/.style={rounded corners=3pt,draw,thick,minimum height=7mm,minimum width=11mm,inner sep=2pt,font=\scriptsize},
  arr/.style={-{Stealth[length=2mm]},thick},
  tens/.style={-{Stealth[length=2mm]},thick,dashed},
  lab/.style={font=\scriptsize}]
\begin{scope}
  \node[node] (c1) at (0,0) {$N$};
  \node[node] (c2) at (2.4,0) {$N$};
  \draw[arr] (c1) to[bend left=30] node[lab,above]{$A_{1,2}$} (c2);
  \draw[arr] (c1) to[bend left=15] (c2);
  \draw[arr] (c2) to[bend left=30] node[lab,below]{$B_{1,2}$} (c1);
  \draw[arr] (c2) to[bend left=15] (c1);
  \node[font=\scriptsize,align=center] at (1.2,-1.5)
    {$W=\epsilon^{ij}\epsilon^{kl}\,\Tr A_iB_kA_jB_l$};
  \node at (1.2,-2.3) {\small (a) conifold};
\end{scope}
\begin{scope}[xshift=5.0cm]
  \node[node] (s1) at (1.2,1.1) {$N$};
  \node[node] (s2) at (0,-0.6) {$N$};
  \node[node] (s3) at (2.4,-0.6) {$N$};
  \node[lab] at (1.2,1.1) [xshift=-6mm,yshift=4mm] {$1$};
  \node[lab] at (0,-0.6) [xshift=-6mm] {$2$};
  \node[lab] at (2.4,-0.6) [xshift=6mm] {$3$};
  \draw[arr] (s1) to[out=60,in=120,looseness=6] node[lab,above]{$X_{11}$} (s1);
  \draw[arr] (s1) to[bend left=12] (s2); \draw[arr] (s2) to[bend left=12] (s1);
  \draw[arr] (s1) to[bend left=12] (s3); \draw[arr] (s3) to[bend left=12] (s1);
  \draw[arr] (s2) to[bend left=12] (s3); \draw[arr] (s3) to[bend left=12] (s2);
  \node[font=\scriptsize,align=center] at (1.2,-1.6)
    {$W=X_{21}X_{12}X_{23}X_{32}-X_{32}X_{23}X_{31}X_{13}$\\
     $\quad+X_{13}X_{31}X_{11}-X_{12}X_{21}X_{11}$};
  \node at (1.2,-2.3) {\small (b) SPP};
\end{scope}
\begin{scope}[xshift=10.4cm]
  \node[gnode] (g1) at (0,0) {$\mathfrak{so}(4)$};
  \node[gnode] (g2) at (2.4,0) {$\mathfrak{usp}(2)$};
  \draw[arr] (g1) to[bend left=25] node[lab,above]{$X_{12}$} (g2);
  \draw[arr] (g2) to[bend left=25] node[lab,below]{$X_{21}$} (g1);
  \draw[arr] (g1.north west) to[out=110,in=170,looseness=5] node[lab,left]{$\phi_1$} (g1.west);
  \draw[arr] (g2.east) to[out=10,in=70,looseness=5] node[lab,right]{$\phi_2$} (g2.north east);
  \node[font=\scriptsize,align=center] at (1.2,-1.5)
    {$W=\phi_1X_{12}X_{21}-\phi_2X_{21}X_{12}$};
  \node at (1.2,-2.3) {\small (c) $\mathcal{G}$};
\end{scope}
\begin{scope}[xshift=1.6cm,yshift=-4.3cm]
  \node[gnode] (a1) at (0,0) {$\mathfrak{so}(5)$};
  \node[gnode] (a2) at (2.4,0) {$\mathfrak{su}(3)$};
  \draw[arr] (a1) to[bend left=25] node[lab,above]{$X_{12}$} (a2);
  \draw[arr] (a2) to[bend left=25] node[lab,below]{$X_{21}$} (a1);
  \draw[arr] (a1.north west) to[out=110,in=170,looseness=5] node[lab,left]{$\phi_1$} (a1.west);
  \draw[arr] (a2.north east) to[out=70,in=10,looseness=5] node[lab,right]{$\phi_2$} (a2.east);
  \draw[tens] (a2.south east) to[out=-10,in=-70,looseness=5] node[lab,right]{$A,\tilde A$} (a2.south);
  \node[font=\scriptsize,align=center] at (1.2,-1.5)
    {$W=\phi_1X_{12}X_{21}-\phi_2X_{21}X_{12}+\phi_2A\tilde A$};
  \node at (1.2,-2.3) {\small (d) $\mathcal{A}$};
\end{scope}
\begin{scope}[xshift=8.6cm,yshift=-4.3cm]
  \node[gnode] (b1) at (0,0) {$\mathfrak{usp}(2)$};
  \node[gnode] (b2) at (2.4,0) {$\mathfrak{su}(4)$};
  \draw[arr] (b1) to[bend left=25] node[lab,above]{$X_{12}$} (b2);
  \draw[arr] (b2) to[bend left=25] node[lab,below]{$X_{21}$} (b1);
  \draw[arr] (b1.north west) to[out=110,in=170,looseness=5] node[lab,left]{$\phi_1$} (b1.west);
  \draw[arr] (b2.north east) to[out=70,in=10,looseness=5] node[lab,right]{$\phi_2$} (b2.east);
  \draw[tens] (b2.south east) to[out=-10,in=-70,looseness=5] node[lab,right]{$S,\tilde S$} (b2.south);
  \node[font=\scriptsize,align=center] at (1.2,-1.5)
    {$W=\phi_1X_{12}X_{21}-\phi_2X_{21}X_{12}+\phi_2S\tilde S$};
  \node at (1.2,-2.3) {\small (e) $\mathcal{B}$};
\end{scope}
\draw[<->,thick,red!75!black] (5.55cm,-4.3cm) -- node[above,font=\scriptsize,black]{S-dual} (6.95cm,-4.3cm);
\end{tikzpicture}
\caption{The quivers of this section, with their superpotentials. In (a) and (b) each
circle is an $\mathfrak{su}(N)$ node, with $N=2,3$ for the conifold and $N=2$ for the SPP;
in (c)--(e) the nodes are labeled by their gauge algebras. Each solid arrow is a
bifundamental, each solid loop an adjoint, and the dashed loops in (d) and (e) are the
antisymmetric pair $A\in\Lambda^2\mathbf3$, $\tilde A\in\Lambda^2\bar{\mathbf3}$ and the
symmetric pair $S\in\mathrm{Sym}^2\mathbf4$, $\tilde S\in\mathrm{Sym}^2\bar{\mathbf4}$. In
(b), the outer automorphism of the quiver exchanging the nodes $2$ and $3$ fixes the node
carrying the adjoint. In (c),
$\mathfrak{so}(4)\oplus\mathfrak{usp}(2)\cong\mathfrak{su}(2)^{\oplus3}$ and the bifundamental
is the trifundamental $(\mathbf2,\mathbf2,\mathbf2)$, so that $\mathcal{G}$ is the genus-two
$A_1$ class S theory. The theories (d) and (e) are S-dual.}
\label{fig:quivers}
\end{figure}
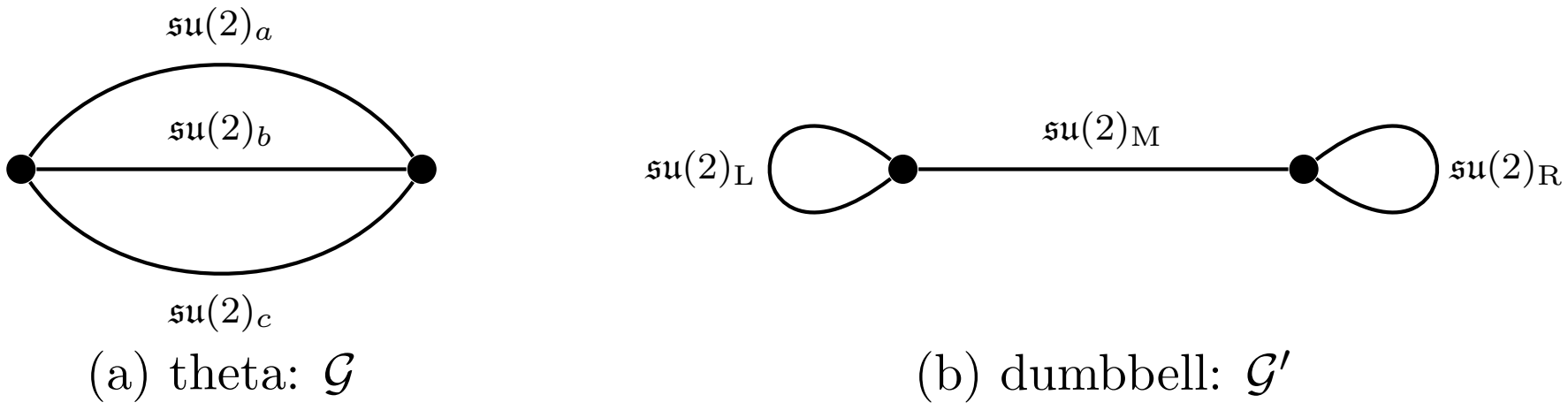
\begin{figure}[ht!]
\centering
\begin{tikzpicture}[
  tri/.style={circle,fill=black,inner sep=2.2pt},
  tube/.style={thick},
  lab/.style={font=\scriptsize}]
\begin{scope}
  \node[tri] (t1) at (0,0) {};
  \node[tri] (t2) at (3,0) {};
  \draw[tube] (t1) to[bend left=55] node[lab,above]{$\mathfrak{su}(2)_a$} (t2);
  \draw[tube] (t1) -- node[lab,above]{$\mathfrak{su}(2)_b$} (t2);
  \draw[tube] (t1) to[bend right=55] node[lab,below]{$\mathfrak{su}(2)_c$} (t2);
  \node at (1.5,-1.55) {\small (a) theta: $\mathcal{G}$};
\end{scope}
\begin{scope}[xshift=6.6cm]
  \node[tri] (d1) at (0,0) {};
  \node[tri] (d2) at (3,0) {};
  \draw[tube] (d1) .. controls (-1.3,1.0) and (-1.3,-1.0) .. (d1);
  \draw[tube] (d2) .. controls (4.3,1.0) and (4.3,-1.0) .. (d2);
  \draw[tube] (d1) -- node[lab,above]{$\mathfrak{su}(2)_\text{M}$} (d2);
  \node[lab,left] at (-0.95,0) {$\mathfrak{su}(2)_\text{L}$};
  \node[lab,right] at (3.95,0) {$\mathfrak{su}(2)_\text{R}$};
  \node at (1.5,-1.55) {\small (b) dumbbell: $\mathcal{G}'$};
\end{scope}
\end{tikzpicture}
\caption{The two pants decompositions of the closed genus-two surface, drawn as their
dual graphs: each dot is a trinion, i.e.\ a half-hypermultiplet in the
$(\mathbf2,\mathbf2,\mathbf2)$, and each line a tube, i.e.\ an $\mathfrak{su}(2)$ gauge
node. (a) Two trinions glued along three tubes give theory $\mathcal{G}$. (b) Gluing two
legs of each trinion to each other gives the handle nodes $\mathfrak{su}(2)_\text{L}$ and
$\mathfrak{su}(2)_\text{R}$, joined by $\mathfrak{su}(2)_\text{M}$, and the Lagrangian $\mathcal{G}'$.}
\label{fig:pants}
\end{figure}

\begin{table}[ht!]
\centering\small
\setlength{\tabcolsep}{5pt}
\renewcommand{\arraystretch}{1.2}
\begin{tabular}{@{}lcccl@{}}
\toprule
theory & $\alg$ & \# isolated & \# families ($\ell_\cc$-dim.) & status \\
\midrule
conifold & $\mathfrak{su}(2) \oplus \mathfrak{su}(2)$ & $6$ & $0$ & as in \cite{Amariti:2025vjd} \\
conifold & $\mathfrak{su}(3) \oplus \mathfrak{su}(3)$ & $12$ & $4$ ($1$) & \makecell[l]{HL type known,\\ rest new} \\
\addlinespace
SPP & $\mathfrak{su}(2)\oplus \mathfrak{su}(2)\oplus \mathfrak{su}(2)$ & $12$ & $1$ ($1$) & \makecell[l]{$9$ isolated in \cite{Amariti:2025vjd},\\ rest new} \\
\addlinespace
$\mathcal{G}$ & $\mathfrak{su}(2)_a\oplus\mathfrak{su}(2)_b\oplus\mathfrak{su}(2)_c$ & $6$ & $1$ ($2$) & new \\
$\mathcal{G}'$ & $\mathfrak{su}(2)_\text{L}\oplus\mathfrak{su}(2)_\text{M}\oplus\mathfrak{su}(2)_\text{R}$ & $6$ & $1$ ($1$) & new \\
\addlinespace
$\mathcal{A}$ & $\mathfrak{so}(5)\oplus\mathfrak{su}(3)$ & $84$ & $1$ ($1$) & new \\
$\mathcal{B}$ & $\mathfrak{usp}(2)\oplus\mathfrak{su}(4)$ & $78$ & $\geq1$ ($1$) & new \\
\bottomrule
\end{tabular}
\caption{BAE solutions of the quivers of figures~\ref{fig:quivers} and~\ref{fig:pants}, at the parameter point \eqref{eq:parpoint-quivers}, and for $\mathcal{A}$ and $\mathcal{B}$ at \eqref{eq:parpoint-AB}. The third column gives the number of
physical isolated solutions, i.e.\ of Weyl orbits of contributing isolated solutions in the
reduced presentation (section~\ref{subsub:physsol}), and the fourth the number of continuous
families, with their complex dimension $\ell_\cc$ in parentheses. For $\mathcal{B}$, the
numerics recover a one-dimensional family but do not exclude further ones. The families of
$\mathcal{G}$ and $\mathcal{G}'$ are known in closed form (appendices~\ref{app:sub:famG}
and~\ref{app:sub:dumbG}). The full lists of solutions are provided as ancillary files.}
\label{tab:quivers}
\end{table}

\paragraph{Conifold.}
At $N=2$ the method reproduces the six physical solutions of \cite{Amariti:2025vjd}, all
at half-periods, whose sum reproduces the integral to high precision. There is no
continuous family in the reduced presentation: the one pointed to in
\cite{Amariti:2025vjd} does not solve the reduced BAEs. At $N=3$ the BAEs no longer
decouple, and this is the first case beyond the reach of a closed-form treatment. We find
$12$ physical isolated solutions, all rational, every coordinate being of the form
$(j+k\omega)/3$ with $j,k\in\{0,1,2\}$, and four one-dimensional families.

\paragraph{Suspended pinch point.}
The SPP is shiftable, so that its exponential prefactors can be removed, but not
block-elliptic (section~\ref{subsub:shiftable}), and we use the general route of
section~\ref{sub:general_algo}, in the variables $\wp(u_a)$, $\wp'(u_a)$ of the three
nodes. We find $12$ physical isolated solutions, all at half-periods: the nine of
\cite{Amariti:2025vjd}, and three more, images of some of them under the outer automorphism
of the quiver that exchanges the two side nodes, $2\leftrightarrow3$ in
figure~\ref{fig:quivers}(b). Unlike the outer automorphisms of $\mathcal{N}=4$ SYM, such as
the triality of $D_4$, this exchange is a symmetry of the theory only together with the
exchange of the corresponding chemical potentials. Since the positions of these solutions
do not depend on the chemical potentials, their set is invariant under it, but at generic
chemical potentials the exchange maps solutions to solutions with different contributions,
which must be counted separately.

The sum of these contributions differs from the integral. Since the isolated solutions are
complete, the difference must come from positive-dimensional components, and we find
exactly one: a single irreducible curve of genus one, mapped to itself by the Weyl group.
This answers the question raised in \cite{Amariti:2025vjd}: the missing contribution comes
from a continuous family.\footnote{On the codimension-two slice of fugacity space of
\cite[Eq.~(4.13)]{Amariti:2025vjd}, which contains the unrefined index, the continuous
family disappears, and the isolated solutions alone reproduce the index, consistently with
the findings there.}

\paragraph{\texorpdfstring{$\boldsymbol{\mathcal{N}=2}$}{N=2} orthosymplectic quivers.}
Our last examples come from the elliptic models with O6-planes
(figure~\ref{fig:quivers}(c)--(e)) of \cite{Uranga:1998uj,Amariti:2021lhk}, at $N_c=2$ in
the notation of the latter, and $n_g=1$ for the first of them (for us, $n_\text{G}=2$ and
$N=2$). Theory $\mathcal{G}$ has gauge algebra $\mathfrak{so}(4)\oplus\mathfrak{usp}(2)$,
adjoint chirals $\phi_{1,2}$, and a full bifundamental hypermultiplet $X_{12},X_{21}$.
Since $\mathfrak{so}(4)\oplus\mathfrak{usp}(2)\cong\mathfrak{su}(2)^{\oplus3}$ and the
bifundamental is the trifundamental $(\mathbf2,\mathbf2,\mathbf2)$, it is the genus-two
$A_1$ class S theory. Models $\mathcal{A}$ and $\mathcal{B}$, with
$\mathfrak{so}(5)\oplus\mathfrak{su}(3)$ and $\mathfrak{usp}(2)\oplus\mathfrak{su}(4)$, have
in addition an antisymmetric and a symmetric hypermultiplet of the unitary node,
respectively, and are S-dual. None of the three is toric, and their nodes are not all of
type $A$, except accidentally for $\mathcal{G}$ at $N=2$; all three are shiftable but not
block-elliptic (section~\ref{subsub:shiftable}). As everywhere, we solve the BAEs in the
reduced presentation; for $\mathcal{G}$ and $\mathcal{G}'$ the lattices and coordinates are given in appendix~\ref{app:G}.

For $\mathcal{G}$ the BAEs can be solved in closed form. In the reduced presentation
the solution set consists of a two-dimensional component and of $16$ isolated points. In
coordinates $u^1,u^2,u^3$ adapted to $\Lambda_\text{mat}$, with $U\coloneqq u^1+u^2+u^3$, the
component is parameterized by $U\in E$ and $c\in\mathbb{P}^1$: the ratio $F_U(y)$ of the
hypermultiplet block at $y$ to the adjoint block at $U-y$ is an elliptic function of degree
three, and the three points at which it takes the value $c$, taken in any order as the
coordinates, solve the BAEs. The isolated points are the $4$-torsion points of the
diagonal $u^1=u^2=u^3$, independently of the chemical potentials. Four of them are Weyl
fixed, and the other twelve form six physical solutions. Their contributions do not add up
to the integral, and as for the SPP the difference comes from the continuous component;
here, however, the component is known in closed form, which makes it a natural test
case for the residue currents of \cite[Sec.~8]{Fazzi:2026fao}.

The genus-two surface has two inequivalent pants decompositions
(figure~\ref{fig:pants}). Theory $\mathcal{G}$ is the theta-shaped one, with two trinions
glued along three tubes. In the dumbbell-shaped one, two legs of each trinion are glued to
each other, and the two handles are joined by the third tube. The resulting Lagrangian,
$\mathcal{G}'$, has gauge algebra
$\mathfrak{su}(2)_\text{L}\oplus\mathfrak{su}(2)_\text{M}\oplus\mathfrak{su}(2)_\text{R}$, an adjoint chiral at
each node, half-hypermultiplets in $(\mathbf3,\mathbf2,\mathbf1)$ and
$(\mathbf1,\mathbf2,\mathbf3)$, and a hypermultiplet in $(\mathbf1,\mathbf2,\mathbf1)$. The two
Lagrangians describe the same theory at different points of its conformal manifold, and
their indices agree,\footnote{They agree to $10^{-10}$ at the parameter point \eqref{eq:parpoint-quivers}.} once
$\U(1)_B$ of $\mathcal{G}$ is identified with the $\U(1)$ that rotates the hypermultiplet of
$\mathcal{G}'$, under which its two chirals have charges $\pm2$. Their BAEs, however, are \emph{different} equations. Those of $\mathcal{G}'$ can also be
solved in closed form (appendix~\ref{app:sub:dumbG}): there is a one-dimensional family, on
which the holonomy of the middle node is fixed by the chemical potentials and those of the
handle nodes lie on a curve, and six isolated solutions, which match those of $\mathcal{G}$
one by one, with equal contributions. In both frames the isolated solutions alone do not
reproduce the index, so that the continuous families, of dimension two for $\mathcal{G}$
and one for $\mathcal{G}'$, must contribute equally.

In models $\mathcal{A}$ and $\mathcal{B}$, besides $\U(1)_F$, inherited from the
$\mathcal{N}=2$ R-symmetry, there are two baryonic symmetries, $\U(1)_B$ and
$\U(1)_2$.\footnote{In $\mathcal{A}$, $\U(1)_B$ assigns charge $+1$ to $X_{12}$ and $A$, and
$-1$ to $X_{21}$ and $\tilde A$, while $\U(1)_2$ assigns $2$ to $X_{12}$ and $\tilde A$, and
$-2$ to $X_{21}$ and $A$. In $\mathcal{B}$, $\U(1)_B$ assigns $+1$ to $X_{12}$ and $S$, and
$-1$ to $X_{21}$ and $\tilde S$, while $\U(1)_2$ assigns $3$ to $X_{12}$ and $-3$ to $X_{21}$.} With this dictionary, the two frames can be compared solution by solution. Model
$\mathcal{A}$ has $84$ physical isolated solutions, and model $\mathcal{B}$ has $78$. Only
some of them match across the duality, and the isolated sums reproduce the index in neither
frame, nor do they agree with each other: unlike for $\mathcal{G}$ and $\mathcal{G}'$, the
continuous families must make up a difference that is not the same in the two frames. In
$\mathcal{B}$, the numerics recover a one-dimensional family off the Weyl walls, on which
the $\mathfrak{su}(4)$ holonomies sit at the four half-periods of $E$ while the
$\mathfrak{usp}(2)$ holonomy is free; $\mathcal{Z}$ does not vanish on it, and it
contributes. For $\mathcal{B}$, the full numerical irreducible decomposition would require larger
computational resources, and further families cannot be excluded. On the other hand, in $\mathcal{A}$ the decomposition is complete, and the
only family is an irreducible curve on the Weyl wall where the two $\mathfrak{so}(5)$
holonomies coincide, the wall of the root $e_1-e_2$. Along it $\mathcal{Z}$ vanishes
identically, together with $H$, so that the Bethe Ansatz formula, as it stands, does not
determine its contribution. Together with $\mathcal{G}$ and $\mathcal{G}'$, these are, to
our knowledge, the first examples in which continuous families of BAE solutions take part
in S-duality.

\section{Conclusions}
\label{sec:conc}

We have shown that the Bethe Ansatz equations of any four-dimensional
$\mathcal{N}=1$ gauge theory can be brought to polynomial form, and that the
resulting system is amenable to the standard machinery of computational
algebraic geometry. The construction is uniform in the gauge algebra and in the
matter content: nothing in it distinguishes type $A$ from the other series, or
single-node theories from quivers.

Three features of the method deserve emphasis. First, it is constructive: unlike
the Ansatz-based approaches that have dominated the literature, it does not
require guessing the form of the answer. Second, it detects continuous families
on the same footing as isolated solutions, as the positive-dimensional
components of the same variety. Since the contribution of such families to the
index is one of the outstanding open problems in the subject, a systematic way to
find them is a prerequisite for computing it. Third, it gives completeness: in
principle through primary decomposition, and in practice, with probability one,
through homotopy continuation and numerical irreducible decomposition, which no
previous method could offer.

Two structural points are worth stressing, both valid for any theory. The first is
the reduced presentation of \cite{Fazzi:2026fao}, whose cocharacter lattice
$\Lambda_\text{mat}$ is the largest one compatible with the matter content, and which
extends the ``reduced BAEs'' of \cite{Benini:2021ano} from $\mathfrak{su}(N)$
$\mathcal{N}=4$ SYM to any gauge algebra and any matter content, single-node or
quiver. Any smaller lattice $L$ produces $[\Lambda_\text{mat}:L]$ sectors of
solutions, only one of which has a nonvanishing total contribution; we have seen this
explicitly for $C_3$, $C_4$, $D_4$, $D_5$, and for the conifold and the SPP. The
second concerns the exponential prefactors of the Bethe operators: they can be
removed if and only if the theory admits an anomaly-free R-symmetry with integer
charges (appendix~\ref{app:exponentials}). This is always the case for toric quivers,
which justifies a posteriori the treatment of the prefactors in that literature, and
for $\mathcal{N}=2$ Lagrangian theories, but not in general; it is the Bethe Ansatz
counterpart of the anomaly conditions that govern the Cardy-like limit of the index
\cite{Amariti:2021ubd}.

The results can be summarized as follows. For $\mathcal{N}=4$ SYM we have
treated every simple gauge algebra up to rank four except $F_4$, together with
$A_5$ and $D_5$.
\begin{itemize}
    \item In type $A$, up to rank five, the isolated solutions are exactly the
    Hong--Liu ones, and continuous families are present at every rank from two
    on; for $A_5$ they have dimension one and two, the latter saturating the bound
    conjectured in \cite{ArabiArdehali:2019orz}.
    \item In types $B$ and $C$, up to rank four, we have found the complete
    solution sets, mostly irrational and with no continuous families, so that the
    isolated sum is the full index. They match across S-duality solution by
    solution, up to pairs of $C_N$ solutions that merge into a single $B_N$ one, a
    contributing Weyl-fixed solution with degeneracy number two. Such solutions
    exist for $\mathfrak{so}(2N+1)$ but not for $\mathfrak{usp}(2N)$, and the weighted
    number of physical solutions is the same on the two sides.
    \item For $G_2$ we have shown that the twenty-nine isolated solutions of
    \cite{Fazzi:2026fao} are complete, and that there are no continuous families.
    Together with types $B$ and $C$, and with Newton searches at higher rank and for
    $F_4$, this leads us to conjecture that the BAEs of SYM with non-simply-laced
    gauge algebra have no continuous families at all.
    \item In type $D$, isolated solutions and continuous families coexist: $D_4$ has
    a two-dimensional family besides $38$ isolated solutions, and $D_5$ nine
    one-dimensional families besides $60$.
\end{itemize}
For the quivers, we have reproduced the six solutions of the conifold with
$\mathfrak{su}(2)$ nodes, and found twelve isolated solutions and four
one-dimensional families with $\mathfrak{su}(3)$ nodes. For the SPP, the complete set
of isolated solutions contains three more than previously known, images of known ones
under the outer automorphism of the quiver, and the mismatch with the index found in
\cite{Amariti:2025vjd} is due to a continuous family, a curve of genus one. For the
genus-two $A_1$ class S theory, we have solved the BAEs in closed form in the two
S-duality frames given by the pants decompositions of the genus-two surface: the
isolated solutions match one by one, while the families, of dimension two and one,
must contribute equally. For the S-dual orthosymplectic pair, instead, the isolated
solutions differ between the frames, and the families make up the difference.
Together with the genus-two theory, these are, to our knowledge, the first examples in
which continuous families of BAE solutions take part in S-duality.

Several directions suggest themselves. The most immediate is to evaluate the
contribution of the continuous families, now that they can be located
systematically. The residue-current framework sketched in
\cite[Sec.~8]{Fazzi:2026fao} is the natural
setting,\footnote{See also \cite{Cabo-Bizet:2024kfe} for a calculation in
$\mathfrak{u}(3)$ and $\mathfrak{su}(3)$ $\mathcal{N}=4$ SYM, and the results
announced in \cite[{Ref.~[64] cited in footnote~4}]{Aharony:2024ntg}.} and the
witness sets computed here provide explicit families on which to make it concrete.
The genus-two class S theory is a natural first test: its families are known in
closed form in both S-duality frames, have different dimensions, and must contribute
equally to the index.

This is also where the counting of solutions must be extended. Throughout, we have
counted and summed isolated solutions following the prescription of
\cite{Fazzi:2026fao}: work in the reduced presentation, identify solutions related by
center and Weyl transformations but not by outer automorphisms, and keep the
Weyl-fixed solutions on which no root vanishes, since these contribute. This is, in
our view, how the Bethe Ansatz formula should be applied in general. It makes the
contribution of each physical solution independent of the global form and of the
basis, and the examples of this paper show that each step matters, from the
contributing Weyl-fixed solutions of $G_2$ and $B_N$ to the outer images among the
solutions of the SPP. On a positive-dimensional component, however, $H$ vanishes
identically, so that $\mathcal{Z}/H$ is not defined, and the distinction between
solutions on and off the Weyl walls acquires a counterpart for families. A family off
the walls, as in model $\mathcal{B}$, behaves like a generic solution and contributes.
A family on a wall, as in model $\mathcal{A}$, is the analogue of a solution
annihilated by a root, but there $\mathcal{Z}$ vanishes together with $H$, and the
vanishing of $\mathcal{Z}$ no longer implies that the family does not contribute.
Determining such contributions, and with them how the index is shared between isolated
solutions and families across S-dual frames, is the natural next step.

A second direction is to push to higher rank. There the bottleneck is the number of
homotopy paths, and the cost of the numerical irreducible decomposition, rather than
the polynomialization, so that it is a question of computing resources rather than of
method, as for model $\mathcal{B}$. Where these are not available, a random-start
Newton search on the BAEs provides independent evidence, though not a proof: it
recovers the isolated solutions, and detects continuous families through the
degenerate solutions it converges to;
the absence of such solutions for $B_N$ and $C_N$ up to rank eight, and for $F_4$,
underlies the conjecture above.

A third direction is holography. Outside type $A$, none of the SYM solutions found
here is known in closed form as a function of the rank, and most of them depend on the
chemical potentials, so that no large-$N$ family of Hong--Liu type is available in the
$BC\!D$ series. In a companion paper \cite{holopaper} we use the solution sets obtained
here to approach the large-$N$ limit in these series by a different route, through the
Cardy-like limit of the index.

A fourth concerns the exceptional algebras of rank four and higher, for which
the polynomial systems are at present too large for us to solve with our modest resources. Here we have
fallen back on the strategy of \cite{Fazzi:2026fao}: a Newton--Raphson search
from random seeds, followed by an analytic guess of the rational form of the
solutions so located, and an exact verification of the guess. The search is not
systematic and carries no claim of completeness, and it says nothing about
solutions that are not fully rational. It nonetheless yields fully rational
solutions for each of $F_4$, $E_6$, $E_7$, and $E_8$ (table~\ref{tab:exceptional}),
the first solutions of their BAEs exhibited in \emph{any} form, to our knowledge.
(For the classical algebras outside type $A$, the same search finds only a handful of
fully rational solutions, consistently with the predominance of irrational solutions
found in section~\ref{sub:N4results}; where the two overlap, the counts agree with
table~\ref{tab:poly}.)

\begin{table}[ht]
\centering\small
\renewcommand{\arraystretch}{1.2}
\begin{tabular}{@{}lccccc@{}}
\toprule
 & $G_2$ & $F_4$ & $E_6$ & $E_7$ & $E_8$ \\
\midrule
center & $1$ & $1$ & $\zz_3$ & $\zz_2$ & $1$ \\
fully rational isolated & $1$ & $1$ & $5\ (+5)$ & $4$ & $1$ \\
$\mathrm{PSL}(2,\zz)$ orbits & $1$ & $1$ & $4+1$ & $3+1$ & $1$ \\
\bottomrule
\end{tabular}
\caption{Fully rational solutions of the $\mathcal{N}=4$ BAEs for the exceptional
algebras, found by a Newton--Raphson search followed by an analytic check, up to
the Weyl group. In parentheses, the number of further fully rational points lying
on continuous families ($H=0$, $\mathcal{Z}\neq0$). The last row gives the sizes
of the $\mathrm{PSL}(2,\zz)$ orbits, shown in
figures~\ref{fig:exc-singlets}--\ref{fig:E6orbits}. The $G_2$ solution $(u^1,u^2)=(\tfrac{\omega}{2},\tfrac12)$ is that of
\cite{Fazzi:2026fao}. The table carries no claim of completeness.}
\label{tab:exceptional}
\end{table}

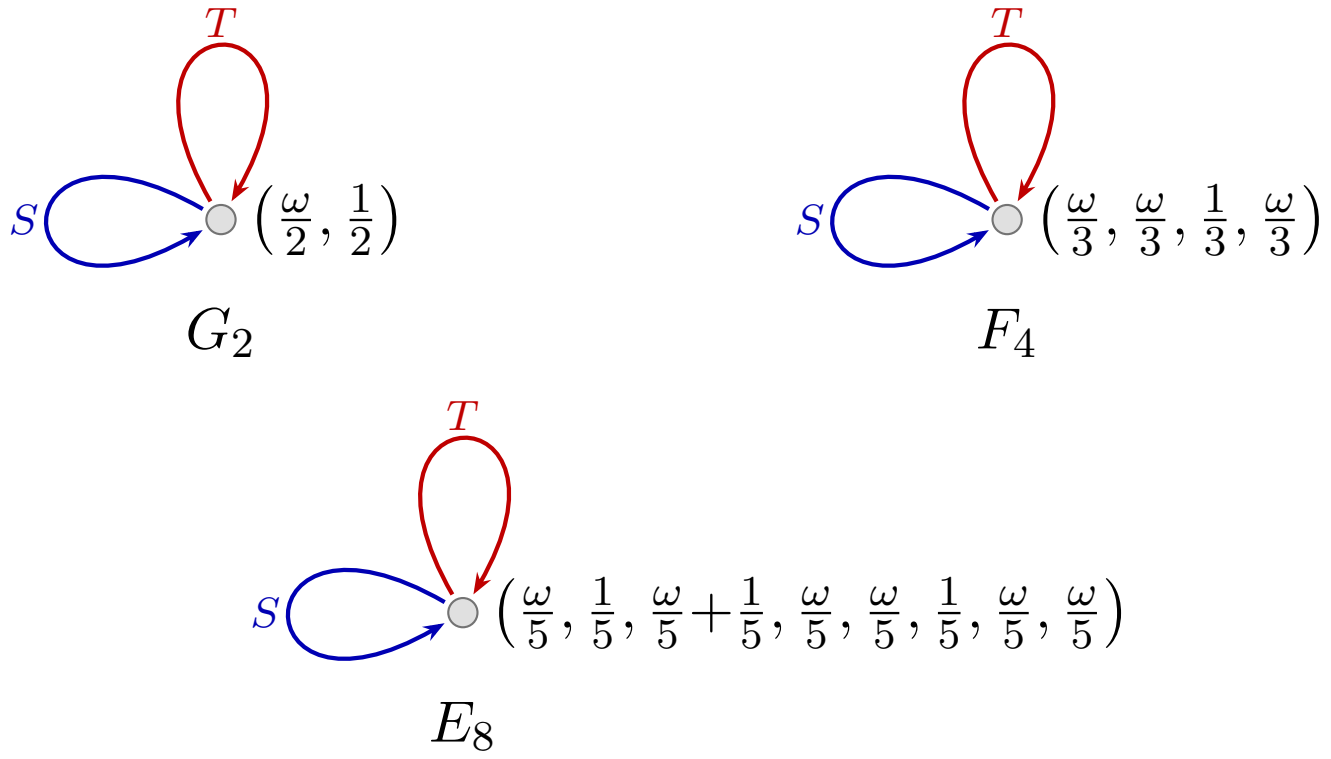
\begin{figure}[htb!]
\centering
\begin{tikzpicture}
 \foreach \x/\y/\lbl/\nm in {
     0/0/{$\left(\tfrac{\omega}{2},\tfrac12\right)$}/{$G_2$},
     5.2/0/{$\left(\tfrac{\omega}{3},\tfrac{\omega}{3},\tfrac13,\tfrac{\omega}{3}\right)$}/{$F_4$},
     1.6/-2.6/{$\left(\tfrac{\omega}{5},\tfrac15,\tfrac{\omega}{5}{+}\tfrac15,\tfrac{\omega}{5},
           \tfrac{\omega}{5},\tfrac15,\tfrac{\omega}{5},\tfrac{\omega}{5}\right)$}/{$E_8$}}
  {
    \begin{scope}[shift={(\x,\y)}]
      \node[sol, label={[sollbl]0:\lbl}] (N) at (0,0) {};
      \node[font=\small] at (0,-0.75) {\nm};
      \draw[Sloop] (N) to[out=180-30,in=180+30,looseness=40]
                   node[edgelbl, left]{$S$} (N);
      \draw[Tloop] (N) to[out=90+30,in=90-30,looseness=40]
                   node[edgelbl, above]{$T$} (N);
    \end{scope}
  }
\end{tikzpicture}
\caption{The $\mathrm{PSL}(2,\zz)$ orbits of the fully rational solutions of the
centerless exceptional algebras: each is a singlet, fixed by both generators.
Blue denotes $S$, red $T$. Here and in figures~\ref{fig:E7orbits}
and~\ref{fig:E6orbits}, the coordinates are given in the bases of
section~\ref{subsub:basischoice}.} 
\label{fig:exc-singlets}
\end{figure}

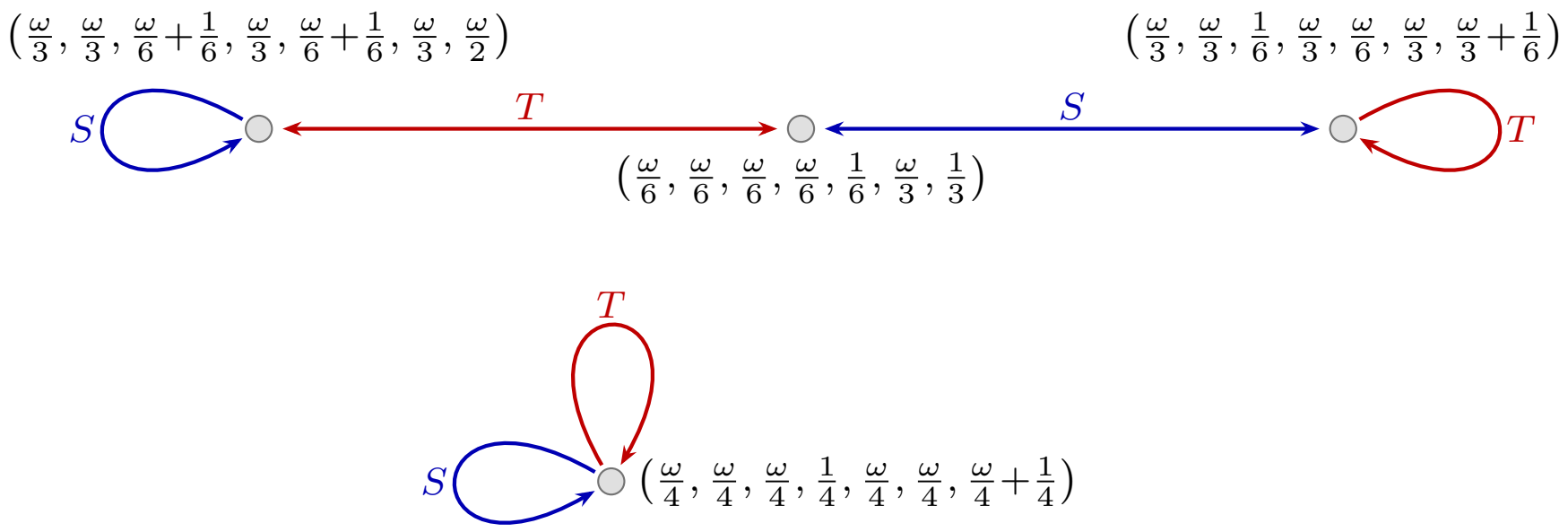
\begin{figure}[htb!]
\centering
\begin{tikzpicture}
  \node[sol, label={[sollbl,align=center,label distance=9pt]90:\scriptsize
    $\left(\tfrac{\omega}{3},\tfrac{\omega}{3},\tfrac{\omega}{6}{+}\tfrac16,
     \tfrac{\omega}{3},\tfrac{\omega}{6}{+}\tfrac16,\tfrac{\omega}{3},
     \tfrac{\omega}{2}\right)$}]                              (n1) at (0,0) {};
  \node[sol, label={[sollbl,align=center]270:\scriptsize
    $\left(\tfrac{\omega}{6},\tfrac{\omega}{6},\tfrac{\omega}{6},\tfrac{\omega}{6},
     \tfrac16,\tfrac{\omega}{3},\tfrac13\right)$}]            (n2) at (4.0,0) {};
  \node[sol, label={[sollbl,align=center,label distance=9pt]90:\scriptsize
    $\left(\tfrac{\omega}{3},\tfrac{\omega}{3},\tfrac16,\tfrac{\omega}{3},
     \tfrac{\omega}{6},\tfrac{\omega}{3},\tfrac{\omega}{3}{+}\tfrac16\right)$}]
                                                              (n3) at (8.0,0) {};
  \draw[Sloop] (n1) to[out=180-30,in=180+30,looseness=40]
               node[edgelbl, left]{$S$} (n1);
  \draw[Tedge] (n1) -- node[edgelbl, above]{$T$} (n2);
  \draw[Sedge] (n2) -- node[edgelbl, above]{$S$} (n3);
  \draw[Tloop] (n3) to[out=0+30,in=0-30,looseness=40]
               node[edgelbl, right]{$T$} (n3);
  \begin{scope}[yshift=-2.6cm, xshift=2.6cm]
    \node[sol, label={[sollbl]0:\scriptsize
      $\left(\tfrac{\omega}{4},\tfrac{\omega}{4},\tfrac{\omega}{4},\tfrac14,
       \tfrac{\omega}{4},\tfrac{\omega}{4},\tfrac{\omega}{4}{+}\tfrac14\right)$}]
                                                              (m) at (0,0) {};
    \draw[Sloop] (m) to[out=180-30,in=180+30,looseness=40]
                 node[edgelbl, left]{$S$} (m);
    \draw[Tloop] (m) to[out=90+30,in=90-30,looseness=40]
                 node[edgelbl, above]{$T$} (m);
  \end{scope}
\end{tikzpicture}
\caption{The $\mathrm{PSL}(2,\zz)$ orbits of the fully rational $E_7$ solutions:
a three-element orbit of the $A_1$ type (top), reflecting the center $\zz_2$,
and a singlet (bottom).}
\label{fig:E7orbits}
\end{figure}

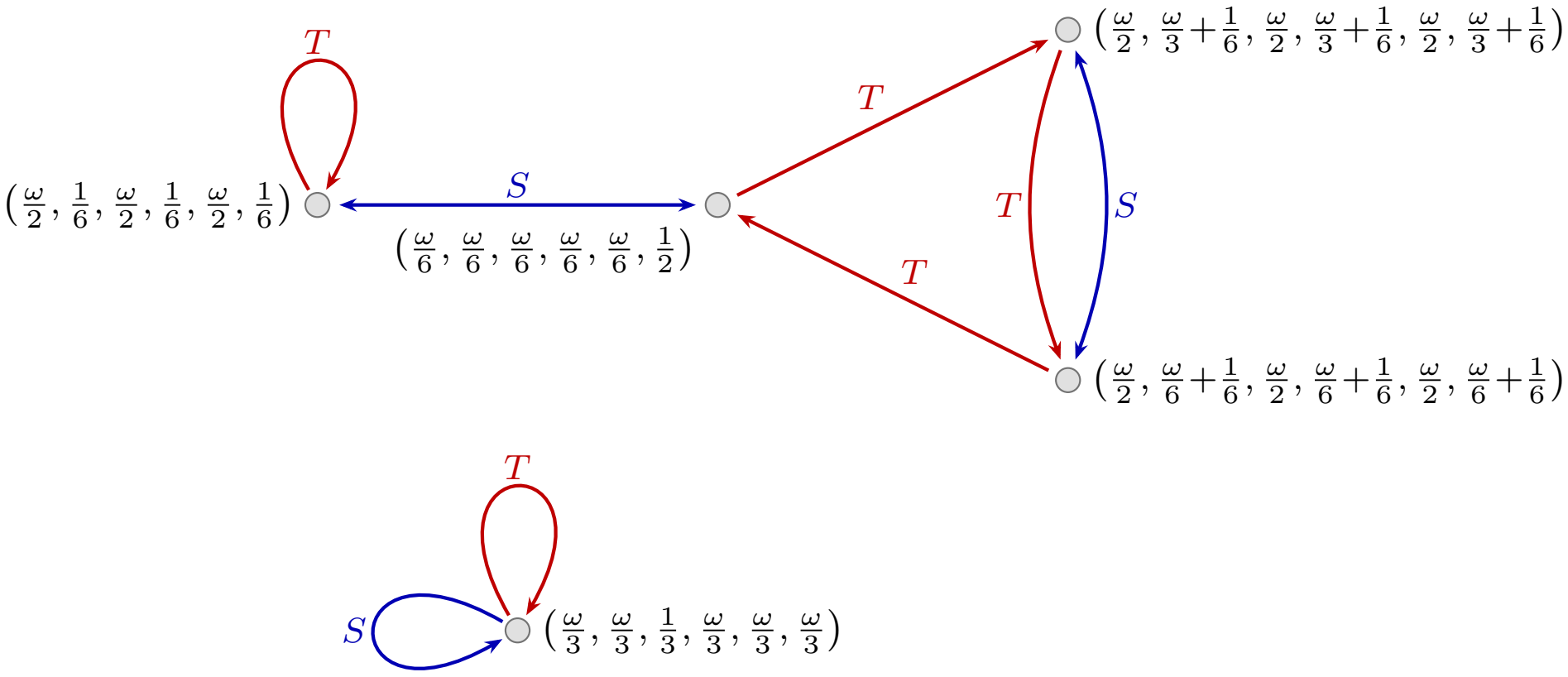
\begin{figure}[htb!]
\centering
\begin{tikzpicture}
 \node[sol, label={[sollbl,align=center]180:\scriptsize
    $\left(\tfrac{\omega}{2},\tfrac16,\tfrac{\omega}{2},\tfrac16,
     \tfrac{\omega}{2},\tfrac16\right)$}]                     (n1) at (0,0) {};
  \node[sol, label={[sollbl,align=center,label distance=1pt]225:\scriptsize
    $\left(\tfrac{\omega}{6},\tfrac{\omega}{6},\tfrac{\omega}{6},
     \tfrac{\omega}{6},\tfrac{\omega}{6},\tfrac12\right)$}]   (n2) at (3.2,0) {};
  \node[sol, label={[sollbl,align=center]0:\scriptsize
    $\left(\tfrac{\omega}{2},\tfrac{\omega}{3}{+}\tfrac16,\tfrac{\omega}{2},
     \tfrac{\omega}{3}{+}\tfrac16,\tfrac{\omega}{2},\tfrac{\omega}{3}{+}\tfrac16\right)$}]
                                                              (n3) at (6.0,1.4) {};
  \node[sol, label={[sollbl,align=center]0:\scriptsize
    $\left(\tfrac{\omega}{2},\tfrac{\omega}{6}{+}\tfrac16,\tfrac{\omega}{2},
     \tfrac{\omega}{6}{+}\tfrac16,\tfrac{\omega}{2},\tfrac{\omega}{6}{+}\tfrac16\right)$}]
                                                              (n4) at (6.0,-1.4) {};
  \draw[Tloop] (n1) to[out=90+30,in=90-30,looseness=40]
               node[edgelbl, above]{$T$} (n1);
  \draw[Sedge] (n1) -- node[edgelbl, above]{$S$} (n2);
  \draw[Tdir]  (n2) -- node[edgelbl, above left]{$T$} (n3);
  \draw[Tdir]  (n3) to[bend right=20] node[edgelbl, left]{$T$} (n4);
  \draw[Tdir]  (n4) -- node[edgelbl, above right]{$T$} (n2);
  \draw[Sedge] (n3) to[bend left=20] node[edgelbl, right]{$S$} (n4);
  \begin{scope}[yshift=-3.4cm, xshift=1.6cm]
    \node[sol, label={[sollbl]0:\scriptsize
      $\left(\tfrac{\omega}{3},\tfrac{\omega}{3},\tfrac13,\tfrac{\omega}{3},
       \tfrac{\omega}{3},\tfrac{\omega}{3}\right)$}]          (m) at (0,0) {};
    \draw[Sloop] (m) to[out=180-30,in=180+30,looseness=40]
                 node[edgelbl, left]{$S$} (m);
    \draw[Tloop] (m) to[out=90+30,in=90-30,looseness=40]
                 node[edgelbl, above]{$T$} (m);
  \end{scope}
\end{tikzpicture}
\caption{The $\mathrm{PSL}(2,\zz)$ orbits of the fully rational $E_6$ solutions: a
four-element orbit of the $A_2$ type (top), reflecting the center $\zz_3$, and a
singlet (bottom). The generator $T$ acts as a three-cycle on the three
nodes on the right, and fixes the fourth.}
\label{fig:E6orbits}
\end{figure}

Organized into orbits of the $\mathrm{PSL}(2,\zz)$ action of
section~\ref{subsub:physsol} (figures~\ref{fig:exc-singlets}--\ref{fig:E6orbits}),
these solutions display a simple pattern: for a cyclic center $\zz_n$ of the simply
connected group, the largest orbit has $n+1$ elements. Thus $E_6$, with center $\zz_3$,
gives a four-element orbit of the $A_2$ type (see \cite{Fazzi:2026fao}); $E_7$, with
center $\zz_2$, a three-element orbit of the $A_1$ type; and the centerless $G_2$,
$F_4$, and $E_8$ only singlets. This is consistent with the lower-rank cases, where
$A_1$ and $B_2\cong C_2$, with center $\zz_2$, give three-element orbits, while for
$D_2\cong A_1\oplus A_1$, whose center $\zz_2\times\zz_2$ is not cyclic, the orbits are
those of pairs of $A_1$ solutions, of sizes three and six. It is what one expects on
general grounds for a cyclic center $\zz_n$, with $n$ prime as here:
$\mathrm{PSL}(2,\zz)$ acts on the $n$-torsion points of the torus through
$\mathrm{PSL}(2,\mathbb{F}_n)$, whose orbit on $\mathbb{P}^1(\mathbb{F}_n)$ has $n+1$
elements, while with trivial center there is no torsion structure to permute. That
the orbits come out this way is a nontrivial check on solutions obtained by guesswork.

Finally, one could relax the specialization to equal angular momenta and treat
$p\neq q$, following \cite{Benini:2018mlo,Benini:2020gjh,Aharony:2024ntg}. For commensurate
fugacities $p=h^a$, $q=h^b$, with $h\coloneqq e^{2\pi i\omega}$ and $a,b\in\nn$ coprime \cite[Eq.~(3.2)]{Benini:2018mlo}, the Bethe operators are again elliptic on a single torus, so that the
polynomialization applies unchanged.

\section*{Acknowledgments}

We are grateful to A.~Amariti, C.~Closset, and O.~Mamroud for useful discussions, and to
R.~Eager for informing us of forthcoming work \cite{eagerpaper} confirming the absence of
continuous families for $B_N$ and $C_N$ SYM. We also thank the authors of \cite{DeMarco:2026wud} for
informing us of their upcoming work, which uses a version
of the polynomial method to further explore the correspondence between BAE solutions and integrable systems studied in \cite{ArabiArdehali:2019orz,Benini:2021ano,Fazzi:2026wkb,Amariti:2026pen,ohadpaper}. This work is supported by the Royal Society International Exchanges grant
IES\textbackslash R2\textbackslash 242034, and forms part of the Ph.D.\ projects of A.E.\ and
K.K., the latter supported by the Engineering and Physical Sciences Research Council
[Studentship 2934922]. We thank the Universities of Birmingham, Milano, and Milano-Bicocca for
hospitality at various stages of this work.

\appendix

\section{Exponential prefactors in the Bethe operators}
\label{app:exponentials}

The Bethe operators \eqref{eq:Qoperators} contain, besides theta functions, an
exponential prefactor linear in the holonomies. In the literature on the BAEs it
has rarely been discussed explicitly, and has been handled in one of two ways.
Either the representatives of the chemical potentials are chosen so that it
cancels, as in the trade of $\Delta_3$ for $-\Delta_1-\Delta_2$ in
$\mathcal{N}=4$ SYM, or the shift of one $\Delta_I$ for the conifold and the SPP
\cite{Benini:2020gjh,Amariti:2025vjd}; or it is absorbed into the Lagrange
multiplier that imposes the tracelessness of the $\mathfrak{u}(N)$ holonomies, on
the grounds that its dependence on the holonomies drops out on the solutions
considered \cite{Benini:2018ywd,Lanir:2019abx,GonzalezLezcano:2019nca,Benini:2021ano,Amariti:2026pen}, typically the ``basic'' ones of \cite{Hosseini:2016cyf}. In
this appendix we show that the first procedure is an identity, legitimate
whenever a simple integrality criterion is met, and that this is always the case
for toric quivers. The second is not justified in general: the exponent turns out
to be proportional, at each node, to the invariant form $\kappa^a$, so that in
$\mathfrak{u}(N)$ variables the exponent of the $i$-th equation is proportional to
$u_i$ itself, and is not common to all the equations. Since the theories
considered in that literature are toric, the first procedure was always
available, and the results are unaffected. From the point of view of the general
method of section~\ref{sub:general_algo} the question does not arise at all: the
Bethe operators are elliptic, and are treated as elliptic functions, exponentials
included.

Passing from $\theta_0$ to $\theta_1$ by means of \eqref{eq:theta-def},
$\theta_1(x)=i\,e^{i\pi\omega/4-i\pi x}(q;q)_\infty\,\theta_0(x)$, the linear term
in the exponent of $P$ cancels against the conversion, leaving
\begin{equation}\label{eq:Ptheta1}
    P(x)=C\,\frac{e^{-i\pi x^2/\omega}}{\theta_1(x)}\ ,
    \quad C\coloneqq i\,e^{i\pi\omega/4}(q;q)_\infty\ .
\end{equation}
Insert \eqref{eq:Ptheta1} into \eqref{eq:Qoperators}, write
$x_\rho\coloneqq\langle\rho,u\rangle+\Delta_\rho$, with
$\Delta_\rho\coloneqq\Delta_I$ for $\rho\in\mathcal{R}_I$, and use that the
weights of every $\mathbf{R}_I$ sum to zero.\footnote{For $H\in\mathfrak{h}$ one
has $\sum_{\rho\in\mathcal{R}_I}\langle\rho,H\rangle=\Tr_{\mathbf{R}_I}H$, and
semisimplicity gives $\alg=[\alg,\alg]$, so that every $H$ is a sum of commutators
and its trace vanishes in any representation. Hence
$\sum_{\rho\in\mathcal{R}_I}\rho=0$ in $\mathfrak{h}^\ast$, and in particular
$\sum_{\rho\in\mathcal{R}_I}\rho_i=0$ for each $i$.} The constants $C$ then drop
out, and
\begin{equation}\label{eq:Qsplit}
    Q_i(u)=(-1)^{\langle2\rho_{\mathcal{W}},v_i\rangle}\,
    \exp\!\left(-\frac{i\pi}{\omega}\sum_{\rho\in\mathcal{R}}\rho_i\,x_\rho^2\right)
    \prod_{\rho\in\mathcal{R}}\theta_1(x_\rho)^{-\rho_i}\ .
\end{equation}
Expanding $x_\rho^2=\langle\rho,u\rangle^2+2\Delta_\rho\langle\rho,u\rangle+\Delta_\rho^2$
gives three terms:
\begin{equation}\label{eq:threepieces}
    \sum_{\rho\in\mathcal{R}}\rho_i\,x_\rho^2
    =\underbrace{\sum_{\rho\in\mathcal{R}}\rho_i\,\langle\rho,u\rangle^2}_{\text{(i)}}
    +\,2\underbrace{\sum_{\rho\in\mathcal{R}}\Delta_\rho\,\rho_i\,\langle\rho,u\rangle}_{\text{(ii)}}
    +\underbrace{\sum_{\rho\in\mathcal{R}}\rho_i\,\Delta_\rho^2}_{\text{(iii)}}\ .
\end{equation}
Term (i) equals $A_{ijk}u^ju^k$, with
$A_{ijk}\coloneqq\sum_{\rho\in\mathcal{R}}\rho_i\rho_j\rho_k$ the cubic gauge
anomaly coefficient, and vanishes in any consistent gauge theory. (When the matter
comes in conjugate pairs, the cancellation is pairwise and can be seen by
inspection; for chiral quivers it holds only by virtue of anomaly cancellation.)
Term (iii) equals $\sum_I\Delta_I^2\sum_{\rho\in\mathcal{R}_I}\rho_i$, and
vanishes because the weights of each $\mathbf{R}_I$ sum to zero. What survives is
term (ii), i.e.\ the factor
\begin{equation}\label{eq:exp-factor}
    \exp\!\left(-\frac{2\pi i}{\omega}\sum_{j=1}^{r}\mathcal{M}_{ij}\,u^j\right)\ ,
    \quad
    \mathcal{M}_{ij}\coloneqq\sum_{\rho\in\mathcal{R}}\Delta_\rho\,\rho_i\,\rho_j
    =\sum_I\Delta_I\sum_{\rho\in\mathcal{R}_I}\rho_i\,\rho_j\ ,
\end{equation}
with $\mathcal{M}$ the $\Delta$-weighted second moment of the weights, a
symmetric $r\times r$ matrix. The exponential in \eqref{eq:Qsplit} is absent
precisely when $\mathcal{M}=0$.

Two general facts constrain $\mathcal{M}$. First, since each $Q_i$ is doubly
periodic on $E$ \cite{Benini:2018mlo}, one has
$\mathcal{M}_{ij}/\omega\in\zz$: the exponential is a monomial in the fugacities
$e^{2\pi iu^j}$, hence single-valued on the torus. Second, a flavor symmetry is
free of mixed anomalies with the gauge symmetry, as it must be in order to be a
symmetry of the quantum theory, so the flavor parts $\xi_I$ of
\eqref{eq:DeltaI} drop out of \eqref{eq:exp-factor}, and
\begin{equation}\label{eq:MviaR}
    \mathcal{M}_{ij}=\omega\sum_I r_I\sum_{\rho\in\mathcal{R}_I}\rho_i\,\rho_j\ ,
\end{equation}
which depends on the R-charges alone.

The structure of $\mathcal{M}$ is fixed by representation theory. Write
$\mathbf{R}_I=\bigotimes_a\mathbf{R}_I^a$ as in section~\ref{sub:index}, and, since $\mathcal{M}$ is a bilinear form on $\mathfrak{h}$, compute it in a basis adapted to the nodes. For $v_i$ and $v_j$ in two different nodes $a$
and $b$, the sum over the weights of $\mathbf{R}_I$ factorizes, and
\begin{equation}
    \sum_{\rho\in\mathcal{R}_I}\rho_i\,\rho_j\ \propto\
    \left(\sum_{w\in\mathbf{R}_I^a}w_i\right)\left(\sum_{w'\in\mathbf{R}_I^b}w'_j\right)=0\ ,
\end{equation}
so that the blocks of $\mathcal{M}$ between different nodes vanish. Within the
block of node $a$, invariance forces
\begin{equation}\label{eq:Dynkin}
    \sum_{\rho\in\mathcal{R}_I}\rho_i\,\rho_j=\mathcal{T}_a(\mathbf{R}_I)\,\kappa^a_{ij}\ ,
    \quad
    \mathcal{T}_a(\mathbf{R}_I)\coloneqq2\,T_a(\mathbf{R}_I^a)\prod_{b\neq a}\dim\mathbf{R}_I^b\ ,
\end{equation}
since for $\alg_a$ simple the invariant symmetric bilinear forms on
$\mathfrak{h}_a$ form a one-dimensional space. Here $\kappa^a$ is the invariant
form on $\mathfrak{h}_a$ normalized so that long roots have length squared $2$,
and $T_a$ the Dynkin index in the same normalization (e.g., $\tfrac12$ for the
fundamental of $\mathfrak{su}(N)$, and the dual Coxeter number for the adjoint).
Hence $\mathcal{M}^{(a)}=\omega\big(\sum_Ir_I\,\mathcal{T}_a(\mathbf{R}_I)\big)\kappa^a$,
and $\mathcal{M}=0$ amounts to one scalar condition per node,
\begin{equation}\label{eq:exp-condition}
    \sum_I r_I\,\mathcal{T}_a(\mathbf{R}_I)=0\ ,
\end{equation}
the R-weighted analogue of the one-loop beta-function coefficient.

Finally, consider the dependence of the Bethe operators on the representatives chosen
for the $\Delta_I$. A shift by a multiple of $\omega$,
\begin{equation}\label{eq:shifts}
    \Delta_I\ \mapsto\ \hat\Delta_I\coloneqq\Delta_I-m_I\,\omega\ ,
    \quad m_I\in\zz\ ,
\end{equation}
leaves each $P(x_\rho)$ invariant up to a sign, since $P(x+\omega)=-P(x)$, and the signs
cancel in $Q_i$ because the weights of each $\mathbf{R}_I$ sum to zero. Rewriting the same
$Q_i$ in terms of the $\theta_1(\langle\rho,u\rangle+\hat\Delta_\rho)$ by the
quasi-periodicity $\theta_1(z+\omega)=-e^{-i\pi\omega-2\pi iz}\theta_1(z)$ produces an
exponential of exactly the type \eqref{eq:exp-factor}: the net effect is
$r_I\mapsto r_I-m_I$ in \eqref{eq:MviaR}. These are identities, so the BAEs are
unchanged; only their presentation is. A shift by integers $n_I$, instead, changes each
$\theta_1$ only by a sign, which cancels, but changes the exponential in \eqref{eq:Qsplit}
by $\exp\big(-\tfrac{2\pi i}{\omega}\sum_In_I\,\mathcal{T}_a(\mathbf{R}_I)\,\kappa^a_{ij}u^j\big)$
at node $a$. It leaves the $Q_i$ unchanged only along anomaly-free directions,
$\sum_In_I\,\mathcal{T}_a(\mathbf{R}_I)=0$ at every node, such as the flavor shifts;
otherwise it yields different BAEs, as for the familiar choice of the integer in
\eqref{eq:Wconstraint} for $\mathcal{N}=4$ SYM \cite{Benini:2018ywd}. Throughout, we fix
this integer as stated in each case. Combining, we arrive at the criterion used in
section~\ref{sub:quivereqs}: the exponential prefactors can be removed from the Bethe operators if and
only if
\begin{equation}\label{eq:exp-criterion}
    \sum_I m_I\,\mathcal{T}_a(\mathbf{R}_I)=n_a\ ,\quad
    n_a\coloneqq\sum_I\mathcal{T}_a(\mathbf{R}_I)-2\,T_a(\mathrm{adj})\ ,
\end{equation}
admits a simultaneous integer solution $\{m_I\}$ for \emph{all} nodes $a$.
We call such theories shiftable. Three comments are in order.

First, the R-charges have dropped out of \eqref{eq:exp-criterion}: for any
anomaly-free R-symmetry, with charges $r'_I$,
$T_a(\mathrm{adj})+\sum_IT_a(\mathbf{R}_I^a)\prod_{b\neq a}\dim\mathbf{R}_I^b\,(r'_I-1)=0$
at every node, i.e.\ $\sum_Ir'_I\,\mathcal{T}_a(\mathbf{R}_I)=n_a$. Hence
\eqref{eq:exp-criterion} has an integer solution if and only if the theory admits
an anomaly-free R-symmetry with integer charges, and one may take $m_I=r'_I$. The
criterion depends only on $\alg$ and on the matter representations.

Second, \eqref{eq:exp-criterion} is the Bethe Ansatz counterpart of a structure
already met in the Cardy-like limit of the index. There, the expansion is
controlled by rescaled chemical potentials $\hat\Delta_I$, and the limit must be
taken imposing anomaly cancellation for them,
$T_a(\mathrm{adj})+\sum_IT_a(\mathbf{R}_I)(\hat\Delta_I-1)=0$: one condition per
node, weighted by Dynkin indices, exactly as in \eqref{eq:exp-criterion}. That
statement was established in \cite[Eq.~(3.9)]{Amariti:2021ubd} for any 4D
$\mathcal{N}=1$ theory with gauge algebra of type $ABC\!D$;\footnote{It was later used in \cite[Eqs. (3.1) \& (3.2)]{Cassani:2021fyv} for A-type SYM, and in \cite[Eq. (2.17)]{ArabiArdehali:2021sfg}.}
\eqref{eq:exp-criterion} implements the same observation in the Bethe Ansatz
approach, for any $\alg=\bigoplus_a\alg_a$ and any matter content.

Third, for a toric quiver with equal ranks (D3-branes at a toric
Calabi--Yau singularity, with no fractional branes), all nodes carry
$\mathfrak{su}(N)$ algebras and all matter is bifundamental or adjoint, so that $\mathcal{T}_a=N$ for a bifundamental
ending at $a$ and $\mathcal{T}_a=2N$ for an adjoint of $a$. With
$2T_a(\mathrm{adj})=2N$, \eqref{eq:exp-criterion} reduces to
\begin{equation}\label{eq:toriccriterion}
    \sum_{I\,\ni\,a}c_{aI}\,m_I=d_a-2\ ,\quad c_{aI}\in\{1,2\}\ ,
\end{equation}
$d_a$ being the number of arrow endpoints at node $a$, adjoints counted twice. A
simultaneous integer solution always exists: by the first comment, it suffices to
assign R-charge $2$ to the fields of an extremal perfect matching of the brane
tiling, and $0$ to the others, which is an anomaly-free R-symmetry
\cite{Butti:2005vn}. For the conifold this is the shift of a single
$\Delta_I$ by $2\omega$, and for $\mathcal{N}=4$ SYM, the simplest toric quiver,
the trade of $\Delta_3$ for $-\Delta_1-\Delta_2$. This is why the shift of one $\Delta_I$ was always available in the toric
literature. Being toric is sufficient, but not necessary. Every $\mathcal{N}=2$ Lagrangian theory is shiftable as well: with $m_I=1$ for every chiral
in a hypermultiplet, full or half, and $m_I=0$ for the adjoint chirals, the left-hand side
of \eqref{eq:exp-criterion} at node $a$ is the sum of $\mathcal{T}_a$ over the
hypermultiplet chirals, which equals $n_a$ because the contributions of the adjoint chiral
and of the gaugini cancel. This covers the orthosymplectic quivers of section~\ref{sub:quiver-results},
which are neither toric nor of type $A$. The criterion can fail, however. For instance, take $\mathfrak{su}(3)$ with $k$
pairs of chirals in the symmetric $\mathbf6$ and its conjugate, which admits the anomaly-free R-symmetry $r=1-\tfrac{3}{5k}$: every chiral has $\mathcal{T}_a=5$,
while $n_a=10k-6$ is not divisible by $5$.

\section{The polynomial equations for \texorpdfstring{$A_1$}{A1} and \texorpdfstring{$A_2$}{A2} SYM}
\label{app:A1A2}

We illustrate the route of section~\ref{subsub:specialSYM} on the two lowest ranks, where
the polynomial systems can be followed explicitly.

\subsection{\texorpdfstring{$A_1$}{A1}: only isolated solutions}
\label{app:sub:A1}

For $\mathfrak{su}(2)$ there is a single positive root $\alpha$, and in the star basis of
section~\ref{subsub:basischoice} the only coordinate is $u^1=\langle\alpha,u\rangle$, which we
denote simply by $u$. After the substitution \eqref{eq:substitution1}, the BAE
\eqref{eq:QinF} reads $\varphi(-u)=\varphi(u)$, and by \eqref{eq:f-sub}
\begin{equation}
    \varphi(\pm u)=\pm d_1S+d_2(C-1)+D-1\ ,\quad
    S\coloneqq\sn(2u)\ ,\quad C\coloneqq\cn(2u)\ ,\quad D\coloneqq\dn(2u)\ .
\end{equation}
The even parts cancel, and together with the Pythagorean identities
\eqref{eq:pythagoras} the polynomial system is
\begin{equation}\label{eq:A1poly}
    d_1S=0\ ,\quad S^2+C^2-1=0\ ,\quad m\,S^2+D^2-1=0\ .
\end{equation}
Since $d_1$ is proportional to $c_1$, it is nonzero for generic chemical potentials, so
that $S=0$ and $C,D\in\{\pm1\}$. The system is triangular, with B\'ezout number
$1\cdot2\cdot2=4$: homotopy continuation tracks $4$ paths, all of which end at finite
nonsingular solutions, $(S,C,D)=(0,\pm1,\pm1)$ with all four choices of signs. Since
$\sn(2u)=0$ if and only if $2u\in\zz+\omega\zz$, these are the four half-periods, told
apart by the signs of $C$ and $D$:
\begin{equation}\label{eq:A1sols}
    \begin{array}{c|cccc}
        (C,D) & (1,1) & (-1,1) & (-1,-1) & (1,-1)\\ \hline
        u & 0 & \tfrac12 & \tfrac{\omega}{2} & \tfrac{1+\omega}{2}\\[2pt]
        \text{HL label} & \text{wall} & \{2,1,0\} & \{1,2,0\} & \{1,2,1\}
    \end{array}
\end{equation}
The point $u=0$ lies on the wall $\langle\alpha,u\rangle=0$, where $\mathcal{Z}$ vanishes
because of the vector-multiplet factor in \eqref{eq:int_formula}, so that it does not
contribute (section~\ref{subsub:physsol}). The other three are the HL solutions for $N=2$,
with the labels \eqref{eq:HLlabels} shown, in agreement with \cite{Benini:2021ano}, and
their sum reproduces the integral.

\subsection{\texorpdfstring{$A_2$}{A2}: the continuous family in polynomial form}
\label{app:sub:A2}

In the star basis, the positive roots of $\mathfrak{su}(3)$ have components $(1,0)$,
$(0,1)$, and $(-1,1)$, so that after the substitution \eqref{eq:substitution1} the Bethe
operators \eqref{eq:QinF} are
\begin{equation}
    Q_1=\frac{\varphi(-u^1)\,\varphi(u^2-u^1)}{\varphi(u^1)\,\varphi(u^1-u^2)}\ ,\quad
    Q_2=\frac{\varphi(-u^2)\,\varphi(u^1-u^2)}{\varphi(u^2)\,\varphi(u^2-u^1)}\ .
\end{equation}
Expanding $\varphi(\pm(u^2-u^1))$ by the addition theorems, clearing denominators, and
eliminating $C_1,C_2,D_1,D_2$ by resultants with the Pythagorean identities
\eqref{eq:pythagoras}, the BAEs $Q_1=1$ and $Q_2=1$ become polynomial equations in $S_1$
and $S_2$ alone, which factorize as
\begin{equation}\label{eq:A2fact}
    \begin{aligned}
        \mathcal{C}(S_1,S_2)\,B(S_1,S_2)^2\,S_1^4\,(S_1-S_2)^4\,(1-mS_1^2S_2^2)^8&=0\ ,\\
        \mathcal{C}(S_1,S_2)\,B(S_2,S_1)^2\,S_2^4\,(S_1-S_2)^4\,(1-mS_1^2S_2^2)^8&=0\ ,
    \end{aligned}
\end{equation}
with $\mathcal{C}$ given in \eqref{eq:A2curve} below, and
\begin{equation}\label{eq:A2B}
    B(S_1,S_2)\coloneqq S_2^2\,(1-mS_1^4)^2-4S_1^2\,(1-S_1^2)(1-mS_1^2)\ .
\end{equation}
By the double-argument formulae \eqref{eq:jacobi-double}, $B(S_1,S_2)=0$ if and only if
$S_2^2=\sn^2(4u^1)$, i.e.\ $\sn(2u^2)=\pm\sn(4u^1)$.

A solution of the BAEs must annihilate one factor of each equation. The factors $S_i$,
$S_1-S_2$, and $1-mS_1^2S_2^2$ vanish on loci introduced by the insertion of
$1=-\theta_1(-x)/\theta_1(x)$ and by the denominators of the addition theorems, and
back-substitution into \eqref{eq:theta1_BAE} shows that they contain no further
solutions. What remains is the common factor $\mathcal{C}$, whose zero set is a curve on
which both equations hold, and the pair $B(S_1,S_2)=B(S_2,S_1)=0$, whose solutions are
isolated: the four HL solutions, together with Weyl-fixed points on the walls, which do
not contribute. The curve $\mathcal{C}=0$ is the polynomial form of the continuous family
of \cite[Eq.~(4.18)]{Benini:2021ano}. It is symmetric under $S_1\leftrightarrow S_2$ and
under $(S_1,S_2)\mapsto(-S_1,-S_2)$, of total degree $16$, and depends on the chemical
potentials only through $m$ and $d\equiv d_2$, not through $d_1$. Explicitly, in terms of
the symmetric monomials $\mu_{a,b}\coloneqq S_1^aS_2^b+S_1^bS_2^a$ for $a>b$ and
$\mu_{a,a}\coloneqq S_1^aS_2^a$,
\begin{equation}\label{eq:A2curve}
    \mathcal{C}(S_1,S_2)=\sum_{(a,b)}c_{a,b}\,\mu_{a,b}\ ,
\end{equation}
where the sum runs over the nineteen pairs $(a,b)$, $a\geq b$, listed in
\eqref{eq:A2coeffs}, all with $a+b$ even, and
\begin{align}
c_{8,8}&=m^2\,c_{8,0}\ ,\notag\\
c_{8,6}&=m\,c_{8,2}\ ,\notag\\
c_{7,7}&=16\,d^{2}m(d + 1)^{2}\big(d^{10}+4d^{9}+6d^{8}-d^{8}m+4d^{7}+2d^{6}m^{2}\notag\\
&\quad+2d^{4}m+4d^{3}m^{3}-d^{2}m^{2}+6d^{2}m^{3}+4dm^{3}+m^{3}\big)\ ,\notag\\
c_{8,4}&=\big(d^{16}+8d^{15}+24d^{14}-8d^{14}m+32d^{13}-40d^{13}m\notag\\
&\quad+16d^{12}-36d^{12}m+16d^{12}m^{2}+136d^{11}m+96d^{11}m^{2}+328d^{10}m\notag\\
&\quad+168d^{10}m^{2}+256d^{9}m+24d^{9}m^{2}+64d^{8}m-122d^{8}m^{2}+64d^{8}m^{3}\notag\\
&\quad+24d^{7}m^{2}+256d^{7}m^{3}+168d^{6}m^{2}+328d^{6}m^{3}+96d^{5}m^{2}+136d^{5}m^{3}\notag\\
&\quad+16d^{4}m^{2}-36d^{4}m^{3}+16d^{4}m^{4}-40d^{3}m^{3}+32d^{3}m^{4}-8d^{2}m^{3}\notag\\
&\quad+24d^{2}m^{4}+8dm^{4}+m^{4}\big)\ ,\notag\\
c_{7,5}&=4\,\big(d^{16}+8d^{15}+26d^{14}-2d^{14}m+44d^{13}+40d^{12}\notag\\
&\quad+52d^{12}m+8d^{12}m^{2}+16d^{11}+184d^{11}m+36d^{11}m^{2}+314d^{10}m\notag\\
&\quad+78d^{10}m^{2}+304d^{9}m+144d^{9}m^{2}+32d^{9}m^{3}+160d^{8}m+182d^{8}m^{2}\notag\\
&\quad+160d^{8}m^{3}+32d^{7}m+144d^{7}m^{2}+304d^{7}m^{3}+78d^{6}m^{2}+314d^{6}m^{3}\notag\\
&\quad+36d^{5}m^{2}+184d^{5}m^{3}+16d^{5}m^{4}+8d^{4}m^{2}+52d^{4}m^{3}+40d^{4}m^{4}\notag\\
&\quad+44d^{3}m^{4}-2d^{2}m^{3}+26d^{2}m^{4}+8dm^{4}+m^{4}\big)\ ,\notag\\
c_{6,6}&=2\,\big(3d^{16}+24d^{15}+80d^{14}+144d^{13}+40d^{13}m+152d^{12}\notag\\
&\quad+276d^{12}m+24d^{12}m^{2}+96d^{11}+792d^{11}m+144d^{11}m^{2}+32d^{10}\notag\\
&\quad+1152d^{10}m+336d^{10}m^{2}+896d^{9}m+360d^{9}m^{2}+64d^{9}m^{3}+352d^{8}m\notag\\
&\quad+306d^{8}m^{2}+352d^{8}m^{3}+64d^{7}m+360d^{7}m^{2}+896d^{7}m^{3}+336d^{6}m^{2}\notag\\
&\quad+1152d^{6}m^{3}+32d^{6}m^{4}+144d^{5}m^{2}+792d^{5}m^{3}+96d^{5}m^{4}+24d^{4}m^{2}\notag\\
&\quad+276d^{4}m^{3}+152d^{4}m^{4}+40d^{3}m^{3}+144d^{3}m^{4}+80d^{2}m^{4}+24dm^{4}\notag\\
&\quad+3m^{4}\big)\ ,\notag\\
c_{8,2}&=8\,d^{2}(d + 1)^{2}\big(d^{10}+4d^{9}+4d^{8}-3d^{8}m-8d^{7}m+2d^{6}m\notag\\
&\quad+4d^{6}m^{2}+12d^{5}m+12d^{5}m^{2}+4d^{4}m+2d^{4}m^{2}-8d^{3}m^{2}\notag\\
&\quad-3d^{2}m^{2}+4d^{2}m^{3}+4dm^{3}+m^{3}\big)\ ,\notag\\
c_{7,3}&=8\,d(d + 1)^{2}\big(d^{12}+8d^{11}+22d^{10}-2d^{10}m+28d^{9}-4d^{9}m\notag\\
&\quad+16d^{8}+15d^{8}m+8d^{8}m^{2}+44d^{7}m+36d^{7}m^{2}+52d^{6}m\notag\\
&\quad+52d^{6}m^{2}+36d^{5}m+44d^{5}m^{2}+8d^{4}m+15d^{4}m^{2}+16d^{4}m^{3}\notag\\
&\quad-4d^{3}m^{2}+28d^{3}m^{3}-2d^{2}m^{2}+22d^{2}m^{3}+8dm^{3}+m^{3}\big)\ ,\notag\\
c_{6,4}&=16\,d(d + 1)^{2}\big(2d^{12}+13d^{11}+d^{11}m+33d^{10}+5d^{10}m+41d^{9}\notag\\
&\quad+17d^{9}m+24d^{8}+46d^{8}m+8d^{8}m^{2}+8d^{7}+90d^{7}m\notag\\
&\quad+42d^{7}m^{2}+94d^{6}m+94d^{6}m^{2}+42d^{5}m+90d^{5}m^{2}+8d^{5}m^{3}\notag\\
&\quad+8d^{4}m+46d^{4}m^{2}+24d^{4}m^{3}+17d^{3}m^{2}+41d^{3}m^{3}+5d^{2}m^{2}\notag\\
&\quad+33d^{2}m^{3}+dm^{2}+13dm^{3}+2m^{3}\big)\ ,\notag\\
c_{5,5}&=16\,d(d + 1)^{2}\big(3d^{12}+19d^{11}+2d^{11}m+48d^{10}+12d^{10}m+60d^{9}\notag\\
&\quad+37d^{9}m+40d^{8}+89d^{8}m+12d^{8}m^{2}+8d^{7}+132d^{7}m\notag\\
&\quad+62d^{7}m^{2}+116d^{6}m+116d^{6}m^{2}+62d^{5}m+132d^{5}m^{2}+8d^{5}m^{3}\notag\\
&\quad+12d^{4}m+89d^{4}m^{2}+40d^{4}m^{3}+37d^{3}m^{2}+60d^{3}m^{3}+12d^{2}m^{2}\notag\\
&\quad+48d^{2}m^{3}+2dm^{2}+19dm^{3}+3m^{3}\big)\ ,\notag\\
c_{8,0}&=16\,d^{4}(d + 1)^{4}(d^{2} - m)^{2}\ ,\notag\\
c_{7,1}&=32\,d^{3}(d + 1)^{4}\big(d^{6}+2d^{5}+2d^{4}-d^{4}m-d^{2}m+2d^{2}m^{2}+2dm^{2}+m^{2}\big)\ ,\notag\\
c_{6,2}&=16\,d^{2}(d + 1)^{2}\big(d^{10}+11d^{9}+39d^{8}+4d^{8}m+64d^{7}+20d^{7}m\notag\\
&\quad+50d^{6}+38d^{6}m+4d^{6}m^{2}+20d^{5}+42d^{5}m+20d^{5}m^{2}\notag\\
&\quad+4d^{4}+38d^{4}m+50d^{4}m^{2}+20d^{3}m+64d^{3}m^{2}+4d^{2}m\notag\\
&\quad+39d^{2}m^{2}+11dm^{2}+m^{2}\big)\ ,\notag\\
c_{5,3}&=16\,d^{2}(d + 1)^{2}\big(5d^{10}+35d^{9}+4d^{9}m+101d^{8}+28d^{8}m+148d^{7}\notag\\
&\quad+84d^{7}m+124d^{6}+150d^{6}m+8d^{6}m^{2}+52d^{5}+186d^{5}m\notag\\
&\quad+52d^{5}m^{2}+8d^{4}+150d^{4}m+124d^{4}m^{2}+84d^{3}m+148d^{3}m^{2}\notag\\
&\quad+28d^{2}m+101d^{2}m^{2}+4dm+35dm^{2}+5m^{2}\big)\ ,\notag\\
c_{4,4}&=16\,d^{2}(d + 1)^{2}\big(8d^{10}+52d^{9}+8d^{9}m+139d^{8}+48d^{8}m+202d^{7}\notag\\
&\quad+132d^{7}m+159d^{6}+226d^{6}m+12d^{6}m^{2}+68d^{5}+260d^{5}m\notag\\
&\quad+68d^{5}m^{2}+12d^{4}+226d^{4}m+159d^{4}m^{2}+132d^{3}m+202d^{3}m^{2}\notag\\
&\quad+48d^{2}m+139d^{2}m^{2}+8dm+52dm^{2}+8m^{2}\big)\ ,\notag\\
c_{6,0}&=64\,d^{5}(d + m)(d + 1)^{5}\ ,\notag\\
c_{5,1}&=64\,d^{4}(d + m)(d + 1)^{5}(2 d^{2} + 3 d + 2)\ ,\notag\\
c_{4,2}&=64\,d^{3}(d + m)(d + 1)^{3}\big(d^{6}+7d^{5}+18d^{4}+25d^{3}+18d^{2}+7d+1\big)\ ,\notag\\
c_{3,3}&=64\,d^{3}(d + m)(d + 1)^{3}\big(2d^{6}+10d^{5}+25d^{4}+32d^{3}+25d^{2}+10d+2\big)\ .\label{eq:A2coeffs}
\end{align}

\section{The genus-two theory \texorpdfstring{$\mathcal{G}$}{G}}
\label{app:G}

Theory $\mathcal{G}$ is the $n_g=1$, $N_c=2$ member of family \emph{i)} of
\cite[Sec.~4.1]{Amariti:2021lhk}, with all NS5-branes parallel, so that both nodes carry an adjoint
chiral and the theory is $\mathcal{N}=2$. Its gauge algebra is
$\mathfrak{so}(4)\oplus\mathfrak{usp}(2)\cong\mathfrak{su}(2)_a\oplus\mathfrak{su}(2)_b\oplus\mathfrak{su}(2)_c$,
with an adjoint chiral $\phi_1$ of $\mathfrak{so}(4)$, i.e.\ of
$\mathfrak{su}(2)_a\oplus\mathfrak{su}(2)_b$, an adjoint chiral $\phi_2$ of
$\mathfrak{usp}(2)=\mathfrak{su}(2)_c$, and a full hypermultiplet $X_{12},X_{21}$ in the
bifundamental $(\mathbf4,\mathbf2)=(\mathbf2,\mathbf2,\mathbf2)$; a half-hypermultiplet would
leave both beta functions nonzero. Every chiral has R-charge $\tfrac23$, and the
superpotential $W=\phi_1X_{12}X_{21}-\phi_2X_{21}X_{12}$ gives
$\Delta_{\phi_1}=\Delta_{\phi_2}\eqqcolon\Delta_\phi$ and
$\Delta_{12}+\Delta_{21}+\Delta_\phi=2\omega$. The flavor symmetries are $\U(1)_F$, with
charge $1$ for $X_{12},X_{21}$ and $-2$ for $\phi_{1,2}$, and $\U(1)_B$, with charges $\pm1$
for $X_{12},X_{21}$. All chirals have the same Dynkin index at each node, so that
\eqref{eq:exp-criterion} reads $m_\phi+m_{12}+m_{21}=2$ at every node, and is solved by
$m_{12}=2$. We shift $\Delta_{12}$ by $-2\omega$ accordingly, so that from now on
\begin{equation}\label{eq:G-shift}
    \Delta_{12}+\Delta_{21}+\Delta_\phi=0\ .
\end{equation}

Writing $u_a,u_b,u_c$ for the holonomies of the three nodes, the weights of the
trifundamental are $\pm u_a\pm u_b\pm u_c$, and the roots are $\pm2u_a$, $\pm2u_b$,
$\pm2u_c$. The center $\zz_2^3$ acts on the trifundamental by the product of its three
signs, so that $Z_\text{mat}\cong\zz_2^2$ consists of the elements of product one. It is
not diagonal, and $\Lambda_\text{mat}$, the cocharacter lattice of
$(\mathrm{SO}(4)\times\mathrm{USp}(2))/\zz_2$, has the basis $(\tfrac12,\tfrac12,0)$,
$(0,\tfrac12,\tfrac12)$, $(\tfrac12,0,\tfrac12)$. The corresponding coordinates are
\begin{equation}
    u^1=u_a+u_b-u_c\ ,\quad u^2=-u_a+u_b+u_c\ ,\quad u^3=u_a-u_b+u_c\ ,
\end{equation}
and in these coordinates the holonomy torus
$\mathfrak{h}/(\Lambda_\text{mat}+\omega\Lambda_\text{mat})$ of the reduced presentation is
$E^3$, one copy for each $u^i$. With
$U\coloneqq u^1+u^2+u^3=u_a+u_b+u_c$, the trifundamental weights are $\pm u^1$, $\pm u^2$,
$\pm u^3$, $\pm U$, while the roots of the three nodes are $\pm(u^1+u^3)$, $\pm(u^1+u^2)$,
$\pm(u^2+u^3)$. All signs $(-1)^{\langle2\rho_{\mathcal{W}},v_i\rangle}$ are $+1$. Both
chirals of the hypermultiplet carry every trifundamental weight, so that the blocks
\eqref{eq:block} of the trifundamental weights and of the roots are
\begin{equation}
    \mathcal{F}_X(x)=\frac{\theta_1(x+\Delta_{12})\,\theta_1(x+\Delta_{21})}
    {\theta_1(-x+\Delta_{12})\,\theta_1(-x+\Delta_{21})}\ ,\quad
    \mathcal{F}_\phi(x)=\frac{\theta_1(x+\Delta_\phi)}{\theta_1(-x+\Delta_\phi)}\ ,
\end{equation}
and the Bethe operators \eqref{eq:Qsplit-main} are
\begin{equation}\label{eq:G-BAE}
    Q_k=\Big(\mathcal{F}_X(u^k)\,\mathcal{F}_X(U)\prod_{l\neq k}\mathcal{F}_\phi(u^k+u^l)\Big)^{-1}\ ,
    \quad k=1,2,3\ .
\end{equation}
Although $\mathcal{G}$ is not block-elliptic (section~\ref{subsub:shiftable}), the three
Bethe operators \eqref{eq:G-BAE} share most of their factors, and the BAEs can be solved
in closed form, as we now show. Homotopy continuation and numerical irreducible
decomposition, applied to the polynomial system, return the same isolated solutions and
the same two-dimensional component, as they should.

\subsection{The two-dimensional family}
\label{app:sub:famG}

The three Bethe operators \eqref{eq:G-BAE} share most of their factors. $Q_k$ depends on
$u^k$ through $\mathcal{F}_X(u^k)$ and through the adjoint factors of the two roots that
contain $u^k$. Since $u^k+u^l=U-u^m$ whenever $\{k,l,m\}=\{1,2,3\}$, it can be written as
\begin{equation}\label{eq:G-F}
    Q_k^{-1}=F_U(u^k)\,\mathcal{F}_X(U)\prod_{m=1}^3\mathcal{F}_\phi(U-u^m)\ ,\quad
    F_U(y)\coloneqq\frac{\mathcal{F}_X(y)}{\mathcal{F}_\phi(U-y)}\ ,
\end{equation}
where the product now runs over all three coordinates and is the same for every $k$. The
three Bethe operators thus differ only through $F_U(u^k)$, and the BAEs $Q_k=1$ are
equivalent to
\begin{equation}\label{eq:G-reduced}
    c\,\mathcal{F}_X(U)\prod_{m=1}^3\mathcal{F}_\phi(U-u^m)=1\ ,\quad
    c\coloneqq F_U(u^1)=F_U(u^2)=F_U(u^3)\ .
\end{equation}
In words, $F_U$ must take the same value $c$ at the three coordinates, and one of the
BAEs must hold.

We now show that both conditions are met along a two-dimensional family, obtained by
fixing $U$ and $c$ and solving for the coordinates. We use three standard facts about
elliptic functions. A ratio of $\theta_1$ functions with as many zeros as poles is
elliptic if and only if the zeros and the poles have the same sum modulo $\zz+\omega\zz$,
by the quasi-periodicity of $\theta_1$. An elliptic function of degree $n$, i.e.\ with
$n$ poles in a fundamental cell, takes every value in $\mathbb{P}^1$ exactly $n$ times,
counted with multiplicity. And by Abel's theorem, which also entered the proof of
lemma~\ref{lemma:FSdet}, the $n$ points at which it takes a given value add up to the sum
of its poles, modulo $\zz+\omega\zz$.

As a function of $y$, $F_U$ has zeros at $-\Delta_{12}$, $-\Delta_{21}$ and $U-\Delta_\phi$,
and poles at $\Delta_{12}$, $\Delta_{21}$ and $U+\Delta_\phi$. The two sums differ by
$2(\Delta_{12}+\Delta_{21}+\Delta_\phi)$, which vanishes by \eqref{eq:G-shift}. Hence $F_U$ is
elliptic of degree three, and for every $c\in\mathbb{P}^1$ the equation $F_U(y)=c$ has
three solutions $y_1,y_2,y_3$, with
\begin{equation}\label{eq:G-Abel}
    y_1+y_2+y_3=\Delta_{12}+\Delta_{21}+U+\Delta_\phi=U\ .
\end{equation}
Taking them as coordinates, $(u^1,u^2,u^3)=(y_1,y_2,y_3)$ in any order, the coordinates add
up to $U$, as they should, and $F_U$ takes the common value $c$ on them. The second
condition in \eqref{eq:G-reduced} thus holds by construction.

The first condition holds as well, for every $c$. At fixed $U$, consider the product
\begin{equation}
    \Pi(c)\coloneqq c\prod_{m=1}^3\mathcal{F}_\phi(U-y_m)
\end{equation}
as a function of $c$. Being symmetric in the three solutions, it does not depend on how
they are labeled, and is a meromorphic function on $\mathbb{P}^1$. It could vanish or
diverge only where $c$ does, or where one of the $y_m$ reaches the zero $U+\Delta_\phi$ or
the pole $U-\Delta_\phi$ of $\mathcal{F}_\phi(U-y)$. Since $U-\Delta_\phi$ is a zero of
$F_U$ and $U+\Delta_\phi$ a pole, the latter happens only at $c=0$ and $c=\infty$, and
there the two effects cancel. As $c\to0$, one of the solutions approaches $U-\Delta_\phi$,
linearly in $c$, where $\mathcal{F}_\phi(U-y)$ has a simple pole, which cancels the simple
zero of the explicit factor $c$. Equivalently, for that solution
$c\,\mathcal{F}_\phi(U-y_m)=\mathcal{F}_X(y_m)$ by the definition of $F_U$, which tends to
the finite and nonzero value $\mathcal{F}_X(U-\Delta_\phi)$. The same happens at
$c=\infty$, with the roles of zero and pole exchanged. Having neither zeros nor poles,
$\Pi$ is constant, and its value at $c=0$, where the three solutions are the zeros of
$F_U$, is
\begin{equation}
    \Pi=\mathcal{F}_X(U-\Delta_\phi)\,\mathcal{F}_\phi(U+\Delta_{12})\,\mathcal{F}_\phi(U+\Delta_{21})
    =\mathcal{F}_X(U)^{-1}\ .
\end{equation}
For the last equality, write the three blocks in terms of $\theta_1$ and eliminate
$\Delta_\phi$ by \eqref{eq:G-shift}: two of the four $\theta_1$ functions in the numerators
cancel against two in the denominators, by the oddness of $\theta_1$, and the remaining
ones make up $\mathcal{F}_X(U)^{-1}$. Hence $\Pi(c)\,\mathcal{F}_X(U)=1$, which is the first
condition in \eqref{eq:G-reduced}.

\begin{figure}[ht]
\centering
\begin{tikzpicture}[x={(4cm,0cm)},y={(1.1cm,3.2cm)},
  torus/.style={draw=black!70,thick,fill=black!3},
  dot/.style={circle,fill,inner sep=1.6pt},
  hol/.style={circle,draw,thick,fill=white,inner sep=1.5pt},
  pol/.style={cross out,draw,thick,inner sep=1.8pt},
  traj/.style={thick,line cap=round}]
\begin{scope}
  \path[torus] (0,0)--(1,0)--(1,1)--(0,1)--cycle;
  \node[below left] at (0,0) {\small $0$};
  \node[below] at (1,0) {\small $1$};
  \node[left] at (0,1) {\small $\omega$};
  \draw[traj,blue!70!black,->,>=stealth] plot[smooth] coordinates {(0.579,0.774) (0.575,0.763) (0.568,0.753) (0.560,0.744) (0.552,0.735) (0.543,0.726) (0.535,0.717) (0.526,0.709) (0.518,0.700) (0.510,0.691) (0.502,0.681) (0.494,0.672) (0.487,0.662) (0.480,0.652) (0.473,0.641) (0.468,0.631) (0.462,0.620) (0.457,0.609) (0.453,0.597) (0.448,0.585) (0.445,0.574) (0.442,0.562) (0.439,0.550) (0.436,0.538) (0.434,0.526) (0.432,0.514) (0.430,0.502) (0.428,0.490) (0.427,0.478) (0.425,0.465) (0.424,0.453) (0.423,0.441) (0.421,0.429) (0.420,0.417) (0.419,0.405) (0.418,0.393) (0.416,0.380) (0.415,0.368) (0.414,0.356) (0.413,0.344) (0.411,0.332) (0.410,0.320) (0.409,0.307) (0.408,0.295) (0.407,0.283) (0.407,0.271) (0.407,0.259) (0.408,0.247) (0.413,0.236) (0.420,0.227) (0.421,0.226)};
  \draw[traj,red!70!black] plot[smooth] coordinates {(0.660,0.817) (0.656,0.828) (0.654,0.840) (0.652,0.852) (0.648,0.864) (0.644,0.875) (0.640,0.886) (0.635,0.897) (0.630,0.908) (0.624,0.919) (0.618,0.929) (0.612,0.940) (0.605,0.950) (0.598,0.960) (0.591,0.969) (0.584,0.979) (0.576,0.988) (0.568,0.997)};
  \draw[traj,red!70!black,->,>=stealth] plot[smooth] coordinates {(0.565,0.000) (0.556,0.008) (0.547,0.016) (0.537,0.024) (0.528,0.031) (0.517,0.037) (0.507,0.043) (0.496,0.048) (0.485,0.053) (0.473,0.057) (0.461,0.060) (0.450,0.062) (0.437,0.064) (0.425,0.063) (0.413,0.061) (0.402,0.056) (0.393,0.048) (0.389,0.041)};
  \draw[traj,green!50!black] plot[smooth] coordinates {(0.911,0.859) (0.923,0.858) (0.935,0.858) (0.947,0.859) (0.959,0.861) (0.971,0.863) (0.983,0.865) (0.995,0.868)};
  \draw[traj,green!50!black] plot[smooth] coordinates {(0.000,0.870) (0.012,0.874) (0.023,0.878) (0.034,0.883) (0.045,0.889) (0.055,0.895) (0.065,0.902) (0.075,0.909) (0.084,0.917) (0.094,0.925) (0.102,0.934) (0.111,0.942) (0.119,0.951) (0.127,0.960) (0.136,0.969) (0.144,0.978) (0.152,0.987) (0.160,0.996)};
  \draw[traj,green!50!black,->,>=stealth] plot[smooth] coordinates {(0.164,0.000) (0.173,0.009) (0.182,0.017) (0.191,0.025) (0.201,0.032) (0.211,0.040) (0.221,0.047) (0.231,0.053) (0.242,0.059) (0.252,0.065) (0.263,0.071) (0.274,0.076) (0.285,0.081) (0.296,0.086) (0.307,0.092) (0.318,0.098) (0.328,0.105) (0.337,0.113) (0.343,0.123) (0.347,0.135) (0.350,0.147) (0.350,0.159) (0.348,0.170) (0.342,0.181) (0.340,0.183)};
  \node[hol] at (0.579,0.774) {};
  \node[hol] at (0.660,0.817) {};
  \node[hol] at (0.911,0.859) {};
  \node[pol] at (0.421,0.226) {};
  \node[pol] at (0.340,0.183) {};
  \node[pol] at (0.389,0.041) {};
  \node[dot,blue!70!black] at (0.465,0.626) {};
  \node[dot,red!70!black] at (0.621,0.923) {};
  \node[dot,green!50!black] at (0.064,0.901) {};
  \node[star,star points=5,fill=black,inner sep=1.4pt] at (0.150,0.450) {};
  \node[left] at (0.150,0.450) {\small $U$};
  \node at (0.5,-0.25) {\small (a) the component, at fixed $U$};
\end{scope}
\begin{scope}[xshift=7.4cm]
  \path[torus] (0,0)--(1,0)--(1,1)--(0,1)--cycle;
  \node[below left] at (0,0) {\small $0$};
  \node[below] at (1,0) {\small $1$};
  \node[left] at (0,1) {\small $\omega$};
  \node[hol] at (0.00,0.00) {};
  \node[dot] at (0.00,0.25) {};
  \node[above right,inner sep=1pt] at (0.00,0.25) {\scriptsize 2};
  \node[hol] at (0.00,0.50) {};
  \node[dot] at (0.00,0.75) {};
  \node[above right,inner sep=1pt] at (0.00,0.75) {\scriptsize 2};
  \node[dot] at (0.25,0.00) {};
  \node[above right,inner sep=1pt] at (0.25,0.00) {\scriptsize 1};
  \node[dot] at (0.25,0.25) {};
  \node[above right,inner sep=1pt] at (0.25,0.25) {\scriptsize 3};
  \node[dot] at (0.25,0.50) {};
  \node[above right,inner sep=1pt] at (0.25,0.50) {\scriptsize 4};
  \node[dot] at (0.25,0.75) {};
  \node[above right,inner sep=1pt] at (0.25,0.75) {\scriptsize 5};
  \node[hol] at (0.50,0.00) {};
  \node[dot] at (0.50,0.25) {};
  \node[above right,inner sep=1pt] at (0.50,0.25) {\scriptsize 6};
  \node[hol] at (0.50,0.50) {};
  \node[dot] at (0.50,0.75) {};
  \node[above right,inner sep=1pt] at (0.50,0.75) {\scriptsize 6};
  \node[dot] at (0.75,0.00) {};
  \node[above right,inner sep=1pt] at (0.75,0.00) {\scriptsize 1};
  \node[dot] at (0.75,0.25) {};
  \node[above right,inner sep=1pt] at (0.75,0.25) {\scriptsize 5};
  \node[dot] at (0.75,0.50) {};
  \node[above right,inner sep=1pt] at (0.75,0.50) {\scriptsize 4};
  \node[dot] at (0.75,0.75) {};
  \node[above right,inner sep=1pt] at (0.75,0.75) {\scriptsize 3};
  \node at (0.5,-0.25) {\small (b) the isolated solutions};
\end{scope}
\end{tikzpicture}
\caption{BAE solutions of theory $\mathcal{G}$ on the torus $E$, the parallelogram with
opposite sides identified. (a) At fixed $U$ (star), the zeros (circles) and poles
(crosses) of $F_U$. As $c$ runs from $0$ to $\infty$ along a ray, the three solutions of
$F_U(y)=c$ move from the zeros to the poles along the three curves, always adding up to
$U$; the dots are the three solutions at one value of $c$. Every ordering of them gives a
solution $(u^1,u^2,u^3)$, and varying $c$ and $U$ sweeps out the two-dimensional
component. (b) The isolated solutions $u^1=u^2=u^3=t$, drawn at $t$. The four points with
$2t\in\zz+\omega\zz$ (circles) are Weyl fixed; the other twelve are paired by
$t\mapsto-t$ into six physical solutions, labeled in the order of \eqref{eq:G-phys}.}
\label{fig:G}
\end{figure}
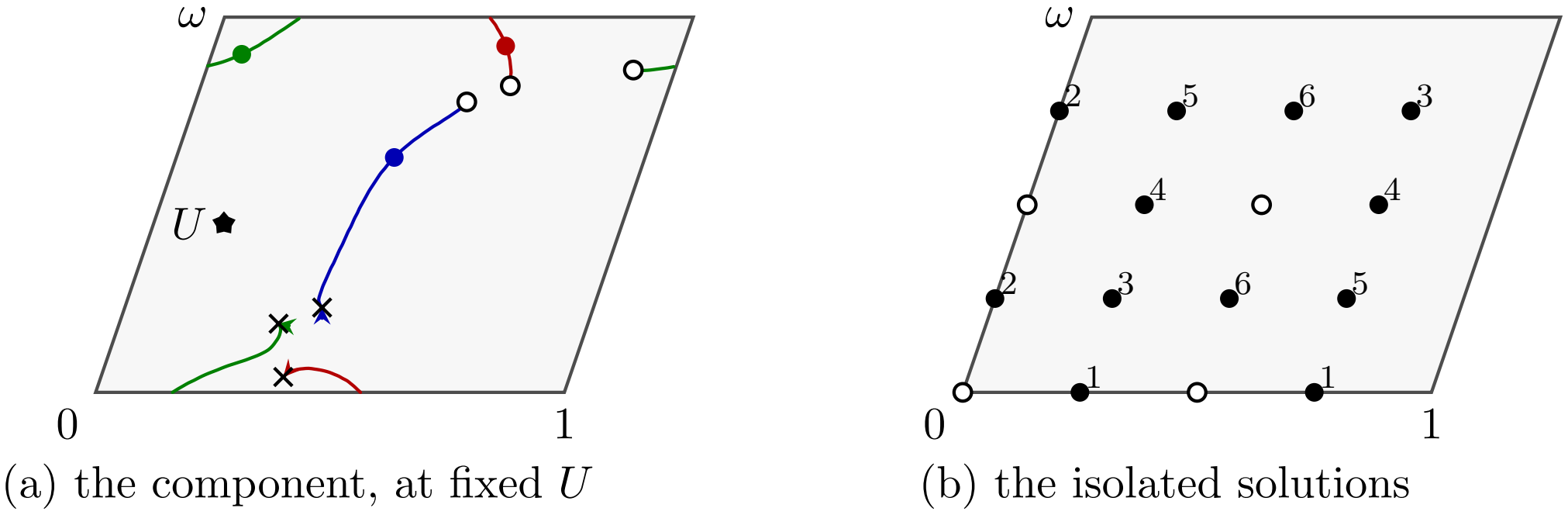

In summary, for every $U\in E$ and $c\in\mathbb{P}^1$ the three solutions of $F_U(y)=c$,
taken in any order as the coordinates, solve the BAEs, whatever the chemical potentials.
Explicitly, the component is the surface
\begin{equation}\label{eq:G-family}
    F_U(u^1)=F_U(u^2)=F_U(u^3)\ ,\qquad
    F_U(y)=\frac{\theta_1(y+\Delta_{12})\,\theta_1(y+\Delta_{21})\,\theta_1(y-U+\Delta_\phi)}
    {\theta_1(\Delta_{12}-y)\,\theta_1(\Delta_{21}-y)\,\theta_1(U+\Delta_\phi-y)}\ ,
\end{equation}
in $E^3$, with $U=u^1+u^2+u^3$. A pair $(U,c)$ gives six of its points, the six orderings
of $(y_1,y_2,y_3)$, and as $U$ and $c$ vary these points sweep out the component, which
covers $E\times\mathbb{P}^1$ six times (figure~\ref{fig:G}(a)).

The component is irreducible. At fixed $U$, $F_U$ presents $E$ as a threefold cover of
$\mathbb{P}^1$, with six branch points by the Riemann--Hurwitz formula, simple for generic
chemical potentials. Since $E$ is connected, moving $c$ around the branch points permutes
the three solutions transitively, and around a simple branch point it exchanges two of
them. A transitive group of permutations of three objects containing a transposition is
the whole of $S_3$, so all six orderings are connected. The Weyl group maps the solution
set to itself, and hence the component, its only positive-dimensional part. Finally, at
every point we tested the Jacobian of the Bethe operators has rank one, equal to the
codimension of the component, which is therefore reduced.

\subsection{The isolated solutions}
\label{app:sub:isoG}

The two-dimensional component accounts
for every solution off the diagonal $u^1=u^2=u^3$. To see this, take any solution and let
$c$ be the common value of $F_U$ on its coordinates. Since $F_U$ has degree three, it takes
this value at exactly three points, which add up to $U=u^1+u^2+u^3$ by \eqref{eq:G-Abel}.
If two coordinates differ, say $u^1\neq u^3$, they are two of these three points, and the
third one is $U-u^1-u^3=u^2$. The solution is then an ordering of the three points, and
lies on the component. The argument fails only when the three coordinates coincide,
since a value taken at a point $t$ need not be taken there three times.

On the diagonal, $u^k=t$, the three Bethe operators \eqref{eq:G-BAE} coincide, and the BAEs
reduce to the single equation
\begin{equation}\label{eq:G-diag}
    \mathcal{F}_X(t)\,\mathcal{F}_X(3t)\,\mathcal{F}_\phi(2t)^2=1\ .
\end{equation}
The left-hand side is $Q_k^{-1}$ restricted to the diagonal, hence an elliptic function of
$t$. Its poles come from those of the blocks: $\mathcal{F}_X(t)$ has two, at
$t=\Delta_{12}$ and $t=\Delta_{21}$; $\mathcal{F}_X(3t)$ has eighteen, at the nine solutions of
each of $3t=\Delta_{12}$ and $3t=\Delta_{21}$; and $\mathcal{F}_\phi(2t)^2$ has eight,
counted with multiplicity, at the four solutions of $2t=\Delta_\phi$. Its degree is
therefore $28$, and \eqref{eq:G-diag} has $28$ solutions on $E$.

Sixteen of them are the $4$-torsion points, $4t\in\zz+\omega\zz$, for every value of the
chemical potentials. This follows from two symmetries of the Bethe operators
(section~\ref{subsub:quivers}). First, since the matter is vector-like,
$Q_k(-u)=Q_k(u)^{-1}$. Second, under a Weyl reflection the Bethe operators transform like
the basis vectors of $\Lambda_\text{mat}$ they are attached to. The reflection
$u_a\mapsto-u_a$ maps the first basis vector $(\tfrac12,\tfrac12,0)$ to
$(-\tfrac12,\tfrac12,0)$, the second basis vector minus the third, and correspondingly
\begin{equation}
    Q_1(u')=\frac{Q_2(u)}{Q_3(u)}\ ,\quad (u'^1,u'^2,u'^3)=(-u^3,U,-u^1)\ ,
\end{equation}
where $u'$ is the image of $u$. On the diagonal $Q_2=Q_3$, so that $Q_1(u')=1$. For a
$4$-torsion point, $u'=(-t,3t,-t)$ coincides with the diagonal point $(-t,-t,-t)$, since
$3t=-t$ modulo $\zz+\omega\zz$. Hence $Q_1=1$ at $-t$, and by the first symmetry at $t$ as
well; so are $Q_2$ and $Q_3$, which coincide with $Q_1$ on the diagonal. The other twelve
solutions of \eqref{eq:G-diag} lie on the two-dimensional component: we checked numerically
that the Jacobian of the Bethe operators has rank one there, as it must on a
two-dimensional component.

The solution set of $\mathcal{G}$ thus consists of the two-dimensional component and of
the sixteen isolated solutions
\begin{equation}\label{eq:G-iso}
    (u^1,u^2,u^3)=(t,t,t)\ ,\quad
    t\in\Big\{\tfrac{a+b\,\omega}{4}\,:\,a,b=0,1,2,3\Big\}\ ,
\end{equation}
i.e.\ $u_a=u_b=u_c=t$. The four with $2t\in\zz+\omega\zz$, namely
$t\in\{0,\tfrac12,\tfrac\omega2,\tfrac{1+\omega}2\}$, are fixed by the Weyl group, and do
not contribute, since $\mathcal{Z}=0$ there. On the other twelve, every Weyl reflection
acts as $t\mapsto-t$, so that they form the six physical solutions
\begin{equation}\label{eq:G-phys}
    \{t,-t\}\ ,\quad t\in\Big\{\tfrac14\,,\ \tfrac\omega4\,,\ \tfrac{1+\omega}4\,,\
    \tfrac14+\tfrac\omega2\,,\ \tfrac14+\tfrac{3\omega}4\,,\ \tfrac12+\tfrac\omega4\Big\}\ ,
\end{equation}
shown in figure~\ref{fig:G}(b). Their contributions do not add up to the integral
\eqref{eq:int_formula}: as for the SPP, the continuous component contributes to the index.
Here, however, the component is known in closed form, which makes it a natural test case
for the residue currents of \cite[Sec.~8]{Fazzi:2026fao}.

\subsection{The dumbbell frame \texorpdfstring{$\mathcal{G}'$}{G'}}
\label{app:sub:dumbG}

When two legs of a trinion are glued to each other, its half-hypermultiplet in the
$(\mathbf2,\mathbf2,\mathbf2)$ decomposes under the diagonal $\mathfrak{su}(2)$ of the two
legs as $(\mathbf3\oplus\mathbf1)\otimes\mathbf2$. Theory $\mathcal{G}'$ thus has gauge
algebra $\mathfrak{su}(2)_\text{L}\oplus\mathfrak{su}(2)_\text{M}\oplus\mathfrak{su}(2)_\text{R}$, adjoint chirals
$\phi_\text{L},\phi_\text{M},\phi_\text{R}$, half-hypermultiplets $Y_\text{L}\in(\mathbf3,\mathbf2,\mathbf1)$ and
$Y_\text{R}\in(\mathbf1,\mathbf2,\mathbf3)$, and a hypermultiplet $q,\tilde q\in(\mathbf1,\mathbf2,\mathbf1)$,
formed by the two remaining half-hypermultiplets. Each handle node sees an adjoint
hypermultiplet, and the middle node four doublet hypermultiplets, so that all beta
functions vanish. The superpotential couples each hypermultiplet to the adjoints of the
nodes under which it is charged, and gives $\Delta_{\phi_\text{L}}=\Delta_{\phi_\text{M}}=\Delta_{\phi_\text{R}}
\eqqcolon\Delta_\phi$, $\Delta_{Y_\text{L}}=\Delta_{Y_\text{R}}\eqqcolon\Delta_Y$ with
$2\Delta_Y+\Delta_\phi=2\omega$, and $\Delta_q+\Delta_{\tilde q}+\Delta_\phi=2\omega$, with
$\Delta_q-\Delta_{\tilde q}\eqqcolon2\beta$ free. R-charge $1$ for every hypermultiplet chiral
and $0$ for the adjoints is an anomaly-free integer R-symmetry, so that the theory is
shiftable with $m=1$ for all hypermultiplet chirals. We shift accordingly, so that from now
on $2\Delta_Y+\Delta_\phi=0$ and $\Delta_q+\Delta_{\tilde q}+\Delta_\phi=0$.

The centers of the handle nodes act trivially on the matter, so that $\Lambda_\text{mat}$
consists of the coweights of $\mathfrak{su}(2)_\text{L}$ and $\mathfrak{su}(2)_\text{R}$ and of the coroots
of $\mathfrak{su}(2)_\text{M}$. In terms of the holonomies $u_\text{L},u_\text{M},u_\text{R}$ of the three nodes, the
corresponding coordinates are $u^1=2u_\text{L}$, $u^2=u_\text{M}$, $u^3=2u_\text{R}$. The weights of $Y_\text{L}$ are
$\pm u^1\pm u^2$ and $\pm u^2$, those of $Y_\text{R}$ are $\pm u^3\pm u^2$ and $\pm u^2$, those of
$q$ and $\tilde q$ are $\pm u^2$, and the roots are $\pm u^1$, $\pm2u^2$, $\pm u^3$. With the
blocks \eqref{eq:block}
\begin{equation}
    \mathcal{F}_Y(x)=\frac{\theta_1(x+\Delta_Y)}{\theta_1(-x+\Delta_Y)}\ ,\quad
    \mathcal{F}_q(x)=\frac{\theta_1(x+\Delta_q)\,\theta_1(x+\Delta_{\tilde q})}
    {\theta_1(-x+\Delta_q)\,\theta_1(-x+\Delta_{\tilde q})}\ ,
\end{equation}
and $\mathcal{F}_\phi$ as before, the Bethe operators are
\begin{subequations}\label{eq:Gp-BAE}
\begin{align}
    Q_1&=-\Big(\mathcal{F}_Y(u^1+u^2)\,\mathcal{F}_Y(u^1-u^2)\,\mathcal{F}_\phi(u^1)\Big)^{-1}\ ,\\
    Q_2&=\Big(\mathcal{F}_Y(u^2+u^1)\,\mathcal{F}_Y(u^2-u^1)\,\mathcal{F}_Y(u^2+u^3)\,
    \mathcal{F}_Y(u^2-u^3)\,\mathcal{F}_Y(u^2)^2\,\mathcal{F}_q(u^2)\,\mathcal{F}_\phi(2u^2)^2\Big)^{-1}\ ,\\
    Q_3&=-\Big(\mathcal{F}_Y(u^3+u^2)\,\mathcal{F}_Y(u^3-u^2)\,\mathcal{F}_\phi(u^3)\Big)^{-1}\ ,
\end{align}
\end{subequations}
the signs $(-1)^{\langle2\rho_{\mathcal{W}},v_i\rangle}$ being $-1$ along the coweights of the
handle nodes.

\subsubsection{The continuous family}
\label{app:subsub:dumbGfam}

At fixed $u^2$, the equation $Q_1=1$ involves only $u^1$, through an elliptic function of
degree three, by the shift, and likewise $Q_3=1$ involves only $u^3$. The middle equation is
then a single equation for $u^2$, with isolated solutions in general. The exception is
$u^2=-\Delta_Y$, where the zero of $\mathcal{F}_Y(u^2)$ meets the pole of
$\mathcal{F}_\phi(2u^2)$. There, by the shift and the oddness of $\theta_1$, the three blocks
in $Q_1$ combine into $-1$, so that $Q_1=1$ for every $u^1$, and likewise $Q_3=1$ for every
$u^3$. The middle equation reduces to
\begin{equation}\label{eq:Gp-family}
    \mathbb{F}(u^1)\,\mathbb{F}(u^3)\,\mathbb{F}(\beta)
    =\frac{4\,\theta_1(2\Delta_Y)^2}{\theta_1(4\Delta_Y)^2}\ ,
\end{equation}
with
\begin{equation}
     \mathbb{F}(y)\coloneqq\mathcal{F}_Y(y-\Delta_Y)\,\mathcal{F}_Y(-y-\Delta_Y)
    =-\frac{\theta_1(y)^2}{\theta_1(2\Delta_Y-y)\,\theta_1(2\Delta_Y+y)}\ ,
\end{equation}
where we used that $\mathcal{F}_Y(u^2)^2\mathcal{F}_\phi(2u^2)^2$ tends to
$\theta_1(4\Delta_Y)^2/(4\,\theta_1(2\Delta_Y)^2)$ and $\mathcal{F}_q(-\Delta_Y)=\mathbb{F}(\beta)$.
Since $\mathbb{F}$ is elliptic of degree two, \eqref{eq:Gp-family} defines a curve in $E\times E$.
Together with its Weyl image at $u^2=\Delta_Y$, it forms a one-dimensional family of
solutions, at every value of the chemical potentials.

The family \eqref{eq:Gp-family} is irreducible. Since $\mathbb{F}$ is even and elliptic of
degree two, for every $u^1$ the equation \eqref{eq:Gp-family} has exactly two solutions
$\pm u^3$, Weyl images of each other, and as $u^1$ varies, $\mathbb{F}(u^3)$ runs through
the branch values of $\mathbb{F}$, around which the two are exchanged.

\subsubsection{The isolated solutions}
\label{app:subsub:dumbGiso}

The remaining solutions are isolated, and they too can be found in closed form. By the
quasi-periodicity of $\theta_1$ and the shift $2\Delta_Y+\Delta_\phi=0$, the three blocks of
$Q_1$ multiply to $-1$ whenever $u^1$ is one of the three nonzero half-periods, whatever
$u^2$, so that $Q_1=1$ there. Since $Q_1=1$ is an equation of degree three in $u^1$, these
are its only solutions for $u^2\neq\pm\Delta_Y$, and likewise for $u^3$. No root vanishes
at these points, since $u_\text{L}=u^1/2$ and $u_\text{R}=u^3/2$ sit at quarter-periods.

It remains to solve $Q_2=1$ for $u^2$. The two blocks of each pair combine into a ratio of
$\theta_1$ functions at $u^2\pm\Delta_Y$,
\begin{equation}
    \mathcal{F}_Y(u^2+y)\,\mathcal{F}_Y(u^2-y)
    =\frac{\theta_1(u^2+\Delta_Y+y)\,\theta_1(u^2+\Delta_Y-y)}
    {\theta_1(u^2-\Delta_Y+y)\,\theta_1(u^2-\Delta_Y-y)}\ ,
\end{equation}
and $\mathcal{F}_q(u^2)$ is of the same form, with $y=\beta$. For $u^1=u^3=\tfrac12$, the
zeros and poles of these factors at $\pm\Delta_Y$ plus a half-period cancel against those of
$\mathcal{F}_Y(u^2)^2\mathcal{F}_\phi(2u^2)^2$, and $Q_2=1$ becomes
\begin{align}
    &\theta_1(u^2+\Delta_Y+\beta)\,\theta_1(u^2+\Delta_Y-\beta)\,
    \theta_1(u^2+\Delta_Y+\tfrac12)\,\theta_1(u^2+\Delta_Y-\tfrac12)\ \cdot \nonumber \\
    &\!\cdot\theta_1(u^2-\Delta_Y+\tfrac\omega2)\,\theta_1(u^2-\Delta_Y-\tfrac\omega2)\,
    \theta_1(u^2-\Delta_Y+\tfrac{1+\omega}2)\,\theta_1(u^2-\Delta_Y-\tfrac{1+\omega}2)\nonumber \\
    &=\big(\Delta_Y\to-\Delta_Y\big)\ ,\label{eq:Gp-iso}
\end{align}
and similarly for $u^1=u^3=\tfrac\omega2$ and $u^1=u^3=\tfrac{1+\omega}2$, with the three
half-periods permuted. The ratio of the two sides is elliptic of degree eight in $u^2$.
Four of its eight solutions are the half-periods, on the wall $2u^2\in\zz+\omega\zz$ of
$\mathfrak{su}(2)_\text{M}$, where $\mathcal{Z}$ vanishes; the other four form two Weyl
pairs $\pm u^2$. If instead $u^1\neq u^3$, the same cancellation leaves, at
$x=u^2\pm\Delta_Y$, an even elliptic function of $x$ of degree two, which takes the same
value at $u^2+\Delta_Y$ and $u^2-\Delta_Y$ only on the wall. The isolated solutions are
therefore six physical solutions: $u^1=u^3$ at one of the three nonzero half-periods, and
$u^2$ one of the two Weyl pairs solving \eqref{eq:Gp-iso}.

\subsubsection{Polynomial method}
\label{app:subsub:dumbGnum}

Homotopy continuation of the polynomial system, certified, finds exactly the six isolated
solutions above, and the numerical irreducible decomposition finds no positive-dimensional
component other than \eqref{eq:Gp-family}. The integrals of $\mathcal{G}$ and
$\mathcal{G}'$ agree to $10^{-10}$ at the parameter point \eqref{eq:parpoint-quivers}, with
$\Delta_Y=\tfrac12(\Delta_{12}+\Delta_{21})$ and $\beta=\Delta_{12}-\Delta_{21}$ in terms of
the chemical potentials of $\mathcal{G}$ before the shifts, i.e.\ with $q$ and $\tilde q$ of
charges $\pm2$ under $\U(1)_B$. The contributions of the six isolated solutions coincide one
by one with those of the six physical solutions \eqref{eq:G-phys} of $\mathcal{G}$, with
$u^1=u^3=2t$, so that the two frames have the same isolated part. Since in both frames
the isolated solutions alone do not reproduce the index, the families of $\mathcal{G}$
and $\mathcal{G}'$, of dimension two and one, contribute, and equally.

\section{The \texorpdfstring{$\mathcal{N}=1^\ast$}{N=1*} Witten index on \texorpdfstring{$T^3$}{T3}}
\label{app:nilpotent}

In this appendix we test, for $B_N$ and $C_N$ SYM at $N=3,4$, the conjecture of
section~\ref{subsub:physsol}:
\begin{equation}\label{eq:N1star-conj}
    \mathcal{I}^{\mathcal{N}=1^\ast}_{T^3}=\mathcal{I}^\text{BAEs}_{T^3}\ .
\end{equation}
Here $\mathcal{I}^\text{BAEs}_{T^3}$ is the weighted count \eqref{eq:number_of_physical},
and $\mathcal{I}^{\mathcal{N}=1^\ast}_{T^3}$ is the Witten index on $T^3$ of the
$\mathcal{N}=1^\ast$ mass deformation of $\mathcal{N}=4$ SYM, with simply connected gauge
group $\tilde G$, restricted to the states invariant under center shifts along the three
one-cycles of $T^3$. Since we do not yet know how continuous families contribute to
either side (see the proposal involving their Euler characteristic in the introduction),
we focus for concreteness on types $B$ and $C$, which have none. It refines the correspondence
between BAE solutions and $\mathcal{N}=1^\ast$ vacua of
\cite{ArabiArdehali:2019orz,Benini:2021ano}, extended to necklace quivers in
\cite{Amariti:2026pen}, and was proposed and checked at rank two in 
\cite{Fazzi:2026fao}, to which we refer for the notation and for the details of the
computations below.

The F-term equations of the $\mathcal{N}=1^\ast$ theory make the three adjoint scalars span
the image of an $\mathfrak{su}(2)$ embedding in $\alg$, so that its classical vacua are
labeled, up to gauge transformations, by the nilpotent orbits $\mathcal{O}$ of $\alg$
\cite{Donagi:1995cf,Dorey:1999sj,Bourget:2015cza,Bourget:2015lua,Bourget:2015upj,Bourget:2016yhy}. For
$\mathfrak{so}(2N+1)$ these are the partitions of $2N+1$ whose even parts have even
multiplicity, and for $\mathfrak{usp}(2N)$ the partitions of $2N$ whose odd parts have even
multiplicity. In the vacuum $\mathcal{O}$ the gauge group is broken to the centralizer of
the $\mathfrak{su}(2)$ embedding, and we denote by $\tilde H_{\mathcal{O}}$ its preimage in
$\tilde G$, i.e.\ in $\mathrm{Spin}(2N+1)$ or $\mathrm{USp}(2N)$, simply called the
centralizer in the tables. With $r_i$ the multiplicity of the part $i$, it is the preimage
of $S\big(\prod_{i\text{ odd}}\mathrm{O}(r_i)\times\prod_{i\text{ even}}\mathrm{USp}(r_i)\big)
\subset\mathrm{SO}(2N+1)$ for type $B$, and the honest subgroup
$\prod_{i\text{ odd}}\mathrm{USp}(r_i)\times\prod_{i\text{ even}}\mathrm{O}(r_i)$ of
$\mathrm{USp}(2N)$ for type $C$. The infrared theory in the vacuum $\mathcal{O}$ is an
$\mathcal{N}=1$ gauge theory with gauge group $\tilde H_{\mathcal{O}}$: its simple factors
give confining SYM, its abelian factors massless photons, and its discrete factors
deconfined discrete gauge theories. $\mathcal{I}^{\mathcal{N}=1^\ast}_{T^3}$ is the sum
over $\mathcal{O}$ of the Witten indices of these theories on $T^3$, restricted as above.

Tables~\ref{tab:B3-T3}--\ref{tab:C4-T3} list, for each orbit, the centralizer, the infrared
phase, and the contribution to $\mathcal{I}^{\mathcal{N}=1^\ast}_{T^3}$. The totals, $47$
for $N=3$ and $160$ for $N=4$, agree with $\mathcal{I}^\text{BAEs}_{T^3}$
(table~\ref{tab:intro}), and coincide for $B_N$ and $C_N$, as S-duality requires.

Our notation in the tables is as follows. $Z\cong\zz_2$ is the center of $\tilde G$; it is
the centralizer of the principal orbit, in the first row of each table, and $H\ni Z$
indicates that $Z$ lies in the connected group $H$. A tilde denotes the preimage in
$\mathrm{Spin}(2N+1)$ of a subgroup of $\mathrm{SO}(2N+1)$. For the disconnected
centralizers we use standard group-theoretic notation: $H\rtimes K$ is a semidirect
product, $H\cdot K$ a group with normal subgroup $H$ and quotient $K$, not necessarily
split, and $\mathrm{SU}(2)\wr\zz_2=\big(\mathrm{SU}(2)\times\mathrm{SU}(2)\big)\rtimes\zz_2$
the wreath product, in which $\zz_2$ swaps the two factors. The factor $\zz_2^C$ acts on
$\mathrm{SU}(4)$ by charge conjugation, and $\mathrm{Dih}_4$ is the dihedral group of order
eight. In the infrared phases, ``SYM'' is $\mathcal{N}=1$ SYM with the connected part of
$\tilde H_{\mathcal{O}}$ as gauge group, ``$+\,\zz_2$'' adds a decoupled $\zz_2$ gauge
theory, and ``swap gauged'' and ``$C$ gauged'' denote the gauging of the corresponding
$\zz_2$ symmetry of SYM.

\begin{table}[p]
\centering\small
\renewcommand{\arraystretch}{1.1}
\begin{tabular}{@{}llll@{}}
\toprule
orbit $\mathcal{O}$ & centralizer $\tilde H_{\mathcal{O}}$ & IR phase & $\mathcal{I}^{\mathcal{N}=1^\ast}_{T^3}$\\
\midrule
$[7]$ & $Z\cong\zz_2$ & Higgs & $1$\\
$[5,1^2]$ & $\widetilde{\mathrm{O}(2)}$ & massless $\mathrm{U}(1)$ & $2+7$\\
$[3^2,1]$ & $\widetilde{\mathrm{O}(2)}$ & massless $\mathrm{U}(1)$ & $2+7$\\
$[3,2^2]$ & $\zz_2\times\mathrm{SU}(2)$ & SYM $+\,\zz_2$ & $2$\\
$[3,1^4]$ & $\mathrm{SU}(2)\wr\zz_2$ & SYM, swap gauged & $3+7\cdot2$\\
$[2^2,1^3]$ & $\mathrm{SU}(2)\times\mathrm{SU}(2)$ & SYM & $4$\\
$[1^7]$ & $\mathrm{Spin}(7)$ & SYM & $4+1$\\
\midrule
total & & & $47$\\
\bottomrule
\end{tabular}
\caption{Nilpotent orbits of $B_3=\mathfrak{so}(7)$ and their contributions to
$\mathcal{I}^{\mathcal{N}=1^\ast}_{T^3}$ for $\tilde G=\mathrm{Spin}(7)$.
Contributions written as sums separate different sectors of flat
$\tilde H_{\mathcal{O}}$-connections on $T^3$ \cite{Fazzi:2026fao}. The total agrees with
$\mathcal{I}^\text{BAEs}_{T^3}$ for $B_3$.}
\label{tab:B3-T3}

\vspace{2\baselineskip}

\renewcommand{\arraystretch}{1.1}
\begin{tabular}{@{}llll@{}}
\toprule
orbit $\mathcal{O}$ & centralizer $\tilde H_{\mathcal{O}}$ & IR phase & $\mathcal{I}^{\mathcal{N}=1^\ast}_{T^3}$\\
\midrule
$[9]$ & $Z\cong\zz_2$ & Higgs & $1$\\
$[7,1^2]$ & $\widetilde{\mathrm{O}(2)}$ & massless $\mathrm{U}(1)$ & $2+7$\\
$[5,3,1]$ & $\mathrm{Dih}_4$ & $\mathrm{Dih}_4$ gauge theory & $1+3\cdot7$\\
$[5,2^2]$ & $\zz_2\times\mathrm{SU}(2)$ & SYM $+\,\zz_2$ & $2$\\
$[5,1^4]$ & $\mathrm{SU}(2)\wr\zz_2$ & SYM, swap gauged & $3+7\cdot2$\\
$[4^2,1]$ & $\zz_2\times\mathrm{SU}(2)$ & SYM $+\,\zz_2$ & $2$\\
$[3^3]$ & $\mathrm{SU}(2)\ni Z$ & SYM & $2$\\
$[3^2,1^3]$ & $\big((\mathrm{U}(1)\times\mathrm{SU}(2))/\zz_2\big)\cdot\zz_2$ & massless $\mathrm{U}(1)$ & $4+14+21$\\
$[3,2^2,1^2]$ & $\mathrm{SU}(2)\times\widetilde{\mathrm{O}(2)}$ & massless $\mathrm{U}(1)$ & $2\cdot(2+7)$\\
$[3,1^6]$ & $\mathrm{SU}(4)\rtimes\zz_2^C$ & SYM, $C$ gauged & $4+7\cdot4$\\
$[2^4,1]$ & $\zz_2\times\mathrm{USp}(4)$ & SYM $+\,\zz_2$ & $3$\\
$[2^2,1^5]$ & $\mathrm{SU}(2)\times\mathrm{Spin}(5)$ & SYM & $6$\\
$[1^9]$ & $\mathrm{Spin}(9)$ & SYM & $5+2$\\
\midrule
total & & & $160$\\
\bottomrule
\end{tabular}
\caption{As in table~\ref{tab:B3-T3}, for $B_4=\mathfrak{so}(9)$ and
$\tilde G=\mathrm{Spin}(9)$. The total agrees with $\mathcal{I}^\text{BAEs}_{T^3}$ for
$B_4$.}
\label{tab:B4-T3}
\end{table}

\begin{table}[p]
\centering\small
\renewcommand{\arraystretch}{1.1}
\begin{tabular}{@{}llll@{}}
\toprule
orbit $\mathcal{O}$ & centralizer $\tilde H_{\mathcal{O}}$ & IR phase & $\mathcal{I}^{\mathcal{N}=1^\ast}_{T^3}$\\
\midrule
$[6]$ & $\mathrm{O}(1)=Z$ & Higgs & $1$\\
$[4,2]$ & $\mathrm{O}(1)\times\mathrm{O}(1)$ & $\zz_2^2$ gauge theory & $8$\\
$[4,1^2]$ & $\mathrm{O}(1)\times\mathrm{USp}(2)$ & SYM $+\,\zz_2$ & $2$\\
$[3^2]$ & $\mathrm{USp}(2)\ni Z$ & SYM & $2$\\
$[2^3]$ & $\mathrm{O}(3)\cong\mathrm{SO}(3)\times\zz_2$ & $\mathrm{SO}(3)$ SYM $+\,\zz_2$ & $2+7$\\
$[2^2,1^2]$ & $\mathrm{O}(2)\times\mathrm{USp}(2)$ & massless $\mathrm{U}(1)$ & $18$\\
$[2,1^4]$ & $\mathrm{O}(1)\times\mathrm{USp}(4)$ & SYM $+\,\zz_2$ & $3$\\
$[1^6]$ & $\mathrm{USp}(6)$ & SYM & $4$\\
\midrule
total & & & $47$\\
\bottomrule
\end{tabular}
\caption{As in table~\ref{tab:B3-T3}, for $C_3=\mathfrak{usp}(6)$ and
$\tilde G=\mathrm{USp}(6)$. The total agrees with $\mathcal{I}^\text{BAEs}_{T^3}$ for
$C_3$, and with the total for $B_3$.}
\label{tab:C3-T3}

\vspace{2\baselineskip}

\renewcommand{\arraystretch}{1.1}
\begin{tabular}{@{}llll@{}}
\toprule
orbit $\mathcal{O}$ & centralizer $\tilde H_{\mathcal{O}}$ & IR phase & $\mathcal{I}^{\mathcal{N}=1^\ast}_{T^3}$\\
\midrule
$[8]$ & $\mathrm{O}(1)=Z$ & Higgs & $1$\\
$[6,2]$ & $\mathrm{O}(1)^2$ & $\zz_2^2$ gauge theory & $8$\\
$[6,1^2]$ & $\mathrm{O}(1)\times\mathrm{USp}(2)$ & SYM $+\,\zz_2$ & $2$\\
$[4^2]$ & $\mathrm{O}(2)$ & massless $\mathrm{U}(1)$ & $2+7$\\
$[4,2^2]$ & $\mathrm{O}(1)\times\mathrm{O}(2)$ & massless $\mathrm{U}(1)$ & $30$\\
$[4,2,1^2]$ & $\mathrm{O}(1)^2\times\mathrm{USp}(2)$ & SYM $+\,\zz_2^2$ & $16$\\
$[4,1^4]$ & $\mathrm{O}(1)\times\mathrm{USp}(4)$ & SYM $+\,\zz_2$ & $3$\\
$[3^2,2]$ & $\mathrm{USp}(2)\times\mathrm{O}(1)$ & SYM $+\,\zz_2$ & $2$\\
$[3^2,1^2]$ & $\mathrm{USp}(2)^2$ & SYM & $4$\\
$[2^4]$ & $\mathrm{O}(4)$ & SYM, swap gauged & $10+21$\\
$[2^3,1^2]$ & $\mathrm{O}(3)\times\mathrm{USp}(2)$ & $\mathrm{SO}(3)$ SYM $+$ SYM $+\,\zz_2$ & $18$\\
$[2^2,1^4]$ & $\mathrm{O}(2)\times\mathrm{USp}(4)$ & massless $\mathrm{U}(1)$ & $27$\\
$[2,1^6]$ & $\mathrm{O}(1)\times\mathrm{USp}(6)$ & SYM $+\,\zz_2$ & $4$\\
$[1^8]$ & $\mathrm{USp}(8)$ & SYM & $5$\\
\midrule
total & & & $160$\\
\bottomrule
\end{tabular}
\caption{As in table~\ref{tab:B3-T3}, for $C_4=\mathfrak{usp}(8)$ and
$\tilde G=\mathrm{USp}(8)$. The total agrees with $\mathcal{I}^\text{BAEs}_{T^3}$ for
$C_4$, and with the total for $B_4$.}
\label{tab:C4-T3}
\end{table}

\section{Elliptic functions}
\label{app:elliptic}

We collect the conventions and identities for the elliptic functions used in the
main text. (See e.g.\ \cite{Felder:1999vf} for a standard reference on the
subject.) All functions live on the elliptic curve $E$ with
$\operatorname{Im}\omega>0$, and we set, as in section~\ref{sec:BAEs},
\begin{equation}\label{eq:fugacities}
  z\coloneqq e^{2\pi iu}\ ,\quad q\coloneqq e^{2\pi i\omega}\ ,\quad |q|<1\ ,
\end{equation}
with $q$-Pochhammer symbol $(z;q)_\infty\coloneqq\prod_{j\ge0}(1-zq^j)$. We write
$\theta_r(u)\equiv\theta_r(u;\omega)$ when the modulus is understood, and define
\begin{equation}\label{eq:theta0}
  \theta_0(u;\omega)\coloneqq(z;q)_\infty\,(q/z;q)_\infty\ ,
  \quad
  \tilde\Gamma(u;\omega,\omega)\coloneqq\prod_{m,n\ge0}\frac{1-q^{m+n+2}/z}{1-q^{m+n}z}\ ,
\end{equation}
$\tilde\Gamma$ being the elliptic gamma function in additive variables at equal fugacities $p=q$,
written $\tilde\Gamma(u)$ in the main text. The four Jacobi theta functions are
\begin{subequations}\label{eq:theta-def}
\begin{align}
  \theta_1(u;\omega)
    &\coloneqq 2\,e^{i\pi\omega/4}\sin(\pi u)\prod_{n\ge1}(1-q^n)(1-q^nz)(1-q^n/z)
     \notag\\
    &\phantom{\coloneqq}= i\,e^{i\pi\omega/4-i\pi u}\,(q;q)_\infty\,\theta_0(u;\omega)\ ,\\
  \theta_2(u;\omega)
    &\coloneqq 2\,e^{i\pi\omega/4}\cos(\pi u)\prod_{n\ge1}(1-q^n)(1+q^nz)(1+q^n/z)
     \notag\\
    &\phantom{\coloneqq}= e^{i\pi\omega/4-i\pi u}\,(q;q)_\infty\,
       \theta_0\!\big(u+\tfrac12;\omega\big)\ ,\\
  \theta_3(u;\omega)
    &\coloneqq \prod_{n\ge1}(1-q^n)\big(1+q^{n-\frac12}z\big)\big(1+q^{n-\frac12}/z\big)
     = (q;q)_\infty\,\theta_0\!\big(u+\tfrac12+\tfrac{\omega}{2};\omega\big)\ ,\\
  \theta_4(u;\omega)
    &\coloneqq \prod_{n\ge1}(1-q^n)\big(1-q^{n-\frac12}z\big)\big(1-q^{n-\frac12}/z\big)
     = (q;q)_\infty\,\theta_0\!\big(u+\tfrac{\omega}{2};\omega\big)\ .
\end{align}
\end{subequations}
Here $\theta_1$ is odd in $u$ and $\theta_{2,3,4}$ are even.

\subsection{Theta shifts}
\label{app:sub:theta-shifts}

\paragraph{Quasi-periodicity of the $\boldsymbol{\theta}$'s.}
Under a shift by the two periods of the torus,
\begin{subequations}\label{eq:theta-quasi-1}
\begin{align}
  &\theta_1(u+1)=-\theta_1(u)\ ,\quad
  \theta_2(u+1)=-\theta_2(u)\ ,\\
  &\theta_3(u+1)=\theta_3(u)\ ,\quad
  \theta_4(u+1)=\theta_4(u)\ ,
\end{align}
\end{subequations}
and, writing $\mu\coloneqq e^{-i\pi(\omega+2u)}=q^{-1/2}z^{-1}$,
\begin{subequations}\label{eq:theta-quasi-omega}
\begin{align}
  &\theta_1(u+\omega)=-\mu\,\theta_1(u)\ ,\quad
  \theta_2(u+\omega)=\mu\,\theta_2(u)\ ,\\
  &\theta_3(u+\omega)=\mu\,\theta_3(u)\ ,\quad
  \theta_4(u+\omega)=-\mu\,\theta_4(u)\ .
\end{align}
\end{subequations}

\paragraph{Quasi-periodicity of $\tilde{\boldsymbol{\Gamma}}$.}
The elliptic gamma function satisfies
\begin{equation}\label{eq:Gamma-quasiper}
    \tilde\Gamma(u+\omega;\omega,\omega)
    =\theta_0(u;\omega)\,\tilde\Gamma(u;\omega,\omega)\ ,
    \quad
    \tilde\Gamma(u+1;\omega,\omega)=\tilde\Gamma(u;\omega,\omega)\ ,
\end{equation}
with $\theta_0$ as in \eqref{eq:theta0}.

\paragraph{Half-period shifts.}
The four functions are permuted by the half-periods. Under $u\to u+\tfrac12$,
\begin{subequations}\label{eq:theta-half-1}
\begin{align}
  &\theta_1(u+\tfrac12)=\theta_2(u)\ ,\quad
  \theta_2(u+\tfrac12)=-\theta_1(u)\ ,\\
  &\theta_3(u+\tfrac12)=\theta_4(u)\ ,\quad
  \theta_4(u+\tfrac12)=\theta_3(u)\ ,
\end{align}
\end{subequations}
and, with $\lambda\coloneqq e^{-i\pi(\omega/4+u)}=q^{-1/8}z^{-1/2}$, under
$u\to u+\tfrac{\omega}{2}$,
\begin{subequations}\label{eq:theta-half-omega}
\begin{align}
  &\theta_1(u+\tfrac{\omega}{2})=i\lambda\,\theta_4(u)\ ,\quad
  \theta_2(u+\tfrac{\omega}{2})=\lambda\,\theta_3(u)\ ,\\
  &\theta_3(u+\tfrac{\omega}{2})=\lambda\,\theta_2(u)\ ,\quad
  \theta_4(u+\tfrac{\omega}{2})=i\lambda\,\theta_1(u)\ .
\end{align}
\end{subequations}
Finally,
\begin{equation}\label{eq:theta1-prime}
  \left.\frac{d\theta_1}{du}\right|_{u=0}=\pi\,\theta_2(0)\,\theta_3(0)\,\theta_4(0)\ ,
  \quad
  \frac{d}{du}\left(\frac{\theta_1(u)}{\theta_4(u)}\right)
  =\pi\,\frac{\theta_4(0)^2\,\theta_2(u)\,\theta_3(u)}{\theta_4(u)^2}\ ,
\end{equation}
and the analogue of the second with $2\leftrightarrow4$.

\subsection{Theta functions at multiple arguments}
\label{app:sub:theta-mult}

The theta functions obey the three-term (Riemann) identities
\begin{subequations}\label{eq:theta-threeterm}
\begin{align}
  \theta_1(u{+}v)\,\theta_2(u{-}v)\,\theta_3(0)\,\theta_4(0)
    &= \theta_1(u)\theta_2(u)\theta_3(v)\theta_4(v)
      +\theta_3(u)\theta_4(u)\theta_1(v)\theta_2(v)\ ,\\
  \theta_1(u{+}v)\,\theta_3(u{-}v)\,\theta_2(0)\,\theta_4(0)
    &= \theta_1(u)\theta_3(u)\theta_2(v)\theta_4(v)
      +\theta_2(u)\theta_4(u)\theta_1(v)\theta_3(v)\ ,\\
  \theta_1(u{+}v)\,\theta_4(u{-}v)\,\theta_2(0)\,\theta_3(0)
    &= \theta_1(u)\theta_4(u)\theta_2(v)\theta_3(v)
      +\theta_2(u)\theta_3(u)\theta_1(v)\theta_4(v)\ ,\\
  \theta_2(u{+}v)\,\theta_3(u{-}v)\,\theta_2(0)\,\theta_3(0)
    &= \theta_2(u)\theta_3(u)\theta_2(v)\theta_3(v)
      -\theta_1(u)\theta_4(u)\theta_1(v)\theta_4(v)\ ,\\
  \theta_3(u{+}v)\,\theta_4(u{-}v)\,\theta_3(0)\,\theta_4(0)
    &= \theta_3(u)\theta_4(u)\theta_3(v)\theta_4(v)
      -\theta_1(u)\theta_2(u)\theta_1(v)\theta_2(v)\ .
\end{align}
\end{subequations}
They underlie the addition theorems of the Jacobi functions below, and in
particular the pair identity \eqref{eq:ff_quartic}. Taking $v\to u$ in the
appropriate combinations gives the duplication formulae
\begin{subequations}\label{eq:theta-duplication}
\begin{align}
  &\theta_1(2u)\,\theta_2(0)\theta_3(0)\theta_4(0)
    = 2\,\theta_1(u)\theta_2(u)\theta_3(u)\theta_4(u)\ ,\\
  &\theta_2(2u)\,\theta_2(0)\theta_4(0)^2
    = \theta_2(u)^2\theta_4(u)^2-\theta_1(u)^2\theta_3(u)^2\ ,\\
  &\theta_3(2u)\,\theta_3(0)\theta_4(0)^2
    = \theta_3(u)^2\theta_4(u)^2-\theta_1(u)^2\theta_2(u)^2\ ,\\
  &\theta_4(2u)\,\theta_4(0)^3
    = \theta_4(u)^4-\theta_1(u)^4\ .
\end{align}
\end{subequations}

\subsection{From theta to Jacobi elliptic functions}
\label{app:sub:theta-to-jacobi}

We first introduce the elliptic parameter $m$, fixed by $\omega$ through
\begin{equation}\label{eq:m-def}
  m\coloneqq\frac{\theta_2(0;\omega)^4}{\theta_3(0;\omega)^4}\ ,
  \quad
  1-m=\frac{\theta_4(0;\omega)^4}{\theta_3(0;\omega)^4}\ ,
\end{equation}
the two being compatible by Jacobi's identity
$\theta_3(0)^4=\theta_2(0)^4+\theta_4(0)^4$. Let
\begin{equation}\label{eq:Kdef}
    K(m)\coloneqq\int_0^{\pi/2}\big(1-m\sin^2\phi\big)^{-1/2}d\phi
\end{equation}
be the complete elliptic integral of the first kind. Then
\begin{equation}\label{eq:K-theta}
  2K(m)=\pi\,\theta_3(0;\omega)^2\ ,
  \quad
  \omega=i\,\frac{K(1-m)}{K(m)}\ .
\end{equation}
The Jacobi elliptic functions are defined by the dictionary
\begin{subequations}\label{eq:theta-to-jacobi}
\begin{align}
  \sn\!\big(2K(m)\,u,\,m\big) &\coloneqq m^{-1/4}\,
    \frac{\theta_1(u;\omega)}{\theta_4(u;\omega)}\ ,\\
  \cn\!\big(2K(m)\,u,\,m\big) &\coloneqq \left(\frac{1-m}{m}\right)^{1/4}
    \frac{\theta_2(u;\omega)}{\theta_4(u;\omega)}\ ,\\
  \dn\!\big(2K(m)\,u,\,m\big) &\coloneqq (1-m)^{1/4}\,
    \frac{\theta_3(u;\omega)}{\theta_4(u;\omega)}\ .
\end{align}
\end{subequations}
With the natural variable $\zeta\coloneqq2K(m)u$, the functions
$\sn(\zeta,m),\cn(\zeta,m)$ have real period $4K(m)$ while $\dn(\zeta,m)$ has
period $2K(m)$; in $u$ this is period $2$ for $\sn,\cn$ and period $1$ for
$\dn$. We suppress the second argument, $\cn(\zeta)\equiv\cn(\zeta,m)$, when $m$
is fixed, and we write $\sn(u)$ for $\sn(2K(m)u,m)$ throughout the main text, and
from here on in this appendix. In this normalization the full period lattices are
generated by $\{2,\omega\}$ for $\sn$, by $\{2,1+\omega\}$ for $\cn$, and by
$\{1,2\omega\}$ for $\dn$, and all three have simple poles at the zeros of
$\theta_4$, $u\in\tfrac{\omega}{2}+\zz+\omega\zz$. Consequently, the functions at
doubled argument, $\sn(2u)$, $\cn(2u)$, $\dn(2u)$, used in \eqref{eq:SCDdef}, are
elliptic on $E$, with common period lattice exactly
$\zz+\omega\zz$, and common poles at
$u\in\{\tfrac{\omega}{4},\tfrac{3\omega}{4},\tfrac12+\tfrac{\omega}{4},
\tfrac12+\tfrac{3\omega}{4}\}$ modulo $\zz+\omega\zz$.

By \eqref{eq:m-def} the prefactors in \eqref{eq:theta-to-jacobi} may be written
as ratios of theta constants,
\begin{equation}\label{eq:prefactors}
  m^{1/4}=\frac{\theta_2(0)}{\theta_3(0)}\ ,\quad
  \left(\frac{m}{1-m}\right)^{1/4}=\frac{\theta_2(0)}{\theta_4(0)}\ ,\quad
  (1-m)^{-1/4}=\frac{\theta_3(0)}{\theta_4(0)}\ ,
\end{equation}
which is the form in which they appear in \eqref{eq:fJacobi}. Since $f$ of
\eqref{eq:fdef} is a combination of theta functions at doubled argument, the
Jacobi functions in \eqref{eq:fJacobi} are evaluated at $2x$, i.e.\ directly in
terms of the variables \eqref{eq:SCDdef}; the duplication formulae
\eqref{eq:jacobi-double} below are needed only for arguments that are even
multiples of a single holonomy, such as those of the long roots $2e_i$ of type
$C$.

\subsection{Jacobi (Pythagorean) identities}
\label{app:sub:jacobi-pyth}

The Jacobi functions satisfy the three quadratic relations
\begin{equation}\label{eq:jacobi-pyth}
  \sn^2(x)+\cn^2(x)=1\ ,\quad
  \dn^2(x)+m\,\sn^2(x)=1\ ,\quad
  \dn^2(x)-m\,\cn^2(x)=1-m\ ,
\end{equation}
of which the first two are \eqref{eq:pythagoras}. In particular every $\cn^2$
and $\dn^2$ can be eliminated in favor of $\sn^2$,
\begin{equation}\label{eq:reduce-to-sn}
  \cn^2(x)=1-\sn^2(x)\ ,\quad
  \dn^2(x)=1-m\,\sn^2(x)\ ,
\end{equation}
which is what reduces the multiple-argument numerators below to polynomials in
$\sn^2(x)$.

\subsection{Addition, multiple- and half-argument formulae}
\label{app:sub:jacobi-addmult}

We have the following special values: $\sn(0)=0$, $\cn(0)=\dn(0)=1$, and $\sn(\tfrac12)=1$,
$\cn(\tfrac12)=0$, $\dn(\tfrac12)=\sqrt{1-m}$, the point $u=\tfrac12$
corresponding to the quarter period $\zeta=K(m)$. With the common denominator
$\mathcal{D}(x,y)\coloneqq1-m\,\sn^2(x)\sn^2(y)$, the addition formulae are
\begin{subequations}\label{eq:jacobi-add}
\begin{align}
  \sn(x{+}y)&=\frac{\sn(x)\cn(y)\dn(y)+\sn(y)\cn(x)\dn(x)}{\mathcal{D}(x,y)}\ ,\\
  \cn(x{+}y)&=\frac{\cn(x)\cn(y)-\sn(x)\sn(y)\dn(x)\dn(y)}{\mathcal{D}(x,y)}\ ,\\
  \dn(x{+}y)&=\frac{\dn(x)\dn(y)-m\,\sn(x)\sn(y)\cn(x)\cn(y)}{\mathcal{D}(x,y)}\ .
\end{align}
\end{subequations}
These are the formulae used in section~\ref{subsub:specialSYM} to reduce every
argument $2\alpha\cdot u$ to functions of the individual $2u^i$; for quivers,
where bifundamental matter produces arguments mixing the holonomies of two
nodes, they are applied in the corresponding variables directly. A convenient
consequence is the product form
\begin{equation}\label{eq:cn-product}
  \cn(x{+}y)\cn(x{-}y)
  =\frac{\cn^2(y)-\sn^2(x)\dn^2(y)}{1-m\,\sn^2(x)\sn^2(y)}\ .
\end{equation}
The double-argument formulae follow from \eqref{eq:jacobi-add} at $y=x$, with
$\mathcal{D}(x,x)=1-m\,\sn^4(x)$:
\begin{subequations}\label{eq:jacobi-double}
\begin{align}
  \sn(2x)&=\frac{2\,\sn(x)\cn(x)\dn(x)}{1-m\,\sn^4(x)}\ ,\\
  \cn(2x)&=\frac{\cn^2(x)-\sn^2(x)\dn^2(x)}{1-m\,\sn^4(x)}
          =\frac{1-2\sn^2(x)+m\,\sn^4(x)}{1-m\,\sn^4(x)}\ ,\\
  \dn(2x)&=\frac{\dn^2(x)-m\,\sn^2(x)\cn^2(x)}{1-m\,\sn^4(x)}
          =\frac{1-2m\,\sn^2(x)+m\,\sn^4(x)}{1-m\,\sn^4(x)}\ ,
\end{align}
\end{subequations}
the second equalities following from \eqref{eq:reduce-to-sn}.

If the holonomies are expanded along vectors outside the cocharacter lattice, so
that some arguments $\langle\alpha,u\rangle$ are half-integer combinations of the
coordinates, one needs in addition the half-argument formulae
\begin{equation}\label{eq:jacobi-half}
  \sn^2\!\left(\frac{x}{2}\right)=\frac{1-\cn(x)}{1+\dn(x)}\ ,\quad
  \cn^2\!\left(\frac{x}{2}\right)=\frac{\dn(x)+\cn(x)}{1+\dn(x)}\ ,\quad
  \dn^2\!\left(\frac{x}{2}\right)=\frac{\dn(x)+\cn(x)}{1+\cn(x)}\ .
\end{equation}
These determine the half-argument functions only up to a sign, which is a further
source of spurious solutions, removed by the back-substitution of
section~\ref{subsub:spurious}.

Finally, the quarter-period shift acts as, with $k'\coloneqq\sqrt{1-m}$,
\begin{equation}\label{eq:jacobi-shift}
  \sn(x+\tfrac12)=\frac{\cn(x)}{\dn(x)}\ ,\quad
  \cn(x+\tfrac12)=-k'\,\frac{\sn(x)}{\dn(x)}\ ,\quad
  \dn(x+\tfrac12)=\frac{k'}{\dn(x)}\ .
\end{equation}

\subsection{Weierstrass functions}
\label{app:sub:weierstrass}

The general construction of section~\ref{sub:general_algo} uses the Weierstrass
function $\wp(u)$ of the lattice $\zz+\omega\zz$, which in terms of theta functions reads
\begin{equation}\label{eq:wp-theta}
  \wp(u)=\left(\pi\,\theta_2(0)\,\theta_3(0)\,\frac{\theta_4(u)}{\theta_1(u)}\right)^{\!2}
  -\frac{\pi^2}{3}\big(\theta_2(0)^4+\theta_3(0)^4\big)\ .
\end{equation}
It is even, with a double pole at the lattice points, and $\wp'\coloneqq d\wp/du$ is odd, with a
triple pole. Its values at the half-periods,
\begin{subequations}\label{eq:wp-ea}
\begin{align}
  &e_1\coloneqq\wp(\tfrac12)=\tfrac{\pi^2}{3}\big(\theta_3(0)^4+\theta_4(0)^4\big)\ ,\\
  &e_2\coloneqq\wp(\tfrac{\omega}{2})=-\tfrac{\pi^2}{3}\big(\theta_2(0)^4+\theta_3(0)^4\big)\ ,\\
  &e_3\coloneqq\wp(\tfrac{1+\omega}{2})=\tfrac{\pi^2}{3}\big(\theta_2(0)^4-\theta_4(0)^4\big)\ ,
\end{align}
\end{subequations}
with $e_1+e_2+e_3=0$, are the roots of the Weierstrass cubic
\begin{equation}\label{eq:wp-cubic}
  \wp'(u)^2=4\big(\wp(u)-e_1\big)\big(\wp(u)-e_2\big)\big(\wp(u)-e_3\big)\ .
\end{equation}
The addition theorems take the form of the chord construction on this cubic:
with $\lambda\coloneqq\big(\wp'(x)-\wp'(y)\big)/\big(\wp(x)-\wp(y)\big)$,
\begin{equation}\label{eq:wp-add}
  \wp(x+y)=-\wp(x)-\wp(y)+\tfrac14\lambda^2\ ,\quad
  \wp'(x+y)=-\lambda\big(\wp(x+y)-\wp(x)\big)-\wp'(x)\ ,
\end{equation}
so that $\wp$ and $\wp'$ at any integer combination of the holonomies are rational
functions of their values at the individual components. In the normalization of
\eqref{eq:theta-to-jacobi}, the Weierstrass and Jacobi functions are related by
\begin{equation}\label{eq:wp-jacobi}
  \wp(u)=e_2+\frac{4K(m)^2}{\sn^2(u)}\ ,\quad
  \wp'(u)=-16K(m)^3\,\frac{\cn(u)\,\dn(u)}{\sn^3(u)}\ ,
\end{equation}
so that the two sets of variables are rationally related, as they must be, both
generating the same function field.

\subsection{Elliptic functions from their zeros and poles}
\label{app:sub:divisor}

We collect here the two lemmas used in section~\ref{sub:general_algo}.

\begin{lemma}[Frobenius--Stickelberger presentation]\label{lemma:FSdet}
Let $f$ be a nonconstant elliptic function on $E$, with zeros
$a_1,\ldots,a_n$ and poles $b_1,\ldots,b_n$ in a fundamental cell,
counted with multiplicity, none of them at the origin. Let $h_1\coloneqq1$ and,
for $j\geq2$, $h_j\coloneqq\wp^k$ if $j=2k$ and $h_j\coloneqq\wp^k\wp'$ if
$j=2k+3$, so that $h_j$ has a pole of order $j$ at the origin. Define
\begin{equation}
    g_0(x)\coloneqq\det\begin{pmatrix}
        h_1(x) & h_2(x) & \cdots & h_{n+1}(x)\\
        h_1(a_1) & h_2(a_1) & \cdots & h_{n+1}(a_1)\\
        \vdots & \vdots & & \vdots\\
        h_1(a_n) & h_2(a_n) & \cdots & h_{n+1}(a_n)
    \end{pmatrix}\ ,
\end{equation}
and $g_\infty(x)$ likewise with the poles $b_l$ in place of the zeros $a_l$, where for a
zero (or pole) of multiplicity $l$ the corresponding $l$ rows are replaced by the row
and its first $l-1$ derivatives. Then, for generic $x_\ast$,
\begin{equation}
    f(x)=f(x_\ast)\,\frac{g_0(x)\,g_\infty(x_\ast)}{g_\infty(x)\,g_0(x_\ast)}\ .
\end{equation}
\end{lemma}
\begin{proof}
The functions $h_1,\ldots,h_{n+1}$ span the space of elliptic functions with
at most a pole of order $n+1$ at the origin. By Riemann--Roch, the subspace of
those vanishing at $a_1,\ldots,a_n$ (with multiplicity) is one-dimensional, so the
$n$ vanishing conditions are independent, and $g_0$, which satisfies them by
construction, is a nonzero element of this subspace. Having at most $n+1$ poles,
$g_0$ has exactly one further zero, which by Abel's theorem lies at
$-\sum_la_l$ (if this point is the origin, the order of the pole drops by one).
Likewise, $g_\infty$ has zeros at the $b_l$ and at $-\sum_lb_l$. Since
$f$ is elliptic, $\sum_la_l\equiv\sum_lb_l$ by Abel's theorem, so the two
extra zeros coincide, as do the poles at the origin; hence $g_0/g_\infty$ has
exactly the zeros and poles of $f$, and $f\,g_\infty/g_0$ is constant by
Liouville's theorem.
\end{proof}

\begin{lemma}\label{lemma:xq_algebraic_decomposition}
Let $N\geq2$ be an integer and $y\coloneqq x/N$. Then $w\coloneqq\wp(y)$ is a
root of the monic polynomial equation of degree $N^2$
\begin{equation}\label{eq:division}
    \big(w-\wp(x)\big)\,\psi_N(y)^2-\psi_{N-1}(y)\,\psi_{N+1}(y)=0\ ,
\end{equation}
where $\psi_n(y)\coloneqq\sigma(ny)/\sigma(y)^{n^2}$ are the division functions,
in terms of which $\psi_N^2$ and $\psi_{N-1}\psi_{N+1}$ are polynomials in $w$.
This equation is solvable by radicals. For example, for $N=2$,
\begin{equation}
    \wp\!\left(\tfrac{x}{2}\right)=\wp(x)+\sqrt{\wp(x)-e_1}\,\sqrt{\wp(x)-e_2}
    -\frac{\wp'(x)}{2\sqrt{\wp(x)-e_1}}-\frac{\wp'(x)}{2\sqrt{\wp(x)-e_2}}\ ,
\end{equation}
the four roots corresponding to the choices of sign of the two square roots.
\end{lemma}
\begin{proof}
Setting $u=Ny$ and $v=y$ in the classical identity
$\wp(u)-\wp(v)=-\sigma(u+v)\,\sigma(u-v)/\big(\sigma(u)^2\sigma(v)^2\big)$, and
dividing numerator and denominator by $\sigma(y)^{2N^2+2}$, gives
\begin{equation}
    \wp(Ny)-\wp(y)=-\frac{\sigma((N-1)y)\,\sigma((N+1)y)}{\sigma(Ny)^2\,\sigma(y)^2}
    =-\frac{\psi_{N-1}(y)\,\psi_{N+1}(y)}{\psi_N(y)^2}\ ,
\end{equation}
and clearing the denominator yields \eqref{eq:division}, which is monic of degree
$N^2$ in $w$. Its roots are the $\wp(y+t)$, with $t$ ranging over the $N$-torsion
points $\tfrac1N(\zz+\omega\zz)/(\zz+\omega\zz)\cong(\zz/N\zz)^2$, which are
distinct for generic $x$. The field $\cc\big(\wp(y),\wp'(y)\big)$ is a Galois
extension of $\cc\big(\wp(x),\wp'(x)\big)$ of degree $N^2$, with Galois group
$(\zz/N\zz)^2$ acting by these translations, and it is generated by $\wp(y)$
alone, whose $N^2$ conjugates are distinct. The Galois group of
\eqref{eq:division} is therefore abelian, and the equation is solvable by
radicals.
\end{proof}

\subsection{Inverting the elliptic functions}
\label{app:sub:jacobi-inverse}

In the Weierstrass variables, the pair $(\wp(u),\wp'(u))$ determines $u$ uniquely
modulo $\zz+\omega\zz$, since $\wp$ is even and $\wp'$ odd. Likewise, by the
period lattices given in appendix~\ref{app:sub:theta-to-jacobi}, the triple
$(\sn(2u),\cn(2u),\dn(2u))$ determines $u$ uniquely modulo $\zz+\omega\zz$. In
practice one inverts $\sn$ alone, and uses $\cn$ and $\dn$ to resolve the
remaining ambiguity. Since $\sn(y)$ has periods $2$ and $\omega$ and satisfies
$\sn(1-y)=\sn(y)$, the equation $\sn(y)=S$ has the solutions
$y\in\{y_\ast,1-y_\ast\}$ modulo $2\zz+\omega\zz$, with $y_\ast\coloneqq\sn^{-1}(S)$
on the principal branch. For $y=2u$, and modulo $\zz+\omega\zz$, this gives the
four candidates \eqref{eq:sninverse}, with $\tilde u=\tfrac12y_\ast$. They are
distinguished by $\cn$ and $\dn$, since $\cn(1-y)=-\cn(y)$ and
$\dn(y+\omega)=-\dn(y)$.

\clearpage
\small
\bibliography{baes}
\bibliographystyle{at}

\end{document}